\documentclass[12pt]{article}

\IfFileExists{kotex.sty}{\usepackage{kotex}}{}
\usepackage{amsmath}
\usepackage[round]{natbib}
\usepackage{amssymb,color}
\usepackage{appendix}
\usepackage{amsthm}
\usepackage{enumitem}
\IfFileExists{dsfont.sty}{\usepackage{dsfont}}{}
\providecommand{\mathds}[1]{\mathbf{#1}}
\DeclareFontFamilySubstitution{TS1}{cmr}{lmr}
\usepackage{mathtools}
\mathtoolsset{showonlyrefs=true}
\usepackage{caption}
\usepackage{booktabs}
\usepackage[margin=0.7in]{geometry}
\usepackage{float}
\usepackage{placeins}

\usepackage{graphicx}
\usepackage{longtable}
\usepackage[hyperfootnotes=false]{hyperref}

\numberwithin{equation}{section}

\usepackage{indentfirst}
\newtheorem{theorem}{Theorem}[section]
\newtheorem{proposition}[theorem]{Proposition}
\newtheorem{corollary}[theorem]{Corollary}
\newtheorem{lemma}[theorem]{Lemma}
\theoremstyle{definition}

\newtheorem{assumption}[theorem]{Assumption}
\theoremstyle{remark}
\newtheorem{remark}[theorem]{Remark}

\hypersetup{
  hidelinks,
  pdftitle={Volatility Drag in Short-Maturity Options on Leveraged Exchange-Traded Funds},
  pdfauthor={Juhyep Lee and Hyungbin Park},
  pdfsubject={Volatility Drag in LETF Options}
}
\begin{document}

\author{Juhyep Lee\textsuperscript{1}\thanks{\href{mailto:hyepju@snu.ac.kr}{hyepju@snu.ac.kr}}%
  \enspace and\enspace Hyungbin Park\textsuperscript{1,2}\thanks{\href{mailto:hyungbin@snu.ac.kr}{hyungbin@snu.ac.kr}}\\[0.8em]
  \normalsize{\textsuperscript{1}\,Department of Mathematical Sciences, Seoul National University}\\
  \normalsize{Gwanak-gu, Seoul, Republic of Korea}\\[0.4em]
  \normalsize{\textsuperscript{2}\,Research Institute of Mathematics, Seoul National University}\\
  \normalsize{Gwanak-gu, Seoul, Republic of Korea}
}

\title{Volatility Drag in Short-Maturity Options on Leveraged Exchange-Traded Funds}
\maketitle
\vspace{-1em}

\begin{abstract}
This paper studies short-maturity options on leveraged exchange-traded funds (LETFs).
Although the effect of volatility drag on LETF returns is well understood, less is known about its impact on option prices.
We first establish a new scaling rule that characterizes how leverage shapes the near-the-money implied volatility smile of LETF options as maturity tends to zero.
This rule is universal in that it holds regardless of the specific model within a broad class of stochastic volatility models.
We then isolate the effect of volatility drag on option prices by introducing a hypothetical benchmark that preserves the LETF's leveraged exposure and financing terms but incurs no drag.
Using this benchmark, we quantify how much volatility drag reduces the prices of European, down-and-out barrier, and fixed-strike lookback calls.
Our results show that volatility drag can have a substantial impact on option prices even at short maturities.
\end{abstract}

\section{Introduction}\label{sec:Intro}

Short-dated options on leveraged exchange-traded funds (LETFs) are important instruments for short-term trading and risk management.
They allow investors to profit from anticipated market movements or hedge their leveraged positions against adverse price movements.
However, daily rebalancing can cause an LETF to lose value even when the underlying asset returns to its initial price, a phenomenon known as volatility drag.
Although volatility drag is often associated with long investment horizons, its impact on option prices warrants careful investigation even over short horizons due to the structure of certain option payoffs.

The effect of volatility drag on option prices is considerably less well understood than its effect on LETF returns.
An LETF is designed to deliver a fixed multiple $\alpha$ of the daily return on a reference asset, with $\alpha>1$ for conventional leveraged funds and $\alpha<0$ for inverse funds.
In the continuous-time approximation of daily rebalancing, the cumulative log-return of the LETF equals $\alpha$ times the cumulative log-return of the underlying asset, plus a financing term, minus the integrated variance of the underlying asset multiplied by $\alpha(\alpha-1)/2$ \citep{avellaneda2010path,leung2017long}.
The implications of this pathwise relation for option prices are less immediate, however, because leverage simultaneously changes the distribution of fund returns, and the effect of volatility drag depends on the structure of the option payoff.

This paper addresses two related questions concerning the pricing of short-maturity LETF options in stochastic volatility models.
First, we investigate how leverage shapes the implied volatility (IV) smile of short-maturity European options.
By comparing the levels and slopes of their IV expansions, \citet{leung2017implied} proposed an approximate scaling relation between the IV smiles of LETFs with different leverage ratios and that of the underlying asset.
Under suitable regularity conditions, we establish this scaling as an exact identity for the limiting IV smile in a neighborhood of the money as maturity tends to zero.
Explicit maturity corrections further reveal how the dynamics of the underlying asset and its volatility govern deviations from this scaling at positive maturities.

Second, we investigate the extent to which volatility drag affects the prices of LETF options.
Of particular interest is whether volatility drag can have a substantial impact on short-maturity option values even when its effect on the cumulative return of the fund is relatively small.
To isolate this effect from the change in volatility induced by leverage, we introduce a hypothetical no-drag benchmark that preserves the leveraged exposure and financing terms of the LETF.
The comparison with this benchmark allows us to examine how volatility drag translates into changes in option values through the forward level and the IV smile.
The analysis encompasses both European and path-dependent options, providing insight into how the magnitude of volatility drag varies across leverage ratios, maturities, and payoff structures.
For European, down-and-out, and fixed-strike lookback calls struck at the current fund level, we derive the effect of volatility drag analytically via short-maturity expansions of the percentage drag, and examine its magnitude across leverage ratios and maturities numerically.

The PDE-based short-maturity expansion of implied volatility provides a natural starting point for addressing both research questions.
The standard approach relies on a nonlinear PDE for the IV expressed in terms of forward log-moneyness \citep{berestycki2002asymptotics,berestycki2004computing}.
Under suitable regularity conditions, the IV admits a joint Taylor expansion in forward log-moneyness and maturity in the parabolic near-the-money region, where forward log-moneyness is of order $\sqrt{\tau}$.
The coefficients of this expansion can be computed recursively from the IV PDE, following the approach of \citet{choi2023approximation}.
This approach, however, does not apply directly to the no-drag benchmark because its variance-dependent drift makes the forward level dependent on the current volatility state and generally unavailable in closed form.

To overcome this difficulty, we develop a PDE-based short-maturity expansion of implied volatility for a general class of stochastic volatility models with a factor-dependent carry.
The key idea is to express the forward level as the current price multiplied by a state-dependent multiplier representing the expected growth factor of the price process.
Measuring log-moneyness relative to this forward yields a unified IV PDE that accommodates both the LETF and the no-drag benchmark.
The resulting expansion reveals that the limiting IV smile is independent of the carry, while the maturity corrections depend on its derivatives with respect to the volatility factor.
Under appropriate regularity assumptions, the weight-$5$ IV expansion has a uniform error of order $O(\tau^3)$ in the parabolic near-the-money region, and a third-order approximation of the multiplier preserves the absolute European option pricing error of order $O(\tau^{7/2})$ (relative error $O(\tau^3)$). For the Stein--Stein, Heston, and $3/2$ models, we give explicit coefficients and exact multipliers, and we show that these error bounds hold under explicit parameter conditions.

The literature on short-maturity implied volatility encompasses several analytical and probabilistic approaches.
The PDE approach of \citet{berestycki2002asymptotics,berestycki2004computing} characterizes the zero-maturity smile through a distance function determined by the diffusion matrix.
\citet{medvedev2007approximation} derive short-maturity IV expansions for jump-diffusion stochastic volatility models.
Using probabilistic techniques, \citet{alos2007short} obtain the short-time behavior of the at-the-money skew through Malliavin calculus, and \citet{forde2012small} analyze the small-time Heston smile and its maturity correction.
In a general local-stochastic volatility setting, \citet{lorig2017explicit} construct explicit approximations for option prices and implied volatilities, while \citet{pagliarani2017exact} establish a rigorous Taylor formula for the IV in the parabolic near-the-money region.
The present study extends the PDE-based approach to accommodate a factor-dependent carry and explicitly accounts for the approximation of the forward level in the European pricing error.

A separate strand of the literature studies the relationship between the returns and option prices of LETFs and their underlying assets.
The path dependence of LETF returns and the role of integrated variance are examined by \citet{avellaneda2010path,leung2017long}.
For option pricing, \citet{ahn2015consistent} develop a framework for the consistent valuation of options on an LETF and its underlying asset.
\citet{leung2015implied} introduce a moneyness scaling that incorporates the conditional expectation of integrated variance given the terminal return of the underlying asset.
\citet{leung2017implied} derive IV expansions for LETF options in local-stochastic volatility models and propose a scaling procedure across leverage ratios.
\citet{lee2015leverage} relate the IV surfaces of leveraged products and their underlying assets through shifting and scaling transformations, while \citet{figueroa2018short} derive short-time expansions for out-of-the-money LETF options under local volatility with jumps.
Model-free bounds and robust replication of LETF options are studied by \citet{cox2019robust} and \citet{carr2021robust}.
The comparison with a no-drag benchmark complements this literature by isolating the contribution of integrated variance while holding the instantaneous leveraged exposure fixed.

The remainder of the paper is organized as follows.
Section~\ref{sec:sv_letf} introduces the stochastic volatility model, the LETF dynamics, and the no-drag benchmark.
Section~\ref{sec:carry_iv} develops the PDE-based short-maturity expansion of implied volatility under a factor-dependent carry and establishes the associated approximation error bounds.
Section~\ref{sec:universal_scaling} establishes the leverage scaling of the zero-maturity smile, and Section~\ref{sec:drag_effects} analyzes the effects of volatility drag on option values.
Section~\ref{sec:numerical_analysis} presents numerical illustrations across the Stein--Stein, Heston, and $3/2$ models for European and path-dependent options, and Section~\ref{sec:conclusion} concludes.

\section{Stochastic Volatility and Leveraged ETFs}
\label{sec:sv_letf}

\subsection{General Dynamics and the Self-Financing LETF}

Let $(\Omega,\mathcal F,(\mathcal F_t),\mathbb Q)$ be a filtered
probability space satisfying the usual conditions and supporting
Brownian motions $W^1$ and $W^2$ with
$\mathrm d\langle W^1,W^2\rangle_t=\rho\,\mathrm dt$.
We take $\mathbb Q$ as the risk-neutral pricing measure and $r\in\mathbb R$ as the constant interest rate, so the money-market account has value $e^{rt}$. The volatility factor takes values in an open interval $\mathcal I\subset\mathbb R$, and the underlying asset and factor satisfy
\begin{equation}
 \begin{aligned}
 \frac{\mathrm dS_t}{S_t}
 &=r\,\mathrm dt+\phi(v_t)\,\mathrm dW_t^1,
 &S_0&=s>0,\\
 \mathrm dv_t
 &=\beta(v_t)\,\mathrm dt+\xi(v_t)\,\mathrm dW_t^2,
 &v_0&=v\in\mathcal I.
 \end{aligned}
 \label{eq:general_sv_model}
\end{equation}
We call $\phi$ the volatility loading; it may take negative values, with instantaneous variance $\phi^2(v_t)$ and volatility $|\phi(v_t)|$.

An idealized LETF with initial value $\ell>0$ continuously invests $\alpha L_t$ in the underlying and $(1-\alpha)L_t$ in the money-market account. Omitting fees and market frictions, self-financing yields
\begin{equation}
 \begin{aligned}
 \frac{\mathrm dL_t}{L_t}
 &=\alpha\frac{\mathrm dS_t}{S_t}+(1-\alpha)r\,\mathrm dt\\
 &=r\,\mathrm dt+\alpha\phi(v_t)\,\mathrm dW_t^1.
 \end{aligned}
 \label{eq:actual_letf_sde}
\end{equation}
Conventional leverage corresponds to $\alpha>1$, inverse leverage to $\alpha<0$, and unleveraged exposure to $\alpha=1$; $\alpha=0$ is deterministic and excluded from the IV analysis. We write $\mathbb E_v$ for expectations started from $v_0=v$, and $\mathbb E_{\ell,v},\mathbb Q_{\ell,v}$ when the price process starts from $\ell$.

Set
\begin{equation}
 I_t=\int_0^t\phi^2(v_u)\,\mathrm du,\quad
 c_\alpha=\frac{\alpha(\alpha-1)}{2},\quad
 J_t=\int_0^t\phi(v_u)\,\mathrm dW_u^1.
 \label{eq:drag_coefficient_notation}
\end{equation}
The explicit solutions are
\begin{equation}
 \begin{aligned}
 S_t&=s e^{rt-\tfrac12 I_t+J_t},\\
 L_t&=\ell e^{rt-\tfrac12\alpha^2 I_t+\alpha J_t}.
 \end{aligned}
 \label{eq:actual_letf_explicit_solution}
\end{equation}
The discounted processes $e^{-rt}S_t$ and $e^{-rt}L_t$ are positive local martingales, hence supermartingales, and for $0<T\leq T_*$ they are martingales on $[0,T]$ if and only if
\begin{equation}
 \mathbb E[e^{J_T-I_T/2}]=1,\qquad
 \mathbb E[e^{\alpha J_T-\alpha^2 I_T/2}]=1.
 \label{eq:letf_martingale_condition}
\end{equation}
The second condition does not follow from the first in general; under it, the LETF forward price for maturity $\tau$ is $L_t e^{r\tau}$. Moreover,
\begin{equation}
 \begin{aligned}
 \mathrm d\langle\log L\rangle_t&=\alpha^2\phi^2(v_t)\,\mathrm dt,\\
 \mathrm d\langle\log L,v\rangle_t&=\alpha\rho\phi(v_t)\xi(v_t)\,\mathrm dt,
 \end{aligned}
 \label{eq:letf_factor_covariation}
\end{equation}
so leverage scales return volatility by $|\alpha|$ and inverse leverage reverses the sign of the return--factor covariation.

\subsection{The No-Drag Benchmark and Valuation}
\label{subsec:admissible_scope}

Combining \eqref{eq:actual_letf_explicit_solution} gives the pathwise leverage identity of \citet{avellaneda2010path} (see also \citealp{leung2017long,leung2017implied}):
\begin{equation}
 \frac{L_t}{\ell}=\left(\frac{S_t}{s}\right)^\alpha e^{(1-\alpha)rt-c_\alpha I_t}.
 \label{eq:letf_power_representation}
\end{equation}
Removing the integrated-variance factor defines the hypothetical no-drag benchmark
\begin{equation}
 \begin{aligned}
 \widetilde L_t&=\ell\left(\frac{S_t}{s}\right)^\alpha e^{(1-\alpha)rt},
 \\ \text{so that}\quad
 \log\frac{\widetilde L_t}{L_t}&=c_\alpha I_t.
 \end{aligned}
 \label{eq:no_drag_benchmark}
\end{equation}
Thus $\widetilde L_t\geq L_t$ whenever $\alpha>1$ or $\alpha<0$ ($c_\alpha>0$), with strict inequality when $I_t>0$; the paths agree for $\alpha\in\{0,1\}$ and the ordering reverses for $0<\alpha<1$. By It\^o's formula,
\begin{equation}
 \begin{aligned}
 \frac{\mathrm d\widetilde L_t}{\widetilde L_t}&=b(v_t)\,\mathrm dt+\alpha\phi(v_t)\,\mathrm dW_t^1,\\
 b(v)&=r+c_\alpha\phi^2(v).
 \end{aligned}
 \label{eq:no_drag_sde}
\end{equation}
Hence $\widetilde L$ has the same instantaneous variance and factor covariation as $L$ but carries the state-dependent drift $b(v)$. Because $\widetilde L$ is not a traded asset, its $\mathbb Q$-drift need not equal $r$; we value any payoff on $\widetilde L$ by its $\mathbb Q$-expectation discounted at $r$ and call $b$ its carry (the LETF has constant carry $r$). In particular, $\widetilde L_t e^{r\tau}$ need not equal the conditional expectation of $\widetilde L_T$; Section~\ref{sec:carry_iv} introduces the state-dependent multiplier that replaces it.

At maturity $T\in(0,T_*]$, $\widetilde L_T=\ell e^{(1-\alpha)rT}(S_T/s)^\alpha$ depends only on $S_T$. A European payoff $f(\widetilde L_T)$ is therefore a European payoff on $S_T$, whose value is determined by the risk-neutral terminal law of $S_T$ and hence observable from European option prices on the underlying \citep{breeden1978prices}, whereas $L_T$ depends jointly on $(S_T,I_T)$.

\begin{assumption}
\label{ass:admissibility}
Fix $\alpha\ne0$, $|\rho|<1$, and a finite horizon $T_*>0$.
\begin{enumerate}[label=(\roman*)]
\item \emph{State space and strong solution.} For every initial factor state $v\in\mathcal I$ considered below, the factor SDE in \eqref{eq:general_sv_model} has a unique non-explosive strong solution on $[0,T_*]$ taking values in the open interval $\mathcal I$, with $\int_0^{T_*}\phi^2(v_u)\,\mathrm du<\infty$ almost surely.
\item \emph{Local regularity and nondegeneracy.} On an open neighborhood $U\Subset\mathcal I$,
\[
\begin{gathered}
\phi\in C^5(U),\quad \xi\in C^4(U),\quad \beta\in C^3(U),\quad b\in C^4(U),\\
\phi(v)\xi(v)\ne0\quad(v\in U).
\end{gathered}
\]
\item \emph{True martingale conditions.} The conditions \eqref{eq:letf_martingale_condition} hold with $T=T_*$.
\item \emph{No-drag moment and multiplier finiteness.} Whenever a no-drag value is considered,
\begin{equation}
\mathbb E_v\!\left[\left(\frac{S_\tau}{S_0}\right)^\alpha\right]<\infty,\qquad 0\leq\tau\leq T_*.
\label{eq:finite_multiplier_condition}
\end{equation}
More generally, for any carry $b$ in Section~\ref{sec:carry_iv}, the multiplier $H(\tau,v)$ in \eqref{eq:carry_multiplier_definition} is finite on $[0,T_*]$.
\end{enumerate}
\end{assumption}

\begin{remark}
\label{rem:moment_explosion}
Condition \eqref{eq:finite_multiplier_condition} restricts the admissible models when $\alpha>1$ or $\alpha<0$. In the lognormal SABR model ($\phi(v)=v$, $\beta=0$, $\xi(v)=\eta v$, $\eta>0$), $\mathbb E_v[(S_\tau/S_0)^\alpha]=\infty$ for every $\tau>0$ whenever $\alpha>1$ and $\rho>-\sqrt{(\alpha-1)/\alpha}$, whereas it is finite for all $\tau>0$ when $\alpha>1$ and $\rho\leq-\sqrt{(\alpha-1)/\alpha}$ \citep{lions2007correlations}. By contrast, the Stein--Stein, Heston, and $3/2$ models satisfy \eqref{eq:finite_multiplier_condition} under explicit parameter conditions (Appendix~\ref{app:admissibility_proofs}): the explosion time $T^*(\alpha)\in(0,\infty]$ can be finite or infinite in Stein--Stein and Heston \citep{andersen2007moment}, whereas in $3/2$ it is either zero or infinite \citep[Section~9]{gerhold2019moment}.
\end{remark}

Condition \eqref{eq:finite_multiplier_condition} is the integrability of $\widetilde L_\tau$. When $c_\alpha>0$ and \eqref{eq:finite_multiplier_condition} holds at $\tau=T_*$, the second martingale condition in \eqref{eq:letf_martingale_condition} follows from the first: putting $Z_t=e^{-rt}S_t/s$, convexity of $z\mapsto z^\alpha$ on $(0,\infty)$ and the conditional Jensen inequality give
\[
0\leq\frac{e^{-rt}L_t}{\ell}=Z_t^\alpha e^{-c_\alpha I_t}\leq Z_t^\alpha\leq\mathbb E\bigl[Z_{T_*}^\alpha\mid\mathcal F_t\bigr],\qquad 0\leq t\leq T_*,
\]
and likewise at stopping times bounded by $T_*$, so $e^{-rt}L_t$ is of class~(D) and hence a martingale. For $0<\alpha<1$, $c_\alpha<0$ and both conditions are needed.

\section{Implied Volatility under a Factor-Dependent Carry}
\label{sec:carry_iv}

Because $L$ and $\widetilde L$ share the return loading $\alpha\phi$ and differ only in drift, we treat a general factor-dependent carry $b(v)$ using a forward multiplier, derive the IV PDE and its short-maturity triangular expansion, and specialize to $L$ and $\widetilde L$ in Section~\ref{subsec:letf_benchmark}.

\subsection{Carry, Multiplier, and Forward Normalization}
\label{subsec:carry_forward}

Let $b\colon\mathcal I\to\mathbb R$ be measurable with $\int_0^{T_*}|b(v_u)|\,\mathrm du<\infty$ a.s., and consider
\begin{equation}
 \frac{\mathrm dX_t}{X_t}=b(v_t)\,\mathrm dt+\alpha\phi(v_t)\,\mathrm dW_t^1,\qquad X_0=\ell>0,
 \label{eq:general_carry_sde}
\end{equation}
so that $X_t=\ell e^{\int_0^t b(v_u)\,\mathrm du-\tfrac12\alpha^2 I_t+\alpha J_t}$. For maturity $T>t$ and time to maturity $\tau=T-t$, the call value discounted at $r$ is
\begin{equation}
\label{eq:carry_call_value}
C^X(\tau,\ell,v;K)=e^{-r\tau}\mathbb E^{\mathbb Q}\bigl[(X_T-K)^+\mid X_t=\ell,\,v_t=v\bigr].
\end{equation}
Define the forward multiplier (with values in $(0,\infty]$) by
\begin{equation}
\label{eq:carry_multiplier_definition}
\begin{gathered}
H(\tau,v)=\mathbb E_v\!\left[e^{\int_0^\tau b(v_u)\,\mathrm du-\tfrac12\alpha^2 I_\tau+\alpha J_\tau}\right],\\
0\leq\tau\leq T_*.
\end{gathered}
\end{equation}
When $H$ is finite, the Markov property gives $H(0,v)=1$ and the conditional forward
\begin{equation}
\label{eq:carry_conditional_forward}
F_t^X(T):=\mathbb E^{\mathbb Q}[X_T\mid\mathcal F_t]=X_t H(T-t,v_t).
\end{equation}
In Sections~\ref{subsec:carry_forward}--\ref{subsec:multiplier_approximation}, $H$ and $G:=\log H$ denote the multiplier of the general carry $b$; when $L$ and $\widetilde L$ are compared simultaneously, we distinguish their multipliers as $H^L(s,w)=e^{rs}$ and $H^{\widetilde L}=H$.

\begin{assumption}
\label{ass:regularity}
For each compact interval $\mathcal K\subset U$ of positive length under consideration, there exist $\delta>0$ and $\tau_0\in(0,T_*]$ such that, with $\mathcal D=[-\delta,\delta]\times\mathcal K$:
\begin{enumerate}[label=(\roman*)]
\item $C^X$ in \eqref{eq:carry_call_value} is continuous up to $\tau=0$ and $C^{1,2}$ for $\tau>0$ jointly in $(\ell,v)$.
\item $G:=\log H\in C^4([0,\tau_0]\times\mathcal K)$.
\item In the normalized log-moneyness $z$ of Section~\ref{subsec:carry_pricing_pde}, every partial derivative $\partial_\tau^j D_{z,v}^\beta\sigma^X$ of parabolic weight $2j+|\beta|\leq6$ extends continuously to $[0,\tau_0]\times\mathcal D$, and $\sigma^X(0,0,v)>0$ for all $v\in\mathcal K$.
\end{enumerate}
\end{assumption}

\begin{proposition}
\label{prop:multiplier_equation}
Under Assumptions~\ref{ass:admissibility} and~\ref{ass:regularity}(ii), on $(0,\tau_0]\times\operatorname{int}\mathcal K$ the multiplier satisfies $H(0,v)=1$ and
\begin{equation}
\label{eq:multiplier_pde}
H_\tau=b(v)H+\bigl[\beta(v)+\rho\alpha\phi(v)\xi(v)\bigr]H_v+\tfrac12\xi^2(v)H_{vv}.
\end{equation}
\end{proposition}

\begin{proof}
Fix $T\in(0,\tau_0]$, $t<T$, $v\in\operatorname{int}\mathcal K$, an open interval $U'$ with $v\in U'\Subset\operatorname{int}\mathcal K$, and $\varepsilon\in(0,T-t)$, and put $\eta=\inf\{u\geq t:v_u\notin U'\}\wedge(T-\varepsilon)>t$ a.s. By \eqref{eq:carry_conditional_forward}, $F_u^X(T)=X_u H(T-u,v_u)$ is a martingale, hence so is its stopped version on $[t,\eta]$. By Assumption~\ref{ass:regularity}(ii), It\^o's formula applies on $[t,\eta]$ and shows that the drift of $X_u H(T-u,v_u)$ divided by $X_u$ is
\[
b(v)H-H_\tau+\bigl[\beta(v)+\rho\alpha\phi(v)\xi(v)\bigr]H_v+\tfrac12\xi^2(v)H_{vv}
\]
evaluated at $(T-u,v_u)$. Because a continuous martingale has zero finite-variation part and $X>0$, dividing the integral over $[t,u\wedge\eta]$ by $u-t$ and letting $u\downarrow t$ gives \eqref{eq:multiplier_pde}.
\end{proof}

In terms of $G=\log H$ (so $H_v/H=G_v$ and $H_{vv}/H=G_{vv}+G_v^2$), \eqref{eq:multiplier_pde} becomes
\begin{equation}
\label{eq:log_multiplier_pde}
\begin{aligned}
G_\tau&=b(v)+\bigl[\beta(v)+\rho\alpha\phi(v)\xi(v)\bigr]G_v\\
&\quad+\tfrac12\xi^2(v)(G_{vv}+G_v^2),\quad G(0,v)=0.
\end{aligned}
\end{equation}
Up to the stopping time $\eta$ above, \eqref{eq:multiplier_pde} and It\^o's formula yield
\begin{equation}
\label{eq:carry_forward_dynamics}
\frac{\mathrm dF_t^X(T)}{F_t^X(T)}=\alpha\phi(v_t)\,\mathrm dW_t^1+\xi(v_t)G_v(T-t,v_t)\,\mathrm dW_t^2.
\end{equation}
Define the effective variance and return--factor covariation
\begin{equation}
\label{eq:effective_variance_A}
\begin{aligned}
A(\tau,v)&=\alpha^2\phi^2(v)+2\rho\alpha\phi(v)\xi(v)G_v(\tau,v)\\
&\quad+\xi^2(v)G_v^2(\tau,v),\\
Q(\tau,v)&=\rho\alpha\phi(v)\xi(v)+\xi^2(v)G_v(\tau,v).
\end{aligned}
\end{equation}
Their covariance determinant is $A\xi^2-Q^2=\alpha^2\phi^2\xi^2(1-\rho^2)>0$ on $U$, so the forward normalization preserves nondegeneracy.

\subsection{Pricing and Implied-Volatility Equations}
\label{subsec:carry_pricing_pde}

Define the multiplier-normalized forward log-moneyness and its process (for fixed $T,K$) by
\begin{equation}
\label{eq:carry_log_moneyness}
\begin{aligned}
z&=\log\left(\frac{K}{\ell H(\tau,v)}\right),\\
z_u&=\log\left(\frac{K}{X_u H(T-u,v_u)}\right),\quad t\leq u\leq T.
\end{aligned}
\end{equation}
Up to $\eta$, \eqref{eq:carry_forward_dynamics} gives
\begin{equation}
\label{eq:carry_log_moneyness_dynamics}
\begin{aligned}
\mathrm dz_u&=\tfrac12 A(T-u,v_u)\,\mathrm du-\alpha\phi(v_u)\,\mathrm dW_u^1\\
&\quad-\xi(v_u)G_v(T-u,v_u)\,\mathrm dW_u^2,
\end{aligned}
\end{equation}
with $\mathrm d\langle z\rangle_u=A(T-u,v_u)\,\mathrm du$ and $\mathrm d\langle z,v\rangle_u=-Q(T-u,v_u)\,\mathrm du$. Normalizing the call price by the discounted strike,
\begin{equation}
\label{eq:carry_normalized_expectation}
\begin{aligned}
U^X(\tau,z,v)&:=\frac{C^X(\tau,\ell,v;K)}{Ke^{-r\tau}}\\
&=\mathbb E^{\mathbb Q}\bigl[(e^{-z_T}-1)^+\mid z_t=z,\,v_t=v\bigr],
\end{aligned}
\end{equation}
with terminal condition $U^X(0,z,v)=(e^{-z}-1)^+$ since $H(0,\cdot)=1$.

\begin{proposition}
\label{prop:normalized_price_pde}
Under Assumptions~\ref{ass:admissibility} and~\ref{ass:regularity}(i)--(ii), for $\tau\in(0,\tau_0]$ and $v\in\operatorname{int}\mathcal K$,
\begin{equation}
\label{eq:carry_normalized_price_pde}
\begin{aligned}
0&=-U_\tau^X+\tfrac12 A(\tau,v)(U_z^X+U_{zz}^X)+\beta(v)U_v^X\\
&\quad+\tfrac12\xi^2(v)U_{vv}^X-Q(\tau,v)U_{zv}^X.
\end{aligned}
\end{equation}
\end{proposition}

\begin{proof}
Since $\ell=Ke^{-z}/H(\tau,v)$, Assumption~\ref{ass:regularity}(i)--(ii) makes $U^X\in C^{1,2}$ for $\tau>0$. By \eqref{eq:carry_normalized_expectation}, $U^X(T-u,z_u,v_u)$ is a martingale, and applying the two-dimensional It\^o formula up to $\eta$ as in the proof of Proposition~\ref{prop:multiplier_equation} shows that its continuous drift—the right-hand side of \eqref{eq:carry_normalized_price_pde}—vanishes.
\end{proof}

Let $N$ and $n=N'$ be the standard normal distribution function and density. For $w>0$, define the normalized Black function $\mathcal B(z,w)=e^{-z}N(d_1)-N(d_2)$ with $d_1=-z/w+w/2$ and $d_2=d_1-w$, whose total-volatility vega is $\mathcal B_w(z,w)=e^{-z}n(d_1)>0$. By Lemma~\ref{lem:strict_black_bounds}, $(e^{-z}-1)^+<U^X(\tau,z,v)<e^{-z}$ for every $\tau>0$ and $z\in\mathbb R$, so there is a unique implied volatility $\sigma^X(\tau,z,v)>0$ satisfying $U^X(\tau,z,v)=\mathcal B(z,\sigma^X\sqrt\tau)$. Writing the discounted Black call value as
\begin{equation}
\label{eq:discounted_black_value}
C^B(F,K,r,\tau,s)=Ke^{-r\tau}\mathcal B\bigl(\log(K/F),\,s\sqrt\tau\bigr),
\end{equation}
we have $C^X=C^B(\ell H(\tau,v),K,r,\tau,\sigma^X)$. Since $\mathcal B_w>0$, $\sigma^X\in C^{1,2}$ for $\tau>0$ by the implicit function theorem. Direct differentiation yields
\begin{equation}
\label{eq:normalized_black_derivative_identities}
\begin{aligned}
\mathcal B_z+\mathcal B_{zz}&=\frac{\mathcal B_w}{w},\\
\mathcal B_{zw}&=\mathcal B_w\Bigl(-\frac{z}{w^2}-\frac12\Bigr),\\
\mathcal B_{ww}&=\mathcal B_w\Bigl(\frac{z^2}{w^3}-\frac{w}{4}\Bigr).
\end{aligned}
\end{equation}

\begin{theorem}[Implied-volatility PDE]
\label{thm:carry_iv_pde}
Under Assumptions~\ref{ass:admissibility} and~\ref{ass:regularity}(i)--(ii), $\sigma=\sigma^X(\tau,z,v)$ satisfies, for $\tau\in(0,\tau_0]$ and $v\in\operatorname{int}\mathcal K$,
\begin{equation}
\label{eq:carry_iv_pde}
\begin{aligned}
0=\mathcal S[\sigma]:={}&-\sigma^3\sigma_\tau\tau-\tfrac12\sigma^4\\
&+\tfrac12 A(\tau,v)\bigl[\sigma^2-2z\sigma\sigma_z+z^2\sigma_z^2\\
&\quad-\tfrac14\sigma^4\sigma_z^2\tau^2+\sigma^3\sigma_{zz}\tau\bigr]\\
&+\beta(v)\sigma^3\sigma_v\tau\\
&+\tfrac12\xi^2(v)\bigl[z^2\sigma_v^2\\
&\quad-\tfrac14\sigma^4\sigma_v^2\tau^2+\sigma^3\sigma_{vv}\tau\bigr]\\
&-Q(\tau,v)\bigl[-z\sigma\sigma_v-\tfrac12\sigma^3\sigma_v\tau\\
&\quad+z^2\sigma_z\sigma_v-\tfrac14\sigma^4\sigma_z\sigma_v\tau^2+\sigma^3\sigma_{zv}\tau\bigr].
\end{aligned}
\end{equation}
\end{theorem}

The chain-rule derivation is recorded in Appendix~\ref{app:iv_pde}. Apart from the definition of $z$, the carry enters \eqref{eq:carry_iv_pde} solely through $G_v$ in $A$ and $Q$.

\subsection{Short-Maturity Expansion and Triangular Recurrence}
\label{subsec:short_maturity_expansion}

Under Assumption~\ref{ass:regularity}(iii), the zero-maturity limits
\begin{equation}
\label{eq:iv_boundary_functions}
\begin{aligned}
q^X(z,v)&:=\lim_{\tau\downarrow0}\sigma^X(\tau,z,v),\\
u^X(z,v)&:=\lim_{\tau\downarrow0}\partial_\tau\sigma^X(\tau,z,v),\\
\psi^X(z,v)&:=\lim_{\tau\downarrow0}\partial_\tau^2\sigma^X(\tau,z,v)
\end{aligned}
\end{equation}
satisfy $q^X\in C^6(\mathcal D)$, $u^X\in C^4(\mathcal D)$, $\psi^X\in C^2(\mathcal D)$, $\partial_\tau^3\sigma^X\in C^0([0,\tau_0]\times\mathcal D)$, and $0<\underline\sigma\leq\sigma^X\leq\overline\sigma<\infty$ on $[0,\tau_0]\times\mathcal D$ (after shrinking $\delta,\tau_0$ if needed). Assumption~\ref{ass:regularity}(iii) is a regularity condition on the IV itself rather than on the model coefficients; for a fixed initial state, \citet{pagliarani2017exact} obtain the parabolic Taylor expansion, while Assumption~\ref{ass:regularity}(iii) additionally requires continuous extension of factor derivatives on the fixed set $\mathcal D$. All constants below may depend on the model parameters and compact sets.

In the parabolic near-the-money scaling $z=O(\sqrt\tau)$, assign parabolic weight $i+2j$ to $z^i\tau^j$. Writing $p_{ij}(v)$ for the ordinary polynomial coefficients of
\begin{equation}
\label{eq:carry_iv_expansion}
P_n(\tau,z,v)=\sum_{i+2j\leq n}p_{ij}(v)z^i\tau^j,\qquad P_5^X:=P_5,
\end{equation}
the twelve terms of $P_5^X$ cover parabolic weights up to~$5$ (order $\tau^{5/2}$), leaving a remainder of weight~$6$ (order $\tau^3$). Under Assumption~\ref{ass:regularity}(iii), the partial derivatives at $z=0$,
\begin{equation}
\label{eq:iv_boundary_coefficients}
\sigma_{z^i\tau^j}(v):=\partial_z^i\partial_\tau^j\sigma^X(0,0,v)\qquad(i+2j\leq5),
\end{equation}
are related to the ordinary polynomial coefficients by $\sigma_{z^i\tau^j}=i!\,j!\,p_{ij}$ (so $p_{00}=\sigma_0$, $p_{10}=\sigma_z$, $p_{20}=\tfrac12\sigma_{zz}$, $p_{30}=\tfrac16\sigma_{zzz}$, $p_{40}=\tfrac1{24}\sigma_{zzzz}$, $p_{50}=\tfrac1{120}\sigma_{zzzzz}$, $p_{01}=\sigma_\tau$, $p_{11}=\sigma_{z\tau}$, $p_{21}=\tfrac12\sigma_{zz\tau}$, $p_{31}=\tfrac16\sigma_{zzz\tau}$, $p_{02}=\tfrac12\sigma_{\tau\tau}$, and $p_{12}=\tfrac12\sigma_{z\tau\tau}$). Throughout, $\sigma_{z^i\tau^j}$ denotes the factorial-scaled coefficient $i!\,j!\,p_{ij}$. Under Assumptions~\ref{ass:admissibility} and~\ref{ass:regularity} this equals the corresponding derivative in \eqref{eq:iv_boundary_coefficients}. Under Theorem~\ref{thm:short_maturity_accuracy}(ii) alone the notation refers only to the coefficient.

\begin{proposition}
\label{prop:recursive_coefficients}
Let $s=|\alpha\phi(v)|>0$, $c_0=\alpha\rho\phi\xi$, and $\mathcal S[f]$ be the operator in \eqref{eq:carry_iv_pde} with $G_v(\tau,\cdot)=\tau b_v+\tfrac12\tau^2\nu_v+O(\tau^3)$ (where $\nu$ is given by \eqref{eq:log_multiplier_second_derivative}).
\begin{enumerate}[label=(\roman*)]
\item \emph{Triangular recurrence.} For any weight-$n$ polynomial $h(\tau,z,v)=\sum_{i+2j=n}h_{ij}(v)z^i\tau^j$ ($n\geq1$), the weight-$n$ component of $\mathcal S[P_{n-1}+h]-\mathcal S[P_{n-1}]$ is $-s^3(h+zh_z+\tau h_\tau)+\tfrac12 s^5\tau h_{zz}$. Setting $p_{00}=s$ and $p_{k,-1}=0$, the triangular recurrence
\begin{equation}
\label{eq:triangular_recurrence}
\begin{aligned}
(i+j+1)s^3 p_{ij}&=[z^i\tau^j]\,\mathcal S[P_{n-1}]\\
&\quad+\tfrac12 s^5(i+2)(i+1)p_{i+2,j-1}
\end{aligned}
\end{equation}
solved for $n=1,\dots,5$ and, for each $n$, in increasing order of $j\in\{0,\dots,\lfloor n/2\rfloor\}$, uniquely determines all twelve coefficients $p_{ij}$ ($i+2j\leq5$) so that every term of parabolic weight at most~$5$ in $\mathcal S[P_5^X]$ vanishes. Under finite regularity, coefficient extraction in \eqref{eq:triangular_recurrence} uses only the terms that contribute through weight five. In particular, the term $\tau f_{vv}$ requires second factor derivatives only of coefficients of weight at most three.
\item \emph{Identification and explicit low-order formulas.} Under Assumptions~\ref{ass:admissibility} and~\ref{ass:regularity}, the classical derivatives \eqref{eq:iv_boundary_coefficients} satisfy $\sigma_{z^i\tau^j}=i!\,j!\,p_{ij}$ on $\operatorname{int}\mathcal K$. In particular,
\begin{equation}
\label{eq:first_second_moneyness_coefficients}
\begin{aligned}
\sigma_0&=|\alpha\phi|,\qquad
\sigma_z=\frac{c_0\sigma_{0,v}}{2\sigma_0^2},\\
\sigma_{zz}&=\frac{\xi^2\sigma_{0,v}^2}{3\sigma_0^3}-\frac{c_0^2\sigma_{0,v}^2}{2\sigma_0^5}+\frac{2c_0\sigma_{zv}}{3\sigma_0^2},
\end{aligned}
\end{equation}
\begin{equation}
\label{eq:time_coefficient}
\begin{aligned}
\sigma_\tau&=\frac{\sigma_0^2\sigma_{zz}}{4}+\frac{\beta\sigma_{0,v}}{2}+\frac{\xi^2\sigma_{0,vv}}{4}\\
&\quad+c_0\Bigl(\frac{\sigma_{0,v}}{4}-\frac{\sigma_{zv}}{2}+\frac{b_v}{2\sigma_0}\Bigr),
\end{aligned}
\end{equation}
\begin{equation}
\label{eq:mixed_coefficient}
\begin{aligned}
\sigma_{z\tau}={}&\frac{\sigma_0\sigma_z\sigma_{zz}}{2}+\frac{\sigma_0^2\sigma_{zzz}}{6}-\frac{3\sigma_\tau\sigma_z}{\sigma_0}\\
&+\beta\Bigl(\frac{\sigma_z\sigma_{0,v}}{\sigma_0}+\frac{\sigma_{zv}}{3}\Bigr)\\
&+\xi^2\Bigl(\frac{\sigma_z\sigma_{0,vv}}{2\sigma_0}+\frac{\sigma_{zvv}}{6}+\frac{b_v\sigma_{0,v}}{3\sigma_0^2}\Bigr)\\
&+c_0\Bigl[\frac{\sigma_\tau\sigma_{0,v}+\sigma_0\sigma_{\tau v}}{3\sigma_0^3}-\frac{\sigma_z\sigma_{zv}}{\sigma_0}\\
&\quad+\frac{\sigma_z\sigma_{0,v}}{2\sigma_0}+\frac{\sigma_{zv}}{6}-\frac{\sigma_{zzv}}{3}\Bigr],
\end{aligned}
\end{equation}
where $\sigma_{zzz}=6p_{30}$ is independent of the carry.
\end{enumerate}
\end{proposition}

The proof is given in Appendix~\ref{app:coefficients}. All six zero-maturity spatial coefficients $p_{i0}$ ($0\leq i\leq5$) are independent of the carry and are governed by the zero-order reduced PDE obtained from \eqref{eq:carry_iv_pde} as $\tau\downarrow0$:
\begin{equation}
\label{eq:reduced_iv_pde}
\begin{aligned}
0&=-\tfrac12\sigma^4+\tfrac12\alpha^2\phi^2(\sigma-z\sigma_z)^2+\tfrac12\xi^2 z^2\sigma_v^2\\
&\quad+\alpha\rho\phi\xi\,z(\sigma-z\sigma_z)\sigma_v.
\end{aligned}
\end{equation}
The carry derivatives enter only at $j\geq1$ (through $b_v$ and $\nu_v$ in $A$ and $Q$), while the level of $b$ enters only through $z$.

\subsection{Multiplier Approximation and European Pricing Accuracy}
\label{subsec:multiplier_approximation}

Define the differential operator $\mathcal D:=(\beta+\alpha\rho\phi\xi)\partial_v+\tfrac12\xi^2\partial_{vv}$. Under Assumption~\ref{ass:admissibility} and $G\in C^4([0,\tau_0]\times\mathcal K)$, evaluating \eqref{eq:log_multiplier_pde} and its first two $\tau$-derivatives at $\tau=0$ (using $G(0,\cdot)=0$ and Schwarz's theorem for $G_{v\tau}(0,\cdot)=b_v$, $G_{vv\tau}(0,\cdot)=b_{vv}$, $G_{v\tau\tau}(0,\cdot)=\nu_v$, $G_{vv\tau\tau}(0,\cdot)=\nu_{vv}$) yields
\begin{equation}
\label{eq:log_multiplier_second_derivative}
\begin{aligned}
G_\tau(0,v)&=b(v),\\
G_{\tau\tau}(0,v)&=\nu(v):=\mathcal Db(v),\\
G_{\tau\tau\tau}(0,v)&=\nu_2(v):=\mathcal D\nu(v)+\xi^2(v)\bigl(b'(v)\bigr)^2.
\end{aligned}
\end{equation}
Separately, because $G_{v\tau\tau\tau}\in C^0([0,\tau_0]\times\mathcal K)$, Taylor's formula in $\tau$ directly gives
\begin{equation}
\label{eq:Gv_taylor}
G_v(\tau,\cdot)=\tau b_v+\tfrac12\tau^2\nu_v+O(\tau^3)\qquad\text{in }C^0(\mathcal K),
\end{equation}
without differentiating the error bound for $G$ below. Set the third-order multiplier approximation to
\begin{equation}
\label{eq:third_order_log_multiplier}
\begin{aligned}
G^{[3]}(\tau,v)&=b(v)\tau+\tfrac12\nu(v)\tau^2+\tfrac16\nu_2(v)\tau^3,\\
H^{[3]}(\tau,v)&=e^{G^{[3]}(\tau,v)}.
\end{aligned}
\end{equation}

\begin{proposition}
\label{prop:multiplier_approximation_error}
Under Assumption~\ref{ass:admissibility} and $G\in C^4([0,\tau_0]\times\mathcal K)$, with $M_0:=\|G_{\tau\tau\tau\tau}\|_{C^0([0,\tau_0]\times\mathcal K)}<\infty$,
\begin{equation}
\label{eq:log_multiplier_Cj_error}
\begin{aligned}
\|G(\tau,\cdot)-G^{[3]}(\tau,\cdot)\|_{C^0(\mathcal K)}&\leq\frac{M_0}{24}\tau^4,\\
\frac{H(\tau,v)}{H^{[3]}(\tau,v)}&=1+O(\tau^4),\\
H(\tau,v)-H^{[3]}(\tau,v)&=O(\tau^4),
\end{aligned}
\end{equation}
uniformly on $\mathcal K$.
\end{proposition}

\begin{proof}
Integrating $G_{\tau\tau\tau}(s)-\nu_2$ three times in maturity from \eqref{eq:log_multiplier_second_derivative} gives
\[
\begin{aligned}
&\|G(\tau)-G^{[3]}(\tau)\|_{C^0(\mathcal K)}\\
&\quad\leq\frac12\int_0^\tau(\tau-s)^2\|G_{\tau\tau\tau}(s)-\nu_2\|_{C^0(\mathcal K)}\,\mathrm ds\\
&\quad\leq\frac{M_0}{2}\int_0^\tau(\tau-s)^2 s\,\mathrm ds=\frac{M_0}{24}\tau^4.
\end{aligned}
\]
Exponentiation and boundedness on $[0,\tau_0]\times\mathcal K$ give the estimates for $H$.
\end{proof}

For fixed $\ell>0$, define the exact and approximate forwards and log-moneynesses
\[
\begin{aligned}
F&=\ell H(\tau,v),\qquad F^{[3]}=\ell H^{[3]}(\tau,v),\\
z&=\log\frac{K}{F},\qquad z^{[3]}=\log\frac{K}{F^{[3]}}\\
&\qquad\qquad=z+G-G^{[3]}=z+O(\tau^4),
\end{aligned}
\]
and the practical approximations $\widehat\sigma_{[3]}^X:=P_5^X(\tau,z^{[3]},v)$ and $\widehat C^X:=C^B(F^{[3]},K,r,\tau,\widehat\sigma_{[3]}^X)$.

\begin{theorem}[Short-maturity IV and European pricing accuracy]
\label{thm:short_maturity_accuracy}
Fix a compact set of initial levels $\ell>0$, a compact factor interval $\mathcal K\subset U$, and $\lambda>0$, and let $P_5^X$ be the polynomial defined by the triangular recurrence \eqref{eq:triangular_recurrence}.
\begin{enumerate}[label=(\roman*)]
\item \emph{Classical regularity route.} Under Assumptions~\ref{ass:admissibility} and~\ref{ass:regularity}, on $[0,\tau_0]\times\mathcal D$,
\begin{equation}
\label{eq:uniform_weighted_error}
\bigl|\sigma^X-P_5^X\bigr|\leq C\bigl(|z|^6+\tau|z|^4+\tau^2|z|^2+\tau^3\bigr).
\end{equation}
Uniformly on $|z|\leq\lambda\sqrt\tau$ and $v\in\mathcal K$ for sufficiently small $\tau>0$, the IV error is $O(\tau^3)$, total-volatility error is $O(\tau^{7/2})$, total-variance error is $O(\tau^4)$, and exact-forward European call pricing has absolute error $O(\tau^{7/2})$ and relative error $O(\tau^3)$. Replacing $(H,z)$ by $(H^{[3]},z^{[3]})$ preserves these rates: uniformly on $|z|\leq\lambda\sqrt\tau$ and $v\in\mathcal K$,
\begin{equation}
\label{eq:practical_price_error}
\begin{aligned}
\sigma^X(\tau,z,v)-\widehat\sigma_{[3]}^X&=O(\tau^3),\\
\bigl|\widehat C^X-C^X\bigr|&\leq C_1\tau^{7/2}+C_2\tau^4,
\end{aligned}
\end{equation}
so the relative European pricing error remains $O(\tau^3)$.
\item \emph{Smooth-coefficient route.} Suppose instead that Assumption~\ref{ass:admissibility} holds with $\phi,\xi,\beta,b\in C^\infty(U)$, and let $\mathcal K\subset\operatorname{int}\mathcal K'\subset\mathcal K'\subset U$ be compact intervals such that $G\in C^4([0,\tau_0]\times\mathcal K')$ for some $\tau_0>0$ (without assuming Assumption~\ref{ass:regularity}(iii)). Then there exist $C<\infty$ and $\tau_1>0$ such that
\begin{equation}
\label{eq:smooth-iv-bound}
\begin{gathered}
\bigl|\sigma^X(\tau,z,v)-P_5^X(\tau,z,v)\bigr|\leq C\tau^3,\\
0<\tau\leq\tau_1,\quad|z|\leq\lambda\sqrt\tau,\quad v\in\mathcal K,
\end{gathered}
\end{equation}
and all exact- and approximate-forward IV and pricing bounds of part~(i) on $|z|\leq\lambda\sqrt\tau$ hold. In particular, part~(ii) applies to the Stein--Stein, Heston, and $3/2$ models of Section~\ref{subsec:model_specializations} on every compact $\mathcal K\subset(0,\infty)$ under the multiplier conditions of Propositions~\ref{prop:stein_multiplier_verified}, \ref{prop:heston_multiplier_verified}, and~\ref{prop:threehalf_multiplier_verified}.
\end{enumerate}
\end{theorem}

\begin{proof}[Proof of Theorem~\ref{thm:short_maturity_accuracy}(i)]
Write $f=\sigma^X$, $q=q^X$, $u=u^X$, $\psi=\psi^X$. Under Assumption~\ref{ass:regularity}(iii), $L_q=\|\partial_z^6 q\|_{C^0(\mathcal D)}$, $L_u=\|\partial_z^4 u\|_{C^0(\mathcal D)}$, $L_\psi=\|\partial_z^2\psi\|_{C^0(\mathcal D)}$, and $L_t=\|\partial_\tau^3 f\|_{C^0([0,\tau_0]\times\mathcal D)}$ are finite. Separate Taylor expansions give $|f-q-\tau u-\tfrac12\tau^2\psi|\leq\tfrac{L_t}{6}\tau^3$ together with
\[
\begin{aligned}
\Bigl|q-\sum_{j=0}^5\frac{\partial_z^j q(0,v)}{j!}z^j\Bigr|&\leq\frac{L_q}{720}|z|^6,\\
\Bigl|u-\sum_{j=0}^3\frac{\partial_z^j u(0,v)}{j!}z^j\Bigr|&\leq\frac{L_u}{24}|z|^4,\\
\bigl|\psi-\psi(0,v)-\psi_z(0,v)z\bigr|&\leq\frac{L_\psi}{2}|z|^2.
\end{aligned}
\]
Summing yields \eqref{eq:uniform_weighted_error}, hence $|\sigma^X-P_5^X|=O(\tau^3)$ on $|z|\leq\lambda\sqrt\tau$, where $\sigma^X$ and $P_5^X$ stay in a common compact positive interval for small $\tau$. Since $0<\partial_s C^B(F,K,r,\tau,s)=e^{-r\tau}Fn(d_1)\sqrt\tau\leq e^{-r\tau}F\sqrt{\tau/(2\pi)}$, the exact-forward absolute price error is $O(\tau^{7/2})$. Setting $\kappa=z/\sqrt\tau$,
\[
\frac{C^B(F,K,r,\tau,s)}{e^{-r\tau}F\sqrt\tau}=s\,n(\kappa/s)-\kappa N(-\kappa/s)+O(\sqrt\tau)
\]
is bounded below by a positive constant on compact $(\kappa,s)$, so $C^X\geq c\sqrt\tau$ and the relative error is $O(\tau^3)$.

For the approximate forward, Proposition~\ref{prop:multiplier_approximation_error} gives $z^{[3]}-z=O(\tau^4)$ and $F^{[3]}-F=O(\tau^4)$. Boundedness of $\partial_z P_5^X$ gives $|\sigma^X-\nobreak \widehat\sigma_{[3]}^X|\leq|\sigma^X-P_5^X|+C|z^{[3]}-z|=O(\tau^3)$. Decomposing
\[
\begin{aligned}
\widehat C^X-C^X&=\bigl[C^B(F^{[3]},\widehat\sigma_{[3]}^X)-C^B(F,\widehat\sigma_{[3]}^X)\bigr]\\
&\quad+\bigl[C^B(F,\widehat\sigma_{[3]}^X)-C^B(F,\sigma^X)\bigr],
\end{aligned}
\]
using $0\leq\partial_F C^B\leq e^{-r\tau}$ and $\partial_s C^B=O(\sqrt\tau)$ yields \eqref{eq:practical_price_error}, and dividing by $C^X\geq c\sqrt\tau$ preserves the $O(\tau^3)$ relative error.
\end{proof}

The proof of Theorem~\ref{thm:short_maturity_accuracy}(ii) is given in Appendix~\ref{app:smooth_bounds}. For the three concrete models below, the error bounds are established under the hypotheses of Theorem~\ref{thm:short_maturity_accuracy}(ii), without assuming the fixed-neighborhood extension in Assumption~\ref{ass:regularity}(iii).

\begin{remark}
\label{rem:forward_reinversion}
If a fixed call price $C=C^B(F,K,r,\tau,s)$ in $|z|\leq\lambda\sqrt\tau$ (with $s$ in a fixed compact subset of $(0,\infty)$) is inverted at $F^{[3]}$ with $\log(F^{[3]}/F)=O(\tau^4)$, the mean value theorem gives $\widetilde s-s=-(\partial_F C^B/\partial_s C^B)(F^{[3]}-F)=O(\tau^{7/2})$, since $\partial_F C^B=O(1)$ while $\partial_s C^B\geq c\sqrt\tau$. This half-order loss is sharp (e.g., $F=K=1$, $r=0$, $F^{[3]}=e^{c\tau^4}$, $c\ne0$) and remains of higher order than the $O(\tau^3)$ bound in Theorem~\ref{thm:short_maturity_accuracy}.
\end{remark}

\subsection{The LETF and the No-Drag Benchmark}
\label{subsec:letf_benchmark}

Both processes of Section~\ref{sec:sv_letf} have the form \eqref{eq:general_carry_sde}: $X=L$ for $b\equiv r$ and $X=\widetilde L$ for $b=r+c_\alpha\phi^2$. We write $C^L,U^L,\sigma^L$ and $C^{ND},U^{ND},\sigma^{ND}$ for the corresponding values and implied volatilities.
For $L$, the martingale condition \eqref{eq:letf_martingale_condition} gives $H^L(\tau,v)=e^{r\tau}$, $G^L(\tau,v)=r\tau$, $b_v=0$, and forward log-moneyness $x=\log(K/(\ell e^{r\tau}))$; thus $A=\alpha^2\phi^2$, $Q=\rho\alpha\phi\xi$, and, under the hypotheses of Theorem~\ref{thm:carry_iv_pde}, $\sigma^L$ solves the standard stochastic-volatility IV PDE with loading $|\alpha|\phi$ and sign-adjusted correlation $\rho_\alpha:=\operatorname{sgn}(\alpha)\rho$.
For $\widetilde L$, $H^{\widetilde L}(\tau,v)=e^{(1-\alpha)r\tau}\mathbb E_v[(S_\tau/S_0)^\alpha]<\infty$ by Assumption~\ref{ass:admissibility}(iv), $b\in C^4(U)$, and $\overline y=\log(K/(\ell H^{\widetilde L}(\tau,v)))$. We write $\sigma_{x^i\tau^j}$ for the factorial-scaled LETF coefficients and $\sigma_{\overline y^i\tau^j}^{ND}$ for those of the benchmark (which coincide with the boundary derivatives \eqref{eq:iv_boundary_coefficients} under Assumptions~\ref{ass:admissibility} and~\ref{ass:regularity}).

\begin{corollary}
\label{cor:letf_benchmark_coefficients}
Let the hypotheses of Theorem~\ref{thm:short_maturity_accuracy}(i) or~(ii) hold for both $L$ and $\widetilde L$.
\begin{enumerate}[label=(\roman*)]
\item The LETF coefficients are obtained from \eqref{eq:triangular_recurrence} with $z=x$ and $b_v=0$.
\item All six zero-maturity spatial coefficients coincide: $\sigma_{\overline y^i}^{ND}=\sigma_{x^i}$ ($0\leq i\leq5$). With $b=r+c_\alpha\phi^2$, the leading maturity and mixed differences $\Delta_\tau:=\sigma_\tau^{ND}-\sigma_\tau$ and $\Delta_{x\tau}:=\sigma_{\overline y\tau}^{ND}-\sigma_{x\tau}$ are
\begin{equation}
\label{eq:no_drag_time_coefficient}
\begin{aligned}
\Delta_\tau&=\frac{c_0 b_v}{2\sigma_0},\\
\Delta_{x\tau}&=\frac{c_0\,\partial_v(\sigma_0\Delta_\tau)}{3\sigma_0^3}-\frac{3\sigma_x\Delta_\tau}{\sigma_0}+\frac{\xi^2 b_v\sigma_{0,v}}{3\sigma_0^2}.
\end{aligned}
\end{equation}
On $\phi(v)>0$ (where $\sigma_0=|\alpha|\phi$, $c_0=|\alpha|\rho_\alpha\phi\xi$, and $b_v=2c_\alpha\phi\phi'$), these simplify to
\begin{align}
\Delta_\tau&=\tfrac12\rho_\alpha\xi b_v=c_\alpha\rho_\alpha\xi\phi\phi',
\label{eq:no_drag_time_correction_simplified}\\
\Delta_{x\tau}&=\operatorname{sgn}(\alpha)(\alpha-1)\Bigl[\frac{(4-5\rho_\alpha^2)\xi^2(\phi')^2}{12\phi}\notag\\
&\qquad+\frac{\rho_\alpha^2\xi\xi'\phi'}{6}+\frac{\rho_\alpha^2\xi^2\phi''}{6}\Bigr].
\label{eq:no_drag_mixed_correction_simplified}
\end{align}
\end{enumerate}
\end{corollary}

\begin{proof}
Part~(i) and $\sigma_{\overline y^i}^{ND}=\sigma_{x^i}$ follow from Proposition~\ref{prop:recursive_coefficients}. Subtracting the two instances of \eqref{eq:time_coefficient} and \eqref{eq:mixed_coefficient} cancels all carry-independent terms, leaving \eqref{eq:no_drag_time_coefficient}. On $\phi>0$, substituting $\sigma_0=|\alpha|\phi$, $\sigma_x=\rho_\alpha\xi\phi'/(2\phi)$, and $b_v=\alpha(\alpha-1)\phi\phi'$ yields $\Delta_\tau=\tfrac12\rho_\alpha\xi b_v$ and $\Delta_{x\tau}=\frac{\xi}{12|\alpha|\phi^2}[2\rho_\alpha^2(\phi\xi b_v)'+(4-9\rho_\alpha^2)\xi\phi' b_v]$, which expands to \eqref{eq:no_drag_mixed_correction_simplified}.
\end{proof}

We set $\widehat\sigma^L=P_5^L$, $\widehat\sigma^{ND}=P_5^{ND}$, $\overline y^{[3]}=\log(K/(\ell H^{[3]}(\tau,v)))$, $\widehat\sigma_{[3]}^{ND}=\widehat\sigma^{ND}(\tau,\overline y^{[3]},v)$, and $\widehat C^{ND}=C^B(\ell H^{[3]},K,r,\tau,\widehat\sigma_{[3]}^{ND})$. In Sections~\ref{sec:drag_effects} and~\ref{sec:numerical_analysis}, unadorned $H,G,\nu,\nu_2,H^{[3]},G^{[3]}$ refer to the benchmark $\widetilde L$, while $H^X$ denotes the multiplier of $X\in\{L,\widetilde L\}$ whenever both processes appear together.

\subsection{Model Specializations: Stein--Stein, Heston, and \texorpdfstring{$3/2$}{3/2}}
\label{subsec:stein_stein}
\label{subsec:model_specializations}

We specialize the expansion and multiplier approximation to three $C^\infty$ stochastic volatility models verified under Theorem~\ref{thm:short_maturity_accuracy}(ii) in Appendix~\ref{app:admissibility_proofs}. The eighteen remaining weight-$4$ and weight-$5$ maturity coefficients ($\sigma_{xx\tau},\sigma_{xxx\tau},\sigma_{\tau\tau},\sigma_{x\tau\tau},\Delta_{\tau\tau},\Delta_{x\tau\tau}$) are collected in Appendix~\ref{app:model_weight45} and verified symbolically and numerically against \eqref{eq:triangular_recurrence}.

\subsubsection*{Stein--Stein and Heston models in the common coordinate $u=\phi(v)$}
Consider the correlated Stein--Stein model \citep{stein1991stock,schobel1999stochastic} and the Heston model \citep{heston1993closed}:
\begin{align}
&\begin{aligned}
\text{Stein--Stein:}\enspace &\phi(v)=v,\quad \beta(v)=a(\theta-v),\\
&\xi(v)=\xi,\quad \mathcal I=\mathbb R\\
&(a,\xi>0,\;\theta,v_0\in\mathbb R),
\end{aligned} \label{eq:stein_stein_model_specification}\\
&\begin{aligned}
\text{Heston:}\enspace &\phi(v)=\sqrt v,\quad \beta(v)=\kappa(\theta-v),\\
&\xi(v)=\xi\sqrt v,\quad \mathcal I=(0,\infty)\\
&(\kappa,\theta,\xi,v_0>0,\;2\kappa\theta\geq\xi^2).
\end{aligned} \label{eq:heston_model_specification}
\end{align}
In the volatility coordinate $u=\phi(v)>0$, both models have return loading $\phi(u)=u$, benchmark carry $b=r+c_\alpha u^2$, and constant volatility-of-volatility $\widetilde\xi$:
\[
\begin{aligned}
\text{Stein--Stein: }&u=v,\;\widetilde\xi=\xi,\;\widetilde\beta(u)=a(\theta-u);\\
\text{Heston: }&u=\sqrt v,\;\widetilde\xi=\frac{\xi}{2},\;\widetilde\beta(u)=\frac{4\kappa\theta-\xi^2}{8u}-\frac{\kappa}{2}u,
\end{aligned}
\]
where Heston's drift $\widetilde\beta(u)$ includes the It\^o curvature term $-\xi^2/(8u)$. Because the zero-maturity spatial coefficients and first-order carry differences depend only on $(\phi,\widetilde\xi)$ (with $\widetilde\beta$ canceling in $\Delta_{x^i\tau}$), both models share the same formulas in $(u,\widetilde\xi)$:

\begin{proposition}
\label{prop:stein_stein_coefficients}
\label{prop:heston_coefficients}
For either \eqref{eq:stein_stein_model_specification} or \eqref{eq:heston_model_specification} with $v>0$ and $u=\phi(v)$, the six zero-maturity spatial coefficients of both $L$ and $\widetilde L$ and the four first-order carry differences are, with $(u,\widetilde\xi)=(v,\xi)$ for Stein--Stein and $(u,\widetilde\xi)=(\sqrt v,\xi/2)$ for Heston,
\begin{equation}
\label{eq:ss_heston_common}
\begin{aligned}
\sigma_0&=|\alpha|u,\\
\sigma_x&=\frac{\rho_\alpha\widetilde\xi}{2u},\\
\sigma_{xx}&=\frac{\widetilde\xi^2}{6|\alpha|u^3}(2-5\rho_\alpha^2),\\
\sigma_{xxx}&=\frac{\rho_\alpha\widetilde\xi^3}{2|\alpha|^2 u^5}(8\rho_\alpha^2-5),\\
\sigma_{xxxx}&=-\frac{\widetilde\xi^4}{30|\alpha|^3 u^7}(967\rho_\alpha^4-824\rho_\alpha^2+82),\\
\sigma_{xxxxx}&=\frac{\rho_\alpha\widetilde\xi^5}{6|\alpha|^4 u^9}(2201\rho_\alpha^4-2377\rho_\alpha^2+491),\\
\Delta_\tau&=c_\alpha\rho_\alpha\widetilde\xi u,\\
\Delta_{x\tau}&=\frac{c_\alpha\widetilde\xi^2}{6|\alpha|u}(4-5\rho_\alpha^2),\\
\Delta_{xx\tau}&=\frac{c_\alpha\rho_\alpha\widetilde\xi^3}{6|\alpha|^2 u^3}(23\rho_\alpha^2-18),\\
\Delta_{xxx\tau}&=-\frac{c_\alpha\widetilde\xi^4}{10|\alpha|^3 u^5}(302\rho_\alpha^4-293\rho_\alpha^2+36).
\end{aligned}
\end{equation}
By contrast, the LETF maturity coefficients and multiplier terms depend on the factor drift (including Heston's It\^o drift $-\xi^2/(8u)$):
\begin{enumerate}[label=(\roman*)]
\item \emph{Stein--Stein ($b=r+c_\alpha v^2$, $v>0$):}
\begin{equation}
\label{eq:stein_stein_maturity}
\begin{aligned}
\sigma_\tau&=\frac{|\alpha|\xi^2}{24v}(2+\rho_\alpha^2)+\frac{\rho_\alpha\xi|\alpha|^2 v}{4}+\frac{a|\alpha|(\theta-v)}{2},\\
\sigma_{x\tau}&=\frac{\rho_\alpha\xi}{48v^3}\bigl[4av^2-12a\theta v\\
&\quad-2|\alpha|\rho_\alpha\xi v^2+(2-9\rho_\alpha^2)\xi^2\bigr],\\
\nu&=c_\alpha\bigl[2av(\theta-v)+2\alpha\rho\xi v^2+\xi^2\bigr],\\
\nu_2&=2c_\alpha\bigl[a^2(\theta-v)(\theta-2v)\\
&\quad+a\alpha\rho\xi v(3\theta-4v)-a\xi^2\\
&\quad+2(c_\alpha+\alpha^2\rho^2)\xi^2 v^2+\alpha\rho\xi^3\bigr].
\end{aligned}
\end{equation}
\item \emph{Heston ($b=r+c_\alpha v$, $v>0$, $k_\alpha:=\kappa-\alpha\rho\xi$):}
\begin{equation}
\label{eq:heston_maturity}
\begin{aligned}
\sigma_\tau&=\frac{|\alpha|}{96\sqrt v}\bigl[24\kappa(\theta-v)\\
&\quad+12|\alpha|\rho_\alpha\xi v+(\rho_\alpha^2-4)\xi^2\bigr],\\
\sigma_{x\tau}&=-\frac{\rho_\alpha\xi}{384v^{3/2}}\bigl[40\kappa\theta-8\kappa v\\
&\quad+4|\alpha|\rho_\alpha\xi v+(9\rho_\alpha^2-12)\xi^2\bigr],\\
\nu&=c_\alpha(\kappa\theta-k_\alpha v),\\
\nu_2&=c_\alpha\bigl[-\kappa k_\alpha\theta+(k_\alpha^2+c_\alpha\xi^2)v\bigr].
\end{aligned}
\end{equation}
\end{enumerate}
\end{proposition}

\begin{remark}
\label{rem:stein_stein_local_coefficients}
In the Stein--Stein model, $v=0$ is singular. For initial state $v<0$, setting $u_t=-v_t$ and $\widehat W^i=-W^i$ ($i=1,2$) preserves the return law and $\rho$ while changing $\theta$ to $-\theta$, so all Stein--Stein formulas (including Appendix~\ref{app:model_weight45}) hold for $v<0$ upon replacing $(v,\theta)$ by $(-v,-\theta)$ simultaneously. This restricts only $v_0$; the factor path may cross zero.
\end{remark}

\subsubsection*{The $3/2$ model}
For the $3/2$ model \citep{carr2007new,drimus2012options},
\begin{equation}
\label{eq:threehalf_model_specification}
\begin{aligned}
\phi(v)&=\sqrt v,\qquad \beta(v)=v(\omega-\kappa v),\\
\xi(v)&=\xi v^{3/2},\qquad \mathcal I=(0,\infty),
\end{aligned}
\end{equation}
with $\omega,\kappa,\xi,v_0>0$. By It\^o's formula, $Y_t:=1/v_t$ solves the CIR equation $\mathrm dY_t=[(\kappa+\xi^2)-\omega Y_t]\,\mathrm dt-\xi\sqrt{Y_t}\,\mathrm dW_t^2$, whose Feller condition $2(\kappa+\xi^2)\geq\xi^2$ holds since $\kappa>0$, so $v_t$ stays strictly positive and non-explosive on $[0,\infty)$. We also assume $\kappa+\tfrac12\xi^2-\rho\xi\geq0$ (automatic for $\rho\leq0$), which ensures by Lemma~\ref{lem:density-martingale} ($p=1$) that $e^{-rt}S_t$ is a true martingale as required in \eqref{eq:letf_martingale_condition}. Again $b(v)=r+c_\alpha v$ and $k_\alpha:=\kappa-\alpha\rho\xi$.

\begin{proposition}
\label{prop:threehalf_coefficients}
For \eqref{eq:threehalf_model_specification} with $v>0$, the spatial and leading maturity coefficients of $L$, the first-order carry differences, and the multiplier coefficients are
\begin{equation}
\label{eq:threehalf_coefficients}
\begin{aligned}
\sigma_0&=|\alpha|\sqrt v,\\
\sigma_x&=\frac{\rho_\alpha\xi\sqrt v}{4},\\
\sigma_{xx}&=\frac{\sqrt v\,\xi^2}{24|\alpha|}(2-\rho_\alpha^2),\\
\sigma_{xxx}&=0,\\
\sigma_{xxxx}&=\frac{\sqrt v\,\xi^4}{480|\alpha|^3}(17\rho_\alpha^4-32\rho_\alpha^2+14),\\
\sigma_{xxxxx}&=-\frac{5\rho_\alpha\sqrt v\,\xi^5}{64|\alpha|^4}(1-\rho_\alpha^2)^2,\\
\Delta_\tau&=\tfrac12 c_\alpha\rho_\alpha\xi v^{3/2},\\
\Delta_{x\tau}&=\frac{c_\alpha v^{3/2}\xi^2}{24|\alpha|}(4-\rho_\alpha^2),\\
\Delta_{xx\tau}&=\frac{c_\alpha\rho_\alpha v^{3/2}\xi^3}{48|\alpha|^2}(2-\rho_\alpha^2),\\
\Delta_{xxx\tau}&=\frac{3c_\alpha v^{3/2}\xi^4}{40|\alpha|^3}(1-\rho_\alpha^2)^2,
\end{aligned}
\end{equation}
\begin{equation}
\label{eq:threehalf_maturity_and_mult}
\begin{aligned}
\sigma_\tau&=\frac{|\alpha|\sqrt v}{96}\bigl[24(\omega-\kappa v)\\
&\quad+12|\alpha|\rho_\alpha\xi v-(7\rho_\alpha^2+4)\xi^2 v\bigr],\\
\sigma_{x\tau}&=\frac{\rho_\alpha\xi\sqrt v}{384}\bigl[24\omega-56\kappa v\\
&\quad+28|\alpha|\rho_\alpha\xi v-(9\rho_\alpha^2+16)\xi^2 v\bigr],\\
\nu&=c_\alpha v(\omega-k_\alpha v),\\
\nu_2&=c_\alpha v\bigl[\omega^2-3k_\alpha\omega v\\
&\quad+(2k_\alpha^2-k_\alpha\xi^2+c_\alpha\xi^2)v^2\bigr].
\end{aligned}
\end{equation}
\end{proposition}

In the $3/2$ model, every spatial coefficient is proportional to $\sqrt v$ (reflecting the separable solution $q(x,v)=\sqrt v\,g(x)$ of \eqref{eq:reduced_iv_pde}), $\sigma_{xxx}$ vanishes identically, and both $\sigma_{xxxxx}$ and $\Delta_{xxx\tau}$ carry the factor $(1-\rho_\alpha^2)^2$.

Appendix~\ref{app:admissibility_proofs} verifies Assumption~\ref{ass:admissibility}(iii)--(iv), $G\in C^4$, and the $L^2$ path-moment condition \eqref{eq:joint_path_second_moment} for the parameter sets of Section~\ref{sec:numerical_analysis} using the exponential-moment bounds
\begin{equation}
\label{eq:ou_exp_sufficient}
\begin{gathered}
\mathbb E_v[e^{qI_T}]<\infty\quad\text{for all }T<\infty\quad\text{whenever}\\
0<q<\begin{cases}
a^2/(2\xi^2) & \text{(Stein--Stein)},\\
\kappa^2/(2\xi^2) & \text{(Heston)},\\
(\kappa+\tfrac12\xi^2)^2/(2\xi^2) & \text{($3/2$ model)},
\end{cases}
\end{gathered}
\end{equation}
together with Lemma~\ref{lem:density-martingale} and Propositions~\ref{prop:stein_multiplier_verified}--\ref{prop:threehalf_multiplier_verified}.

\section{Leverage Scaling of the Zero-Maturity Smile}
\label{sec:universal_scaling}

Write $\sigma^{(\alpha)}(\tau,x,v)$ for the LETF IV at leverage $\alpha$. \citet[Section~5.2]{leung2017implied} proposed the small-maturity scaling $\sigma^{(\alpha)}(\tau,x,v)\approx|\alpha|\,\sigma^{(1)}(\tau,x/\alpha,v)$. Theorem~\ref{thm:universal_scaling} establishes this scaling as an exact local identity for the limiting smile at fixed correlation $\rho$.

\begin{theorem}[Local scaling of the limiting smile]
\label{thm:universal_scaling}
Fix $\alpha\ne0$ and $|\rho|<1$. Suppose that $\phi$, $\xi$, and $\beta$ satisfy Assumption~\ref{ass:admissibility}(ii) on $U$, and let $V\subset U$ be an open factor interval. Suppose that, for some $\varepsilon_0>0$, the limits
\[
\begin{aligned}
  q_\alpha(x,v)&:=\lim_{\tau\downarrow0}\sigma^{(\alpha)}(\tau,x,v),\\
  q_1(x,v)&:=\lim_{\tau\downarrow0}\sigma^{(1)}(\tau,x,v)
\end{aligned}
\]
exist and are positive $C^1$ functions on $(-\varepsilon_0,\varepsilon_0)\times V$ solving the reduced equation \eqref{eq:reduced_iv_pde} (with $x$ in place of $z$) at leverages $\alpha$ and~$1$, respectively. Then, for every compact $\mathcal K\Subset V$, there exists $\varepsilon_{\mathcal K}>0$ such that
\begin{equation}
\label{eq:universal_functional_scaling}
q_\alpha(x,v)=|\alpha|\,q_1\Bigl(\frac x\alpha,v\Bigr),\qquad |x|<\varepsilon_{\mathcal K},\quad v\in\mathcal K.
\end{equation}
For each integer $n\geq0$ for which the limiting smiles admit $n$ continuous moneyness derivatives near $x=0$,
\begin{equation}
\label{eq:universal_derivative_scaling}
\begin{aligned}
  \partial_x^n q_\alpha(0,v)&=|\alpha|\,\alpha^{-n}\,\partial_x^n q_1(0,v)\\
  &=\bigl(\operatorname{sgn}(\alpha)\bigr)^n|\alpha|^{1-n}\,\partial_x^n q_1(0,v).
\end{aligned}
\end{equation}
\end{theorem}

The proof in Appendix~\ref{app:local_smile_scaling} establishes local uniqueness of the positive branch of \eqref{eq:reduced_iv_pde} via the eikonal transformation $d=x/q$ and characteristic curves reaching $x=0$. Under the global assumptions of \citet{berestycki2004computing}, this scaling reflects the isometry $(x,v)\mapsto(\alpha x,v)$ between inverse-diffusion metrics, whereas our proof uses only local $C^1$ regularity. When $\alpha<0$, \eqref{eq:universal_derivative_scaling} flips the sign of all odd moneyness derivatives (skew, cubic, and fifth-order terms) while scaling even derivatives by $|\alpha|^{1-n}$. Because \eqref{eq:reduced_iv_pde} is independent of the carry, the same local uniqueness yields the benchmark extension under its own regularity hypothesis: the same conclusion holds for the benchmark in its own forward coordinate provided its limiting smile exists, is positive and continuously differentiable, and solves the reduced equation. By contrast, $\sigma_\tau^{(\alpha)}$ and $\sigma_{x\tau}^{(\alpha)}$ do not follow the moneyness scaling \citep[Section~5.2]{leung2017implied}.

\begin{corollary}
\label{cor:scaling-deviation}
Let $b\equiv r$, suppose that the hypotheses of Theorem~\ref{thm:short_maturity_accuracy}(i) or~(ii) hold at leverages $\alpha$ and~$1$, and suppose $\phi>0$ on $\mathcal K$. Then, for~every~$\lambda>\nobreak 0$,
\begin{equation}
\label{eq:scaling-deviation}
\begin{aligned}
  &\sigma^{(\alpha)}(\tau,x,v)=|\alpha|\,\sigma^{(1)}\Bigl(\tau,\frac x\alpha,v\Bigr)\\
  &\qquad{}+\tfrac14|\alpha|(\alpha-1)\rho\,\xi(v)\phi(v)\phi'(v)\,\tau+O(\tau^{3/2}),
\end{aligned}
\end{equation}
uniformly on $|x|\leq\lambda\sqrt\tau$ and $v\in\mathcal K$.
\end{corollary}

\begin{proof}
By Theorem~\ref{thm:short_maturity_accuracy}, each IV equals its weight-$5$ polynomial up to $O(\tau^3)$, and the mixed and $\tau^2$ terms are $O(\tau^{3/2})$ on $|x|\leq\lambda\sqrt\tau$. By the substitution in Appendix~\ref{app:local_smile_scaling}, the unique zero-maturity coefficients from \eqref{eq:triangular_recurrence} satisfy \eqref{eq:universal_derivative_scaling} for $0\leq n\leq5$, so the pure moneyness terms agree on both sides. In \eqref{eq:time_coefficient} with $b_v=0$, every term except $\tfrac14\alpha\rho\phi\xi\sigma_{0,v}$ scales by $|\alpha|$ relative to leverage~$1$; with $\sigma_0=|\alpha|\phi$, this term equals $\tfrac14\alpha|\alpha|\rho\,\xi\phi\phi'$, giving \eqref{eq:scaling-deviation}.
\end{proof}

Corollary~\ref{cor:scaling-deviation} holds on the shrinking parabolic region $|x|\leq\lambda\sqrt\tau$ and does not by itself establish existence of the zero-maturity limit $q_\alpha(x,v)$ at fixed nonzero log-moneyness $x\ne0$. When $\alpha\ne1$ and $\rho\,\xi(v)\phi'(v)<0$, the $\tau$ term in \eqref{eq:scaling-deviation} is nonzero, so on $|x|\leq\lambda\sqrt\tau$ and for all sufficiently small $\tau$, the LETF IV lies below the scaled underlying IV when $\alpha>1$ and above it when $\alpha<0$. Since $\sigma_x^{(1)}=\rho\,\xi\phi'/(2\phi)$ by \eqref{eq:first_second_moneyness_coefficients}, \eqref{eq:scaling-deviation} may be rewritten as the log-moneyness shift
\begin{equation}
\label{eq:shifted-scaling}
\begin{aligned}
  &\sigma^{(\alpha)}(\tau,x,v)\\
  &\quad=|\alpha|\,\sigma^{(1)}\Bigl(\tau,\frac x\alpha+\frac{\alpha-1}{2}\phi^2(v)\tau,v\Bigr)+O(\tau^{3/2}),
\end{aligned}
\end{equation}
uniformly on the same region. This recovers the moneyness scaling of \citet{leung2015implied} with the conditional expectation of integrated variance replaced by $\phi^2(v)\tau$ (see also \citealp{lee2015leverage}), agrees with the first-order expansion of \citet[Section~5]{leung2017implied}, and supplies a uniform parabolic error bound.

\section{Analytical Effects of Volatility Drag}
\label{sec:drag_effects}
\label{subsec:drag_parameter_interpretation}

We now compare the actual fund $L$ and no-drag benchmark $\widetilde L$ from a common current level $L_t=\widetilde L_t=\ell$, factor state $v_t=v$, strike $K$, and remaining maturity $\tau=T-t$. For a nonnegative payoff functional $P$ on $[t,T]$, put $C^{P,L}=e^{-r\tau}\mathbb E[P(L)]$ and $C^{P,ND}=e^{-r\tau}\mathbb E[P(\widetilde L)]$.

\subsection{Pathwise Ordering and the Forward Adjustment}
\label{subsec:pathwise_forward_drag}

\begin{proposition}
\label{prop:pathwise_payoff_order}
Let $c_\alpha\geq0$ and let $P$ be a nonnegative payoff functional that is increasing under pointwise ordering of positive price paths. If $\mathbb E[P(\widetilde L)]<\infty$, then $\mathbb E[P(L)]<\infty$ and $C^{P,L}\leq C^{P,ND}$. When $C^{P,ND}>0$, the percentage drag satisfies
\begin{equation}
\label{eq:exact_drag_ordering}
0\leq D^P:=100\left(1-\frac{C^{P,L}}{C^{P,ND}}\right)\leq100.
\end{equation}
This applies to European calls, fixed-strike lookback calls, and zero-rebate down-and-out calls with a common lower barrier.
\end{proposition}

\begin{proof}
Since both paths start at $\ell$ and share stochastic integrals, $\widetilde L_u=L_u e^{c_\alpha\int_t^u\phi^2(v_s)\,\mathrm ds}\geq L_u$ for $t\leq u\leq T$, so $0\leq P(L)\leq P(\widetilde L)$ (for a down-and-out call, a larger path cannot lose survival enjoyed by a smaller path). Taking expectations yields finiteness, $C^{P,L}\leq C^{P,ND}$, and \eqref{eq:exact_drag_ordering}.
\end{proof}

Although $c_\alpha\int_t^u\phi^2(v_s)\,\mathrm ds$ increases with $|\alpha|$ separately on $\alpha>1$ and $\alpha<0$, it is not monotone in $|\alpha|$ across their union, and percentage drag need not be monotone in $c_\alpha$ because leverage also alters return volatility and correlation sign (e.g., $c_2=c_{-1}=1$ and $c_3=c_{-2}=3$).

By Proposition~\ref{prop:multiplier_approximation_error} for $b=r+c_\alpha\phi^2$, the benchmark forward adjustment is
\begin{equation}
\label{eq:drag_forward_channels}
G(\tau,v)-r\tau=c_\alpha\phi^2(v)\tau+\tfrac12\nu(v)\tau^2+\tfrac16\nu_2(v)\tau^3+O(\tau^4),
\end{equation}
where $\nu=\mathcal Db$ and $\nu_2=\mathcal D\nu+\xi^2(b')^2$ are given explicitly for the Stein--Stein, Heston, and $3/2$ models in Propositions~\ref{prop:stein_stein_coefficients} and~\ref{prop:threehalf_coefficients}.

\subsection{Implied Volatility at a Common Strike}
\label{subsec:same_strike_comparison}

At a common strike $K$, the two IVs are evaluated at shifted forward log-moneynesses:
\begin{equation}
\label{eq:same_strike_coordinates}
\begin{aligned}
  x&=\log\frac{K}{\ell e^{r\tau}},\\
  \overline y&=\log\frac{K}{\ell H(\tau,v)}=x-c_\alpha\phi^2(v)\tau+O(\tau^2).
\end{aligned}
\end{equation}

\begin{proposition}
\label{prop:same_strike_iv}
Suppose the hypotheses of Theorem~\ref{thm:short_maturity_accuracy}(i) or~(ii) hold for both $L$ and $\widetilde L$. Then, uniformly on $v\in\mathcal K$ and $|x|\leq\lambda\sqrt\tau$,
\begin{equation}
\label{eq:same_contract_iv_difference}
\begin{aligned}
  &\sigma^{ND}(\tau,\overline y,v)-\sigma^L(\tau,x,v)\\
  &\quad=\bigl(\Delta_\tau-c_\alpha\phi^2(v)\sigma_x\bigr)\tau+\bigl(\Delta_{x\tau}-c_\alpha\phi^2(v)\sigma_{xx}\bigr)x\tau+O(\tau^2).
\end{aligned}
\end{equation}
On $\phi(v)>0$,
\begin{equation}
\label{eq:same_contract_iv_leading}
\begin{aligned}
  \Delta_\tau-c_\alpha\phi^2(v)\sigma_x&=\tfrac14\rho_\alpha\xi(v)b_v(v),\\
  \Delta_{x\tau}-c_\alpha\phi^2(v)\sigma_{xx}&=\frac{c_\alpha\xi^2(v)(\phi'(v))^2}{3|\alpha|\phi(v)}.
\end{aligned}
\end{equation}
In particular, the $x\tau$ coefficient does not depend on $\rho$, $\xi'$, or $\phi''$. For $v>0$, the three models give:
\begin{equation}
\label{eq:stein_same_strike_iv_difference}
\begin{aligned}
  &\sigma^{ND}(\tau,\overline y,v)-\sigma^L(\tau,x,v)\\
  &=\begin{cases}
\tfrac12\rho_\alpha\xi c_\alpha v\,\tau+\frac{c_\alpha\xi^2}{3|\alpha|v}\,x\tau+O(\tau^2) & \text{(Stein--Stein)},\\[2pt]
\tfrac14\rho_\alpha\xi c_\alpha\sqrt v\,\tau+\frac{c_\alpha\xi^2}{12|\alpha|\sqrt v}\,x\tau+O(\tau^2) & \text{(Heston)},\\[2pt]
\tfrac14\rho_\alpha\xi c_\alpha v^{3/2}\tau+\frac{c_\alpha\xi^2 v^{3/2}}{12|\alpha|}\,x\tau+O(\tau^2) & \text{($3/2$ model)}.
\end{cases}
\end{aligned}
\end{equation}
\end{proposition}

\begin{proof}
Since $\overline y-x=-c_\alpha\phi^2\tau+O(\tau^2)$ and both polynomials share the same spatial coefficients, substituting $\overline y$ into $P_5^{ND}$ produces the shifts $-c_\alpha\phi^2\sigma_x\tau$ and $-c_\alpha\phi^2\sigma_{xx}x\tau$, while higher spatial/mixed shifts and remainders are $O(\tau^2)$ on $|x|\leq\lambda\sqrt\tau$, proving \eqref{eq:same_contract_iv_difference}. On $\phi>0$, \eqref{eq:first_second_moneyness_coefficients} gives $\sigma_x=\rho_\alpha\xi\phi'/(2\phi)$ and
\[
\sigma_{xx}=\frac{(2-5\rho_\alpha^2)\xi^2(\phi')^2}{6|\alpha|\phi^3}+\frac{\rho_\alpha^2(\xi\xi'\phi'+\xi^2\phi'')}{3|\alpha|\phi^2}.
\]
With $b_v=2c_\alpha\phi\phi'$, $c_\alpha\phi^2\sigma_x=\tfrac14\rho_\alpha\xi b_v$, halving $\Delta_\tau$ in \eqref{eq:no_drag_time_correction_simplified}. Multiplying $\sigma_{xx}$ by $c_\alpha\phi^2=\tfrac12|\alpha|\operatorname{sgn}(\alpha)(\alpha-1)\phi^2$ and subtracting from $\Delta_{x\tau}$ in \eqref{eq:no_drag_mixed_correction_simplified} cancels all $\rho_\alpha^2$, $\xi'$, and $\phi''$ terms, leaving $\frac{c_\alpha\xi^2(\phi')^2}{3|\alpha|\phi}$ via $\operatorname{sgn}(\alpha)(\alpha-1)=2c_\alpha/|\alpha|$. Specializing yields \eqref{eq:stein_same_strike_iv_difference}.
\end{proof}

Thus the moneyness shift halves the leading IV difference at a common strike, and the resulting $\tau$ coefficient equals that in \eqref{eq:scaling-deviation} because $b_v=2c_\alpha\phi\phi'$. When $\alpha>1$, $\rho<0$, and $\xi,\phi,\phi'>0$, the benchmark has a higher forward and a lower same-strike IV for small $\tau$, compatible with $C^L\leq C^{ND}$ because the two IVs use different forwards.

\subsection{Percentage Drag of Short-Maturity Calls}
\label{subsec:european_drag_scale}

Write $C_{\mathrm{Eu}}^X=C^X(\tau,\ell,v;\ell)$ for the spot-ATM European call struck at $K=\ell$, and $D^{\mathrm{Eu}}$ for its percentage drag \eqref{eq:exact_drag_ordering}.

\begin{proposition}
\label{prop:european_atm_drag}
Assume the hypotheses of Proposition~\ref{prop:same_strike_iv} with $\phi(v)>0$ and $c_\alpha>0$, and put $\sigma_0=|\alpha|\phi(v)$. At $K=\ell$, as $\tau\downarrow0$,
\begin{equation}
\label{eq:european_drag_percentage_scale}
\begin{aligned}
  &C_{\mathrm{Eu}}^L=\frac{\ell\sigma_0}{\sqrt{2\pi}}\sqrt\tau+O(\tau),\\
  &C_{\mathrm{Eu}}^{ND}-C_{\mathrm{Eu}}^L=\frac{\ell c_\alpha\phi^2(v)}{2}\tau+O(\tau^{3/2}),\\
  &D^{\mathrm{Eu}}=100\sqrt{\frac\pi8}\,|\alpha-1|\,\phi(v)\sqrt\tau\\
  &\quad{}+100\left[\frac{\Delta_\tau-c_\alpha\phi^2(v)\sigma_x}{\sigma_0}+\Lambda_\alpha(v)\right]\tau+O(\tau^{3/2}),
\end{aligned}
\end{equation}
locally uniformly on compact factor sets, where
\begin{equation}
\label{eq:spot_atm_second_order_drag}
\begin{aligned}
  &\Lambda_\alpha(v):=\frac{c_\alpha\phi^2(v)}{2}\\
  &\quad{}+\frac{c_\alpha\phi^2(v)}{\sigma_0^2}\left[\frac{2r+c_\alpha\phi^2(v)}{2}-\frac\pi2\bigl(r+c_\alpha\phi^2(v)\bigr)\right].
\end{aligned}
\end{equation}
\end{proposition}

\begin{proof}
At $K=\ell$, $x=-r\tau$ and $\overline y=-(r+c_\alpha\phi^2)\tau+O(\tau^2)$. Writing $z=-b_0\tau+O(\tau^2)$ and $w=\sigma_0\sqrt\tau+s_1\tau^{3/2}+O(\tau^{5/2})$ with $b_0^L=r$, $b_0^{ND}=r+c_\alpha\phi^2$, $s_1^L=\sigma_\tau-r\sigma_x$, and $s_1^{ND}=\sigma_\tau^{ND}-b_0^{ND}\sigma_x$, expanding $\mathcal B(z,w)$ around $z=0$ using $\mathcal B(0,w)=n(0)w(1-w^2/24+O(w^4))$, $\mathcal B_z(0,w)=-\tfrac12-\tfrac12 n(0)w+O(w^3)$, $\mathcal B_{zz}(0,w)=n(0)/w+O(1)$, and $\mathcal B_{zzz}(z,w)=O(\tau^{-1/2})$ for $z=O(\tau)$ yields
\[
\begin{aligned}
  \frac{\mathcal B(z,w)}{n(0)\sigma_0\sqrt\tau}&=1+\frac{b_0}{2n(0)\sigma_0}\sqrt\tau\\
  &\quad{}+\Bigl(\frac{s_1}{\sigma_0}+\frac{b_0}{2}+\frac{b_0^2}{2\sigma_0^2}-\frac{\sigma_0^2}{24}\Bigr)\tau+O(\tau^{3/2}).
\end{aligned}
\]
Multiplying by $\ell e^{-r\tau}n(0)\sigma_0\sqrt\tau$ gives the price formulas; expanding $1-\mathcal B^L/\mathcal B^{ND}$ to order $\tau$ with $c_\alpha/|\alpha|=|\alpha-1|/2$ and $s_1^{ND}-s_1^L=\Delta_\tau-c_\alpha\phi^2\sigma_x$ gives the drag expansion in \eqref{eq:european_drag_percentage_scale}.
\end{proof}

The leading term of \eqref{eq:european_drag_percentage_scale} amplifies the $O(\tau)$ fund-level drag to $O(\sqrt\tau)$ and scales linearly in $|\alpha-1|$, matching $\alpha=3$ and $\alpha=-1$. At order $\tau$, \eqref{eq:same_contract_iv_leading} gives the smile term $(\Delta_\tau-c_\alpha\phi^2\sigma_x)/\sigma_0=\frac14\rho\,\xi(\alpha-1)\phi'$. If the hypotheses hold at both $\alpha=-1$ and $\alpha=3$, subtracting cancels both the $O(\sqrt\tau)$ term and the $(c_\alpha\phi^2/\sigma_0)^2$ part of $\Lambda_\alpha$:
\begin{equation}
\label{eq:inverse_vs_leveraged_reversal}
\begin{aligned}
  &D^{\mathrm{Eu}}(\tau;-1)-D^{\mathrm{Eu}}(\tau;3)\\
  &\quad=100\left[-\rho\,\xi(v)\phi'(v)-\phi^2(v)-\frac{\pi-2}{3}r\right]\tau+O(\tau^{3/2}).
\end{aligned}
\end{equation}
For constant $\phi$ and $r\geq0$, the bracket is strictly negative, so $D^{\mathrm{Eu}}(\tau;3)>D^{\mathrm{Eu}}(\tau;-1)$ for small $\tau$; strong negative skew ($-\rho\xi\phi'>\phi^2+\tfrac{\pi-2}{3}r$) reverses this ordering.

\begin{corollary}
\label{cor:do-drag}
Assume the hypotheses of Proposition~\ref{prop:european_atm_drag} with $v\in\operatorname{int}\mathcal K$, and fix $0<B<\ell$. For $X\in\{L,\widetilde L\}$, let $C_{\mathrm{DO}}^X$ be the value of the zero-rebate down-and-out call with strike $K=\ell$ and barrier $B$, and let $D^{\mathrm{DO}}$ be its percentage drag. Then there exist $C,c>0$ such that, for all sufficiently small $\tau$,
\[
0\leq C_{\mathrm{Eu}}^X-C_{\mathrm{DO}}^X\leq Ce^{-c/\tau},\qquad \bigl|D^{\mathrm{DO}}-D^{\mathrm{Eu}}\bigr|\leq Ce^{-c/\tau}.
\]
In particular, \eqref{eq:european_drag_percentage_scale} and \eqref{eq:inverse_vs_leveraged_reversal} also hold for $D^{\mathrm{DO}}$.
\end{corollary}

\begin{proof}
Let $H^X$ denote the multiplier of $X$, so that $H^L(s,w)=e^{rs}$ and $H^{\widetilde L}=H$. Let $\eta$ be the first exit time of $(X,v)$ from $(B,2\ell)\times\operatorname{int}\mathcal K$. If the barrier is hit before $\tau$, then $\eta\leq\tau$. Since $X_u H^X(\tau-u,v_u)$ is a martingale by \eqref{eq:carry_conditional_forward},
\[
\begin{aligned}
  &0\leq C_{\mathrm{Eu}}^X-C_{\mathrm{DO}}^X\\
  &\quad\leq e^{-r\tau}\mathbb E\bigl[X_\tau\mathds{1}_{\{\eta\leq\tau\}}\bigr]\\
  &\quad=e^{-r\tau}\mathbb E\bigl[X_\eta H^X(\tau-\eta,v_\eta)\mathds{1}_{\{\eta\leq\tau\}}\bigr]\\
  &\quad\leq C\,\mathbb Q(\eta\leq\tau),
\end{aligned}
\]
because $X_\eta\leq2\ell$ and both multipliers are bounded on $[0,\tau_0]\times\mathcal K$. Up to $\eta$, the coefficients of $(\log X,v)$ are bounded, so the exponential martingale inequality gives $\mathbb Q(\eta\leq\tau)\leq Ce^{-c/\tau}$. Dividing by the $\Omega(\sqrt\tau)$ lower bound on $C_{\mathrm{Eu}}^X$ from \eqref{eq:european_drag_percentage_scale} yields the drag bound after reducing $c$.
\end{proof}

Because Propositions~\ref{prop:same_strike_iv} and~\ref{prop:european_atm_drag} and Corollary~\ref{cor:do-drag} invoke only the recurrence coefficients, $G\in C^4$, and the parabolic bounds of Theorem~\ref{thm:short_maturity_accuracy}, they hold for all three models of Section~\ref{subsec:model_specializations} (Stein--Stein, Heston, and $3/2$) under the hypotheses of Theorem~\ref{thm:short_maturity_accuracy}(ii), without assuming the fixed-neighborhood extension in Assumption~\ref{ass:regularity}(iii).

\begin{proposition}
\label{prop:lookback-drag}
Let $v\in U$ with $\phi(v)>0$, let $c_\alpha>0$, and suppose that Assumption~\ref{ass:admissibility} and the moment condition \eqref{eq:joint_path_second_moment} hold. Let $D^{\mathrm{LB}}$ be the percentage drag of the fixed-strike lookback call with strike $K=\ell$. As $\tau\downarrow0$,
\begin{equation}
\label{eq:lookback-drag}
\begin{aligned}
  &D^{\mathrm{LB}}=100\sqrt{\frac{\pi}{32}}\,|\alpha-1|\,\phi(v)\sqrt\tau\\
  &\quad{}+100\left[\frac{\alpha-1}{2}\Bigl(\frac16-\frac{\pi}{16}\Bigr)\rho\,\xi(v)\phi'(v)+\Lambda_\alpha^{\mathrm{LB}}(v)\right]\tau+o(\tau),
\end{aligned}
\end{equation}
where
\[
\begin{aligned}
  &\Lambda_\alpha^{\mathrm{LB}}(v):=\Bigl(\frac12-\frac{\pi}{16}\Bigr)c_\alpha\phi^2(v)\\
  &\quad{}+\frac{c_\alpha}{\alpha^2}\left[\Bigl(\frac13-\frac{\pi}{8}\Bigr)r+\Bigl(\frac16-\frac{\pi}{8}\Bigr)c_\alpha\phi^2(v)\right].
\end{aligned}
\]
If these hypotheses hold at $\alpha=-1$ and at $\alpha=3$, then
\begin{equation}
\label{eq:lookback-order}
\begin{aligned}
  &D^{\mathrm{LB}}(\tau;-1)-D^{\mathrm{LB}}(\tau;3)\\
  &\quad=-100\Bigl[\Bigl(1-\frac{\pi}{8}\Bigr)\phi^2(v)+\frac{3\pi-8}{36}\,r\\
  &\qquad\quad{}-\frac{3\pi-8}{24}\,\rho\,\xi(v)\phi'(v)\Bigr]\tau+o(\tau).
\end{aligned}
\end{equation}
\end{proposition}

The proof is given in Appendix~\ref{app:lookback}. At leading order, the lookback percentage drag is half that of the European call, and when $r\geq0$ and $\rho\,\xi(v)\phi'(v)\leq0$, the $\tau$ coefficient in \eqref{eq:lookback-order} is strictly negative, so $D^{\mathrm{LB}}(\tau;3)>D^{\mathrm{LB}}(\tau;-1)$ for all sufficiently small $\tau$.

\begin{corollary}
\label{cor:payoff-order}
Let $r\geq0$, and suppose that the hypotheses of Propositions~\ref{prop:european_atm_drag} and~\ref{prop:lookback-drag} hold at $\alpha=-1$ and at $\alpha=3$. If
\begin{equation}
\label{eq:skew-condition}
-\rho\,\xi(v)\phi'(v)>\phi^2(v)+\frac{\pi-2}{3}\,r,
\end{equation}
then, for all sufficiently small $\tau$,
\[
D^{\mathrm{Eu}}(\tau;-1)>D^{\mathrm{Eu}}(\tau;3),\qquad D^{\mathrm{LB}}(\tau;-1)<D^{\mathrm{LB}}(\tau;3).
\]
The first inequality also holds for the down-and-out calls of Corollary~\ref{cor:do-drag}.
\end{corollary}

\begin{proof}
The European and down-and-out inequalities follow from \eqref{eq:inverse_vs_leveraged_reversal} and Corollary~\ref{cor:do-drag}. Condition \eqref{eq:skew-condition} with $r\geq0$ implies $\rho\,\xi(v)\phi'(v)<0$, making the $\tau$ coefficient in \eqref{eq:lookback-order} strictly negative.
\end{proof}

\section{Numerical Illustrations}
\label{sec:numerical_analysis}

We evaluate $P_5^X+G^{[3]}$ across the Stein--Stein, Heston, and $3/2$ models at half-month, one-month, and three-month maturities, comparing European calls against exact Fourier prices and Monte Carlo estimates alongside fixed-strike lookback and down-and-out calls. Full contract-by-contract tables with standard errors are collected in Appendix~\ref{app:numerical_tables} (Tables~\ref{tab:D1}--\ref{tab:D7}).

\subsection{Numerical Setting}
\label{subsec:numerical_setting}
\label{subsec:exotic_implementation}

At time $0$, set $T=\tau$ and $L_0=\widetilde L_0=\ell$. For $X\in\{L,\widetilde L\}$, strike $K$, and lower barrier $B<\ell$, consider the continuously monitored payoffs
\[
\begin{aligned}
\Pi_{\mathrm{Eu}}(X)&=(X_T-K)^+,\\
\Pi_{\mathrm{LB}}(X)&=\Bigl(\sup_{0\leq u\leq T}X_u-K\Bigr)^+,\\
\Pi_{\mathrm{DO}}(X)&=(X_T-K)^+\mathds{1}_{\{\inf_{0\leq u\leq T}X_u>B\}},
\end{aligned}
\]
with common contract inputs $\ell=K=100$, $r=0.02$, $B=90$, leverage ratios $\alpha\in\{3,2,1,-1,-2\}$, and maturities $\tau\in\{1/24,1/12,3/12\}$ ($0.5$, $1$, and $3$~months). Table~\ref{tab:numerical_parameters} specifies two parameter sets per model: in every model, Set~I initializes the factor at its positive drift root ($\beta(v_0)=0$, giving $\phi(v_0)=0.20$; in the $3/2$ model this is the positive drift root $\omega/\kappa$, not the stationary mean) with $\rho=-0.70$, while Set~II combines elevated initial volatility ($\phi(v_0)=0.25$--$0.28$), higher volatility of volatility, and $\rho=-0.75$. Admissibility, global multiplier existence, and $L^2$ path-moment finiteness through the three-month horizon for all six sets are verified in Lemma~\ref{lem:model_moments} and Table~\ref{tab:D7}.

\begin{table}[htbp]
\centering
\caption{Parameter sets for the Stein--Stein, Heston, and $3/2$ models. Drift parameters are $(a,\theta)$ for Stein--Stein, $(\kappa,\theta)$ for Heston, and $(\omega,\kappa)$ for $3/2$; Set~I sets $v_0$ to the positive drift root ($\beta(v_0)=0$).}
\label{tab:numerical_parameters}
\small
\begin{tabular}{llcccccc}
\toprule
Model & Set & Drift params & $\xi$ & $\rho$ & $v_0$ & $\phi(v_0)$ \\
\midrule
Stein--Stein & SS-I   & $a=2.0,\ \theta=0.20$        & $0.20$ & $-0.70$ & $0.20$   & $0.20$ \\
Stein--Stein & SS-II  & $a=1.5,\ \theta=0.22$        & $0.35$ & $-0.75$ & $0.28$   & $0.28$ \\
\midrule
Heston       & H-I    & $\kappa=2.5,\ \theta=0.040$  & $0.40$ & $-0.70$ & $0.0400$ & $0.20$ \\
Heston       & H-II   & $\kappa=2.5,\ \theta=0.055$  & $0.50$ & $-0.75$ & $0.0784$ & $0.28$ \\
\midrule
$3/2$        & 3/2-I  & $\omega=1.2,\ \kappa=30.0$   & $8.0$  & $-0.70$ & $0.0400$ & $0.20$ \\
$3/2$        & 3/2-II & $\omega=1.5,\ \kappa=30.0$   & $10.0$ & $-0.75$ & $0.0625$ & $0.25$ \\
\bottomrule
\end{tabular}
\end{table}

Monte Carlo prices use $N=10^6$ paths (ten batches of $10^5$) at step size $\Delta t=1/2016$: Euler for Stein--Stein and the drift-implicit square-root scheme of \citet{alfonsi2005discretization} on $\sqrt{v_t}$ (Heston) and $1/\sqrt{v_t}$ ($3/2$), with shared Brownian increments across $\alpha$, pathwise $\widetilde L_u=L_u e^{c_\alpha I_u}$, and Brownian-bridge monitoring for running maxima and barrier survival. Exact European prices are obtained by Fourier inversion of closed-form characteristic functions \citep{heston1993closed,schobel1999stochastic,carr2007new}; across all $180$ European contract instances, every Monte Carlo price agrees with the exact Fourier value within $2.13$ standard errors.

Let $\mathcal B^P(\ell,K,r,b,s,\tau)$ denote the constant-volatility price of $P\in\{\mathrm{Eu},\mathrm{LB},\mathrm{DO}\}$ \citep{conze1991path,rubinstein1991breaking}, and set $b_{\mathrm{eff}}(\tau,v_0):=G^{[3]}(\tau,v_0)/\tau$. The analytical plug-in values are
\begin{equation}
\label{eq:exotic_plugin_values}
C_{\mathrm{app}}^{P,L}=\mathcal B^P(\ell,K,r,r,\widehat\sigma^L,\tau),\qquad
C_{\mathrm{app}}^{P,ND}=\mathcal B^P(\ell,K,r,b_{\mathrm{eff}},\widehat\sigma_{[3]}^{ND},\tau),
\end{equation}
with $\widehat\sigma^L=P_5^L(\tau,x_0,v_0)$ and $\widehat\sigma_{[3]}^{ND}=P_5^{ND}(\tau,\overline y_0^{[3]},v_0)$. For $P=\mathrm{Eu}$, \eqref{eq:exotic_plugin_values} coincides with $\widehat C^L,\widehat C^{ND}$.

\subsection{Comparison with Exact European Prices and Monte Carlo}
\label{subsec:approximation_accuracy}

Table~\ref{tab:summary_verification} summarizes the four distinct accuracy and drag metrics across all six sets; detailed tables appear in Appendix~\ref{app:numerical_tables} (Tables~\ref{tab:D1}--\ref{tab:D5}). For European calls against exact Fourier values (Table~\ref{tab:D1}), the one-to-half-month error ratios lie in $7.58$--$8.44$ and three-to-one-month ratios in $20.49$--$33.59$ (against $2^3=8$ and $3^3=27$), consistent with the $O(\tau^3)$ rate of Theorem~\ref{thm:short_maturity_accuracy}. Maximum relative errors are $0.0004\%$--$0.0126\%$ at half a month, $0.0037\%$--$0.1065\%$ at one month, and $0.1253\%$--$2.6553\%$ at three months.

\begin{table}[htbp]
\centering
\caption{Summary of numerical verification across all six parameter sets (detailed tables and Monte Carlo standard errors appear in Tables~\ref{tab:D1}--\ref{tab:D5} of Appendix~\ref{app:numerical_tables}). Panel~A separates European relative errors against exact Fourier prices (with $3\mathrm{m}/1\mathrm{m}$ ratios for $L/\widetilde L$) from $3$-month maximum relative price gaps $E_{\max}^{P,j}(3)$ of the exotic plug-in against Monte Carlo across $\alpha\in\{3,2,1,-1,-2\}$. Panel~B separates maximum $3$-month percentage-drag errors $|D_{\mathrm{app}}^P-D_{\mathrm{MC}}^P|$ (pp) across $\alpha\in\{3,2,-1,-2\}$ from the Monte Carlo drag differences $D_{\mathrm{MC}}^P(-1)-D_{\mathrm{MC}}^P(3)$ (pp) at $0.5$ and $3$~months.}
\label{tab:summary_verification}
\small
\setlength{\tabcolsep}{4pt}
\begin{tabular}{lrrrrrr}
\toprule
\multicolumn{7}{l}{\emph{Panel A: Pricing accuracy (percent) and $3\mathrm{m}/1\mathrm{m}$ Fourier scaling ratios}} \\
\midrule
& \multicolumn{2}{c}{Fourier Eu err.\ (\%)} & $3$m/$1$m ratio & \multicolumn{3}{c}{$3$m max MC gap $E_{\max}^{P,j}(3)$ (\%)} \\
\cmidrule(lr){2-3}\cmidrule(lr){4-4}\cmidrule(lr){5-7}
Set & $0.5$~m & $3$~m & $L$ / $\widetilde L$ & European & Down-and-out & Lookback \\
\midrule
SS-I   & 0.0010 & 0.1890 & 23.69 / 27.55 & 0.3894 &  6.1383 & 12.9515 \\
SS-II  & 0.0044 & 0.7275 & 33.59 / 22.03 & 0.7305 & 10.1835 & 19.8040 \\
H-I    & 0.0029 & 0.5541 & 22.64 / 24.58 & 0.5519 &  6.3143 & 13.4444 \\
H-II   & 0.0047 & 1.0945 & 25.14 / 28.16 & 1.0456 &  7.1857 & 14.9929 \\
3/2-I  & 0.0020 & 0.4442 & 26.09 / 27.72 & 0.4858 &  4.2112 & 10.2334 \\
3/2-II & 0.0126 & 2.6553 & 20.49 / 24.93 & 2.4090 &  4.1127 & 16.2694 \\
\midrule
\multicolumn{7}{l}{\emph{Panel B: Percentage-drag errors and inverse-minus-$3\times$ ordering (percentage points)}} \\
\midrule
& \multicolumn{3}{c}{$3$m max drag error $|D_{\mathrm{app}}^P-D_{\mathrm{MC}}^P|$ (pp)} & \multicolumn{3}{c}{$D_{\mathrm{MC}}^P(-1)-D_{\mathrm{MC}}^P(3)$ (pp)} \\
\cmidrule(lr){2-4}\cmidrule(lr){5-7}
Set & European & Down-and-out & Lookback & Eu ($0.5$m / $3$m) & DO ($3$m) & LB ($0.5$m / $3$m) \\
\midrule
SS-I   & 0.1092 & 2.1392 & 2.2656 & $+0.3972$ / $+1.9528$ & $+2.2875$ & $-0.1149$ / $-0.5064$ \\
SS-II  & 0.5974 & 4.6403 & 4.2664 & $+0.7733$ / $+3.9877$ & $+5.9360$ & $-0.2006$ / $-0.6807$ \\
H-I    & 0.2790 & 2.1906 & 2.2974 & $+0.3986$ / $+1.9684$ & $+2.2838$ & $-0.1126$ / $-0.4382$ \\
H-II   & 0.6726 & 3.4327 & 2.9995 & $+0.4726$ / $+2.5450$ & $+3.3169$ & $-0.1899$ / $-0.6208$ \\
3/2-I  & 0.4761 & 1.5196 & 2.5546 & $+0.3032$ / $+1.7057$ & $+1.6818$ & $-0.1031$ / $-0.2756$ \\
3/2-II & 3.4074 & 1.4430 & 6.7923 & $+0.7618$ / $+3.2011$ & $+3.6146$ & $-0.1285$ / $-0.1002$ \\
\bottomrule
\end{tabular}
\end{table}

Against Monte Carlo (Table~\ref{tab:D2}, where relative standard errors are at most $0.24\%$ for European, $0.32\%$ for down-and-out, and $0.14\%$ for lookback calls), European discrepancies stay within $0.2582\%$--$0.3177\%$ at half a month, $0.2329\%$--$0.4316\%$ at one month, and $0.2357\%$--$2.4090\%$ at three months. By contrast, substituting a single ATM IV into constant-volatility exotic formulas produces $2.7225\%$--$10.1835\%$ three-month gaps for down-and-out calls and $7.6146\%$--$19.8040\%$ for lookbacks (growing by factors $1.75$--$5.13$ and $1.76$--$3.02$ from half a month to three months). For lookbacks, \eqref{eq:plugin-price} predicts a leading relative price error of absolute magnitude $3.6\%$--$6.0\%$ at half a month, $5.1\%$--$8.5\%$ at one month, and $8.8\%$--$14.7\%$ at three months across the six sets. Replacing approximate IVs and forwards in \eqref{eq:exotic_plugin_values} by exact Fourier values alters three-month plug-in prices by at most $2.5\%$ (down-and-out) and $2.3\%$ (lookback), confirming that most of the price discrepancy in Table~\ref{tab:D2} stems from the constant-volatility formulas.

\subsection{Percentage Drag}
\label{subsec:volatility_drag_results}

Define $D_{\mathrm{MC}}^P=100(1-C_{\mathrm{MC}}^{P,L}/C_{\mathrm{MC}}^{P,ND})$ and $D_{\mathrm{app}}^P=100(1-C_{\mathrm{app}}^{P,L}/C_{\mathrm{app}}^{P,ND})$, omitting $\alpha=1$ (zero drag). On shared paths $(X_i,Y_i)$, standard errors of $D_{\mathrm{MC}}^P$ are computed by the delta method, $\widehat{\mathrm{SE}}(D_{\mathrm{MC}}^P)=\frac{100}{\sqrt N\,\overline Y}\operatorname{sd}_{1\leq i\leq N}(X_i-\widehat R Y_i)$ ($\widehat R=\overline X/\overline Y$). Four-decimal price rounding is applied solely to the reported $\mathrm{App.}$ values in Tables~\ref{tab:D3}--\ref{tab:D5}, whereas the theoretical plug-in expansion in Remark~\ref{rem:lookback-plugin} uses unrounded prices.

Two patterns emerge across Tables~\ref{tab:D3}--\ref{tab:D5} (summarized in Table~\ref{tab:summary_verification}). First, $P_5^X+G^{[3]}$ tracks European drag closely: half-month errors are at most $0.013$~pp across SS-I through 3/2-I ($0.024$~pp in 3/2-II), one-month errors are at most $0.056$~pp ($0.194$~pp in 3/2-II), and three-month maximum errors are $0.1092$--$0.6726$~pp across the first five sets and $3.4074$~pp in 3/2-II. For the constant-volatility plug-in, the largest three-month drag error in each set is $1.4430$--$4.6403$~pp for down-and-out calls and $2.2656$--$6.7923$~pp for lookbacks---exceeding the European error in all six sets for lookbacks and in all sets except 3/2-II for down-and-out calls.

Second, in all $18$ model--maturity entries of Tables~\ref{tab:D3}--\ref{tab:D5}, the observed Monte Carlo drag satisfies $D_{\mathrm{MC}}(-1)>D_{\mathrm{MC}}(3)$ for both European and down-and-out calls (e.g., at three months in Set~I, down-and-out drag is $14.0406\%$ vs.\ $11.7531\%$ in SS-I, $13.4873\%$ vs.\ $11.2035\%$ in H-I, and $13.2235\%$ vs.\ $11.5416\%$ in 3/2-I), whereas for lookback calls all $18$ entries satisfy $D_{\mathrm{MC}}(3)>D_{\mathrm{MC}}(-1)$. These observations match the short-maturity ordering of Corollary~\ref{cor:payoff-order}, since all six sets satisfy \eqref{eq:skew-condition}. Across all three payoffs, the $2\times$ inverse fund ($\alpha=-2$) incurs the largest drag (reaching $7.90\%$--$11.39\%$ for European calls already at half a month and $20.12\%$--$30.73\%$ at three months), consistent with $|\alpha-1|=3$ versus $|\alpha-1|=2$ for $\alpha=3$ despite sharing $c_\alpha=3$.

For European calls, the order-$\tau$ term of \eqref{eq:inverse_vs_leveraged_reversal} is $0.54$--$1.47$~pp at one month versus $0.61$--$1.51$~pp from exact Fourier prices. Reversing the strict inequality \eqref{eq:skew-condition} reverses the European ordering for all sufficiently short maturities; as a finite-maturity example, changing $\rho$ from $-0.70$ to $-0.10$ in H-I yields $-0.23$~pp at one month for both the order-$\tau$ term ($-0.2301$~pp) and exact Fourier prices ($-0.2279$~pp).

For lookback calls, the order-$\tau$ term of \eqref{eq:lookback-order} lies in $[-0.53,-0.26]$~pp at one month versus $[-0.36,-0.16]$~pp in Monte Carlo, and degrades at longer horizons: in 3/2-II at three months, it gives $-1.32$~pp against the Monte Carlo difference $-0.1002$~pp ($-0.10$~pp). For the plug-in, the $100\tau$ coefficient in \eqref{eq:plugin-order} lies in $[0.0869,0.2141]$, producing larger plug-in drags for $\alpha=-1$ across all sets. Moreover, the two-term expansion \eqref{eq:lookback-drag} is closer to the reported Monte Carlo drag than the plug-in in $71$ of $72$ lookback cases of Table~\ref{tab:D5} (max error $0.18$~pp at $0.5$m, $0.51$~pp at $1$m, and $2.58$~pp at $3$m vs.\ $0.85$~pp, $1.78$~pp, and $6.79$~pp for the plug-in). For down-and-out calls in Table~\ref{tab:D4}, \eqref{eq:european_drag_percentage_scale} is closer in $42$ of $72$ cases, including $35$ of $36$ positive-leverage cases and $7$ of $36$ inverse cases (max error $0.36$~pp at $0.5$m, $1.35$~pp at $1$m, and $5.62$~pp at $3$m vs.\ $0.45$~pp, $1.33$~pp, and $4.64$~pp, with the three-month maximum reflecting barrier knockouts at $\alpha=-2$).

Finally, Table~\ref{tab:D6} reports coupled-grid sensitivity checks on Set~I at $\alpha=3$ ($N=4\times10^6$ paths per pair; each coarse Brownian increment sums two fine increments, with independent bridge uniforms and paired delta-method standard error $\operatorname{sd}_{1\leq i\leq N}(g_i^{\mathrm c}-g_i^{\mathrm f})/\sqrt N$, $g_i^j=-100(X_i^j-\widehat R^j Y_i^j)/\overline Y^j$). Coarse-minus-fine drag differences are at most $0.0014$~pp (lookback) and $0.0157$~pp (down-and-out) between $\Delta t=1/1008$ and $1/2016$, and at most $0.0012$~pp and $0.0021$~pp between $\Delta t=1/2016$ and $1/4032$. While these coupled differences do not bound absolute discretization bias, they indicate that step-size refinement sensitivity is at least two orders of magnitude smaller than the three-month plug-in errors in Tables~\ref{tab:D4}--\ref{tab:D5}.

\section{Conclusion}
\label{sec:conclusion}

This paper studied how leverage and volatility drag affect short-maturity
options on LETFs in stochastic volatility models. We first showed that, as
maturity tends to zero, a near-the-money LETF option with log-moneyness
$\alpha x$ has $|\alpha|$ times the implied volatility of an option on the
underlying asset with log-moneyness $x$, where $\alpha$ is the leverage ratio.
Under suitable regularity conditions, the approximate scaling proposed by
\citet{leung2017implied} thus becomes an exact identity for the limiting smile,
regardless of the specific model within the class considered.

We then isolated the effect of volatility drag by comparing the LETF with a
hypothetical no-drag benchmark that preserves its leveraged exposure and
financing terms. Since the forward level of this benchmark depends on the
volatility state, we developed a PDE-based short-maturity expansion of the
implied volatility in which log-moneyness is measured relative to a
state-dependent forward.

The expansion shows that volatility drag leaves the limiting smile unchanged
and acts on European call prices through the forward level and the maturity
corrections of the smile. For a call struck at the current fund level, the
price reduction relative to the benchmark, expressed as a percentage in \eqref{eq:exact_drag_ordering}, is of order $\sqrt{\tau}$ in the time
to maturity $\tau$, whereas the drag on the fund itself is of order $\tau$; the
leading term of this reduction comes from the forward level. Volatility drag
can therefore be substantial for option prices even when its effect on the fund
return is small: in our examples, such a one-month call on a $3\times$ leveraged
fund is worth approximately $6.8\%$ to $9.5\%$ less than its no-drag counterpart. At the next
order, when returns and volatility are negatively correlated, the smile
mitigates the reduction for conventional leveraged funds and amplifies it for
inverse funds.

For path-dependent options, we established the sign of the drag for
fixed-strike lookback and down-and-out calls, derived short-maturity
expansions for their percentage drag, and examined its magnitude by
simulation. Constant-volatility formulas based on a single at-the-money implied
volatility proved inaccurate for these payoffs, consistent with the skew that
they ignore, so approximations that account for the skew are a natural next
step.

\FloatBarrier
\section*{Acknowledgments}
Hyungbin Park was supported by grants from the National Research Foundation of Korea (NRF) funded by the Ministry of Science and ICT (2022R1A5A6000840 and \mbox{RS-2026-25488333}) and by the Basic Science Research Program through the NRF funded by the Ministry of Education (\mbox{RS-2019-NR040082}). The authors gratefully acknowledge financial support from the Institute for Research in Finance and Economics at Seoul National University.

\section*{Statements and Declarations}

\subsection*{Data availability statement}
Data are available upon reasonable request.

\subsection*{Code availability}
Code is available upon reasonable request.

\subsection*{Conflict of interest}
The authors have no conflicts of interest to declare.

\subsection*{Author contribution}
All authors equally contributed to the writing and to the review of the entire
manuscript.

\appendix
\section{PDE, Scaling, Error-Bound, and Lookback Proofs}
\label{app:coefficient_proofs}

\subsection{Implied-Volatility PDE and Triangular Coefficient Recursion}
\label{app:iv_pde}
\label{app:coefficients}
\label{app:special_case_coefficients}

\begin{proof}[Proof of Theorem~\ref{thm:carry_iv_pde}]
Write $U^X(\tau,z,v)=\mathcal B(z,w(\tau,z,v))$ with $w=\sigma\sqrt\tau$.
By the chain rule,
\[
\begin{aligned}
U_\tau^X&=\mathcal B_w w_\tau,&
U_v^X&=\mathcal B_w w_v,&
U_{vv}^X&=\mathcal B_{ww}w_v^2+\mathcal B_w w_{vv},\\
U_{zv}^X&=\mathcal B_{zw}w_v+\mathcal B_{ww}w_z w_v+\mathcal B_w w_{zv},\\
U_z^X+U_{zz}^X&=\mathcal B_z+\mathcal B_{zz}+2\mathcal B_{zw}w_z+\mathcal B_{ww}w_z^2+\mathcal B_w(w_z+w_{zz}).
\end{aligned}
\]
Substituting \eqref{eq:normalized_black_derivative_identities} yields
$U_z^X+U_{zz}^X=\mathcal B_w\bigl[w^{-1}-2zw^{-2}w_z+(z^2w^{-3}-w/4)w_z^2+w_{zz}\bigr]$.
Inserting these expressions into \eqref{eq:carry_normalized_price_pde}, dividing by $\mathcal B_w>0$, using $w_\tau=\sigma_\tau\sqrt\tau+\sigma/(2\sqrt\tau)$ together with $D_{z,v}^\beta w=\sqrt\tau\,D_{z,v}^\beta\sigma$ ($|\beta|\in\{1,2\}$), and multiplying by $\sigma^3\sqrt\tau$ gives \eqref{eq:carry_iv_pde}.
\end{proof}

\begin{lemma}
\label{lem:iv_boundary_passage}
Let $f$ solve \eqref{eq:carry_iv_pde} classically for $\tau>0$ and satisfy Assumption~\ref{ass:regularity}(iii), with $q,u,\psi$ as in \eqref{eq:iv_boundary_functions}. Set $a_0=\tfrac12\alpha^2\phi^2$, $d_0=\tfrac12\xi^2$, $c_0=\alpha\rho\phi\xi$, and define
\begin{equation}
\label{eq:iv_boundary_operators}
\begin{aligned}
\mathcal E_0[h]&=-\tfrac12 h^4+a_0(h-zh_z)^2+d_0z^2h_v^2+c_0z(h-zh_z)h_v,\\
\mathcal T_0 h&=a_0 h_{zz}+(\beta+\tfrac12 c_0)h_v+d_0 h_{vv}-c_0 h_{zv},\qquad
\mathcal N_0[h]=a_0 h_z^2+d_0 h_v^2-c_0 h_z h_v.
\end{aligned}
\end{equation}
Suppose $A(\tau,\cdot)=2a_0+\tau A_1+\tau^2 A_2+o(\tau^2)$ and $Q(\tau,\cdot)=c_0+\tau Q_1+\tau^2 Q_2+o(\tau^2)$ in $C^0(\mathcal K)$ with $A_1,A_2,Q_1,Q_2\in C^0(\mathcal K)$, and set $\mathcal T_1 h:=\tfrac12 A_1 h_{zz}+\tfrac12 Q_1 h_v-Q_1 h_{zv}$. Then, on $\mathcal D$,
\begin{equation}
\label{eq:iv_boundary_equations}
\begin{aligned}
0={}&\mathcal E_0[q],\\
0={}&D\mathcal E_0(q)[u]+q^3(\mathcal T_0 q-u)+\tfrac12 A_1(q-zq_z)^2+Q_1 z(q-zq_z)q_v,\\
0={}&\tfrac12 D\mathcal E_0(q)[\psi]+\tfrac12 D^2\mathcal E_0(q)[u,u]+A_1(q-zq_z)(u-zu_z)+Q_1 z\bigl[(u-zu_z)q_v+(q-zq_z)u_v\bigr]\\
&+\tfrac12 A_2(q-zq_z)^2+Q_2 z(q-zq_z)q_v+3q^2 u(\mathcal T_0 q-u)+q^3(\mathcal T_0 u+\mathcal T_1 q-\psi)-\tfrac14 q^4\mathcal N_0[q],
\end{aligned}
\end{equation}
where $D\mathcal E_0(q)[g]=-2q^3 g+2a_0(q-zq_z)(g-zg_z)+2d_0 z^2 q_v g_v+c_0 z[(g-zg_z)q_v+(q-zq_z)g_v]$ and $\tfrac12 D^2\mathcal E_0(q)[u,u]=-3q^2 u^2+a_0(u-zu_z)^2+d_0 z^2 u_v^2+c_0 z(u-zu_z)u_v$.
\end{lemma}

\begin{proof}
Let $\mathcal E_\tau,\mathcal T_\tau,\mathcal N_\tau$ denote the operators in \eqref{eq:iv_boundary_operators} with $(a_0,c_0)$ replaced by $(A(\tau,v)/2,Q(\tau,v))$. Then \eqref{eq:carry_iv_pde} is $\mathcal E_\tau[f]+\tau f^3(\mathcal T_\tau f-f_\tau)-\tfrac14\tau^2 f^4\mathcal N_\tau[f]=0$. By Assumption~\ref{ass:regularity}(iii), derivatives of parabolic weight $\leq6$ extend continuously to $[0,\tau_0]\times\mathcal D$, so uniformly on $\mathcal D$: $f=q+\tau u+\tfrac12\tau^2\psi+o(\tau^2)$, $D_{z,v}f=D_{z,v}q+\tau D_{z,v}u+\tfrac12\tau^2 D_{z,v}\psi+o(\tau^2)$, $D_{z,v}^2 f=D_{z,v}^2 q+\tau D_{z,v}^2 u+o(\tau)$, and $f_\tau=u+\tau\psi+o(\tau)$. Expanding the PDE uniformly to $o(\tau^2)$ and passing to the limits $\tau^0$, $\tau^1$, and $\tau^2$ gives \eqref{eq:iv_boundary_equations}.
\end{proof}

\begin{proof}[Proof of Proposition~\ref{prop:recursive_coefficients}]
Let $\mathcal S[f]$ denote the right-hand side of \eqref{eq:carry_iv_pde}. Because $G\in C^4([0,\tau_0]\times\mathcal K)$ with $G(0,\cdot)=0$, $G_\tau(0,\cdot)=b$, and $G_{\tau\tau}(0,\cdot)=\nu$, Schwarz's theorem and Taylor's formula in $\tau$ give $G_v(\tau,\cdot)=\tau b_v+\tfrac12\tau^2\nu_v+O(\tau^3)$ in $C^0(\mathcal K)$, yielding the expansions of $A$ and $Q$ in Lemma~\ref{lem:iv_boundary_passage} with
\begin{equation}
\label{eq:carry_first_order_coefficients}
A_1=2c_0 b_v,\qquad Q_1=\xi^2 b_v,\qquad A_2=c_0\nu_v+\xi^2 b_v^2,\qquad Q_2=\tfrac12\xi^2\nu_v.
\end{equation}
Under Assumption~\ref{ass:admissibility}(ii), $\nu\in C^2(U)$, $A_1,Q_1\in C^3(U)$, and $A_2,Q_2\in C^1(U)$.

\noindent\emph{Step 1: triangular recurrence and uniqueness.}
Put $s=|\alpha\phi(v)|>0$ and let $P_n=\sum_{i+2j\leq n}p_{ij}(v)z^i\tau^j$ ($p_{00}=s$) have ordinary polynomial coefficients $p_{ij}$. For any weight-$n$ polynomial
\[
h(\tau,z,v)=\sum_{i+2j=n}h_{ij}(v)z^i\tau^j\qquad(n\geq1),
\]
every term of $\mathcal S[P_{n-1}+h]-\mathcal S[P_{n-1}]$ involving $v$-derivatives of $h$, quadratic powers of $h$, or higher-weight coefficients of $A,Q,P_{n-1}$ has weight at least $n+1$. The weight-$n$ part therefore arises solely from $-f^3 f_\tau\tau-\tfrac12 f^4+\tfrac12 s^2(f^2-2zff_z+f^3 f_{zz}\tau)$ evaluated linearly in $h$ around $f=s$:
\begin{equation}
\label{eq:linear_perturbation_weight_n}
[\mathrm{wt}\;n]\bigl(\mathcal S[P_{n-1}+h]-\mathcal S[P_{n-1}]\bigr)
=-s^3(h+zh_z+\tau h_\tau)+\tfrac12 s^5\tau h_{zz}.
\end{equation}
For $i+2j=n$, the coefficient of $z^i\tau^j$ in \eqref{eq:linear_perturbation_weight_n} is $-(i+j+1)s^3 h_{ij}+\tfrac12 s^5(i+2)(i+1)h_{i+2,j-1}$ (with $h_{k,-1}:=0$). Setting $[z^i\tau^j]\mathcal S[P_n]=0$ yields \eqref{eq:triangular_recurrence}. Since $s>0$ and $(i+j+1)>0$, solving \eqref{eq:triangular_recurrence} for $n=1,\dots,5$ and, for each $n$, in increasing order of $j\in\{0,\dots,\lfloor n/2\rfloor\}$ uniquely determines all twelve coefficients $p_{ij}$ ($i+2j\leq5$) and makes all terms of weight $\leq5$ in $\mathcal S[P_5]$ vanish. (Under Assumption~\ref{ass:admissibility}(ii), $p_{ij}\in C^{5-(i+2j)}(U)$, so weight-$\leq5$ extraction uses $D_v$ only on weights $\leq4$ and $D_v^2$ only on weights $\leq3$, whereas in the smooth-coefficient proof of Appendix~\ref{app:smooth_bounds} the full operator $\mathcal S[P_5]$ is defined.)

\noindent\emph{Step 2: identification with classical derivatives.}
Under Assumption~\ref{ass:regularity}(iii), $q\in C^6(\mathcal D)$, $u\in C^4(\mathcal D)$, and $\psi\in C^2(\mathcal D)$, so Schwarz's theorem identifies mixed $(z,v)$-partials at $z=0$ with $v$-derivatives of the boundary coefficients \eqref{eq:iv_boundary_coefficients}. Setting $p_{ij}=\frac{1}{i!j!}\partial_z^i\partial_\tau^j\sigma^X(0,0,v)$ ($i+2j\leq5$) and applying Taylor's formula to \eqref{eq:iv_boundary_equations} at $z=0$ shows that $[z^i\tau^j]\mathcal S[P_5]=0$ for $i+2j\leq5$. In particular, evaluating $\mathcal E_0[q]=0$ at $z=0$ gives $-\tfrac12\sigma_0^4+\tfrac12\alpha^2\phi^2\sigma_0^2=0$, so positivity yields $\sigma_0=s$. Uniqueness in Step~1 then forces $p_{ij}$ to equal the triangular recurrence solution.

\noindent\emph{Step 3: explicit low-order formulas.}
Applying \eqref{eq:triangular_recurrence} with $p_{10}=\sigma_z$, $p_{20}=\tfrac12\sigma_{zz}$, $p_{01}=\sigma_\tau$, and $p_{11}=\sigma_{z\tau}$:
\begin{itemize}[leftmargin=1.5em,itemsep=2pt]
\item $n=1$ ($i=1,j=0$): $2s^3\sigma_z=[z]\mathcal S[s]=c_0 s s_v$, giving $\sigma_z$ in \eqref{eq:first_second_moneyness_coefficients}.
\item $n=2,j=0$ ($i=2$): $3s^3(\tfrac12\sigma_{zz})=[z^2]\mathcal S[P_1]=-3s^2\sigma_z^2+\tfrac12\xi^2 s_v^2+c_0 s\sigma_{zv}$; substituting $\sigma_z$ gives $\sigma_{zz}$ in \eqref{eq:first_second_moneyness_coefficients}.
\item $n=2,j=1$ ($i=0$): $2s^3\sigma_\tau=[\tau]\mathcal S[P_1]+s^5(\tfrac12\sigma_{zz})=(\beta+\tfrac12 c_0)s^3 s_v+\tfrac12\xi^2 s^3 s_{vv}-c_0 s^3\sigma_{zv}+\tfrac12 A_1 s^2+\tfrac12 s^5\sigma_{zz}$; dividing by $2s^3$ and using $A_1=2c_0 b_v$ gives \eqref{eq:time_coefficient}.
\item $n=3,j=1$ ($i=1$): $3s^3\sigma_{z\tau}=[z\tau]\mathcal S[P_2]+3s^5(\tfrac16\sigma_{zzz})$ yields
\[
\begin{aligned}
3s^3\sigma_{z\tau}={}&\tfrac32 s^4\sigma_z\sigma_{zz}+\tfrac12 s^5\sigma_{zzz}-9s^2\sigma_\tau\sigma_z
+\beta(3s^2\sigma_z s_v+s^3\sigma_{zv})+\tfrac12\xi^2(3s^2\sigma_z s_{vv}+s^3\sigma_{zvv})\\
&+c_0\bigl(\sigma_\tau s_v+s\sigma_{\tau v}-3s^2\sigma_z\sigma_{zv}+\tfrac32 s^2\sigma_z s_v+\tfrac12 s^3\sigma_{zv}-s^3\sigma_{zzv}\bigr)+Q_1 s s_v,
\end{aligned}
\]
where the $A_1$ term vanishes because $q-zq_z=s+O(z^2)$. Dividing by $3s^3$ and substituting $Q_1=\xi^2 b_v$ gives \eqref{eq:mixed_coefficient}.
\end{itemize}
Because $A_1,Q_1,A_2,Q_2$ enter only at $j\geq1$, all six spatial coefficients $p_{i0}$ ($0\leq i\leq5$) are independent of the carry.
\end{proof}

\subsection{Local Uniqueness and Limiting-Smile Scaling}
\label{app:local_smile_scaling}

\begin{proof}[Proof of Theorem~\ref{thm:universal_scaling}]
Fix $(\alpha,\rho)$ and put $s(v)=|\alpha\phi(v)|$, $c(v)=\alpha\rho\phi(v)\xi(v)$. Let $p_1,p_2$ be positive $C^1$ solutions of \eqref{eq:reduced_iv_pde} (with $x$ in place of $z$) on $(-\varepsilon_0,\varepsilon_0)\times V$. At $x=0$, \eqref{eq:reduced_iv_pde} reduces to $p_i(0,v)^2(p_i(0,v)^2-s(v)^2)=0$, so positivity yields $p_i(0,v)=s(v)$. Define the $C^1$ eikonal variables $d_i(x,v)=x/p_i(x,v)$ ($i=1,2$), so $(d_i)_x=(p_i-x(p_i)_x)/p_i^2$ and $(d_i)_v=-x(p_i)_v/p_i^2$. Dividing \eqref{eq:reduced_iv_pde} by $p_i^4/2$ yields the eikonal equation \citep{berestycki2004computing}
\begin{equation}
\label{eq:limiting_smile_eikonal}
s^2(d_i)_x^2-2c(d_i)_x(d_i)_v+\xi^2(d_i)_v^2=1,
\end{equation}
with $d_i(0,v)=0$, $(d_i)_x(0,v)=1/s(v)$, and $(d_i)_v(0,v)=0$. Set
\[
h=d_1-d_2,\qquad
\mathsf M(v)=\begin{pmatrix}s(v)^2 & -c(v)\\ -c(v) & \xi(v)^2\end{pmatrix},\qquad
\mathbf B=(B^x,B^v)^\top=\mathsf M(\nabla d_1+\nabla d_2).
\]
Subtracting \eqref{eq:limiting_smile_eikonal} for $i=1,2$ yields $B^x h_x+B^v h_v=0$ with $B^x(0,v)=2s(v)>0$. Fix a compact $\mathcal K\Subset V$ and a compact interval $J\Subset V$ with $\mathcal K\subset\operatorname{int}J$. By continuity, there exist $\varepsilon_1>0$, $b_*>0$, and $R<\infty$ such that $B^x\geq b_*$ and $|B^v/B^x|\leq R$ on $[-\varepsilon_1,\varepsilon_1]\times J$. Pick $\varepsilon_{\mathcal K}\in(0,\varepsilon_1)$ with $\varepsilon_{\mathcal K}(1+R)<\operatorname{dist}(\mathcal K,\partial J)$. For any $(x_*,v_*)\in(-\varepsilon_{\mathcal K},\varepsilon_{\mathcal K})\times\mathcal K$, Peano's theorem gives a solution of $\gamma'(x)=B^v(x,\gamma(x))/B^x(x,\gamma(x))$ with $\gamma(x_*)=v_*$, and the slope bound $|\gamma'|\leq R$ keeps $\gamma(x)\in J$ as $x$ runs from $x_*$ to $0$. Along $\gamma$, $\frac{\mathrm d}{\mathrm dx}h(x,\gamma(x))=0$, so $h(x_*,v_*)=h(0,\gamma(0))=0$. Hence $d_1=d_2$ on $(-\varepsilon_{\mathcal K},\varepsilon_{\mathcal K})\times\mathcal K$, giving $p_1=p_2$ for $x\ne0$ and at $x=0$ by continuity.

To deduce scaling, define $\widetilde q(x,v)=|\alpha|\,q_1(x/\alpha,v)$ on the common domain with $q_\alpha$. Writing $y=x/\alpha$, we have
\[
\widetilde q_x=\operatorname{sgn}(\alpha)(q_1)_y,\qquad
\widetilde q_v=|\alpha|(q_1)_v,\qquad
\widetilde q-x\widetilde q_x=|\alpha|\bigl(q_1-y(q_1)_y\bigr).
\]
Since $x=\alpha y$, substituting $\widetilde q$ into \eqref{eq:reduced_iv_pde} at leverage $\alpha$ yields $|\alpha|^4$ times \eqref{eq:reduced_iv_pde} for $q_1$ at leverage $1$, so $\widetilde q$ is a positive $C^1$ solution with $\widetilde q(0,v)=|\alpha\phi(v)|$. Local uniqueness gives $\widetilde q=q_\alpha$, proving \eqref{eq:universal_functional_scaling}. Differentiating $n$ times in $x$ at $x=0$ yields \eqref{eq:universal_derivative_scaling}.
\end{proof}

\subsection{Error Bounds for Smooth Coefficients}
\label{app:smooth_bounds}

\begin{proof}[Proof of Theorem~\ref{thm:short_maturity_accuracy}(ii)]
Write $P=P_5^X$, let $\mathcal L_\tau$ be the spatial operator in \eqref{eq:carry_normalized_price_pde}, and let $\mathcal S[f]$ be the right-hand side of \eqref{eq:carry_iv_pde}. The proof of Proposition~\ref{prop:multiplier_equation} uses only the regularity of $G$, so \eqref{eq:multiplier_pde} holds on $(0,\tau_0]\times\operatorname{int}\mathcal K'$ and \eqref{eq:carry_log_moneyness_dynamics} holds until $v_u$ exits $\operatorname{int}\mathcal K'$.

\noindent\emph{Step 1: weight-$5$ residual cancellation.}
Since $G\in C^4([0,\tau_0]\times\mathcal K')$, the expansions of $A$ and $Q$ with coefficients \eqref{eq:carry_first_order_coefficients} have $O(\tau^3)$ remainders uniformly on $\mathcal K'$. By Step~1 of the proof of Proposition~\ref{prop:recursive_coefficients}, the triangular recurrence \eqref{eq:triangular_recurrence} eliminates all terms of parabolic weight $\leq5$ in $\mathcal S[P]$. Choose $\delta>0$ and $\tau_1\in(0,\tau_0]$ so that $P$ lies in a compact interval $[\underline\sigma,\overline\sigma]\subset(0,\infty)$ on $[0,\tau_1]\times[-\delta,\delta]\times\mathcal K'$. On this set,
\[
|\mathcal S[P](\tau,z,v)|\leq C(|z|+\sqrt\tau)^6.
\]

\noindent\emph{Step 2: Black price residual.}
Put $V(\tau,z,v)=\mathcal B(z,P(\tau,z,v)\sqrt\tau)$. The chain-rule calculation in Appendix~\ref{app:iv_pde} uses only \eqref{eq:normalized_black_derivative_identities} and yields
\[
(-\partial_\tau+\mathcal L_\tau)V=\frac{\mathcal B_w(z,P\sqrt\tau)}{P^3\sqrt\tau}\,\mathcal S[P].
\]
Since $\mathcal B_w(z,w)=(2\pi)^{-1/2}e^{-z^2/(2w^2)-z/2-w^2/8}$ and $P\in[\underline\sigma,\overline\sigma]$, we obtain
\begin{equation}
\label{eq:black-residual}
\bigl|(-\partial_\tau+\mathcal L_\tau)V\bigr|\leq C\tau^{-1/2}e^{-cz^2/\tau}(|z|+\sqrt\tau)^6\leq C\tau^{5/2}.
\end{equation}

\noindent\emph{Step 3: stopping, exit control, and price comparison.}
Fix $0<T\leq\tau_1$, $|z|\leq\delta/2$, and $v\in\mathcal K$. Start $(z_u,v_u)$ from $(z,v)$ at $u=0$ with maturity $T$, and let $\eta$ be its first exit time from $(-\delta,\delta)\times\operatorname{int}\mathcal K'$. Up to $\eta$, the drift and diffusion coefficients of $(z_u,v_u)$ are uniformly bounded and the initial distance to the boundary is bounded below by a positive constant. After reducing $\tau_1$, the exponential inequality for continuous martingales gives $\mathbb Q(\eta<T)\leq Ce^{-c/T}$. For $0<\varepsilon<T$, put $\zeta_\varepsilon=\eta\wedge(T-\varepsilon)$. Since $V$ has bounded derivatives on $[\varepsilon,T]\times[-\delta,\delta]\times\mathcal K'$, It\^o's formula and \eqref{eq:black-residual} give
\[
\Bigl|\mathbb E\bigl[V(T-\zeta_\varepsilon,z_{\zeta_\varepsilon},v_{\zeta_\varepsilon})\bigr]-V(T,z,v)\Bigr|
\leq C\int_0^T(T-u)^{5/2}\,\mathrm du\leq CT^{7/2}.
\]
Because $0\leq V\leq e^{-z}\leq e^\delta$ on $[-\delta,\delta]$ and $V(\varepsilon,z_{T-\varepsilon},v_{T-\varepsilon})\to(e^{-z_T}-1)^+$ on $\{\eta\geq T\}$ as $\varepsilon\downarrow0$, bounded convergence yields
\[
\Bigl|\mathbb E\bigl[(e^{-z_T}-1)^+\mathds{1}_{\{\eta\geq T\}}\bigr]-V(T,z,v)\Bigr|\leq CT^{7/2}+e^\delta\mathbb Q(\eta<T).
\]
Since $e^{-z_u}=F_u^X(T)/K$ is a martingale by \eqref{eq:carry_conditional_forward}, optional stopping gives $\mathbb E[(e^{-z_T}-1)^+\mathds{1}_{\{\eta<T\}}]\leq\mathbb E[e^{-z_\eta}\mathds{1}_{\{\eta<T\}}]\leq e^\delta\mathbb Q(\eta<T)$. Combining the last two inequalities with \eqref{eq:carry_normalized_expectation} proves
\[
|U^X(T,z,v)-V(T,z,v)|\leq CT^{7/2},\qquad 0<T\leq\tau_1,\quad|z|\leq\delta/2,\quad v\in\mathcal K.
\]

\noindent\emph{Step 4: parabolic vega lower bound and IV bracketing.}
On $|z|\leq\lambda\sqrt T$ and $\sigma\in[\underline\sigma/2,2\overline\sigma]$, we have $\partial_\sigma\mathcal B(z,\sigma\sqrt T)=\sqrt T\,\mathcal B_w(z,\sigma\sqrt T)\geq c_\lambda\sqrt T$. Hence there exists $M<\infty$ such that, for all sufficiently small $T$,
\[
\mathcal B\bigl(z,(P-MT^3)\sqrt T\bigr)<U^X(T,z,v)<\mathcal B\bigl(z,(P+MT^3)\sqrt T\bigr).
\]
Monotonicity of $\mathcal B(z,\cdot)$ gives \eqref{eq:smooth-iv-bound} after reducing $\tau_1$. The remaining exact- and approximate-forward estimates follow from \eqref{eq:smooth-iv-bound} verbatim as in part~(i), since $P$ has bounded coefficients on $\mathcal K$ and Proposition~\ref{prop:multiplier_approximation_error} uses only $G\in C^4([0,\tau_0]\times\mathcal K)$.
\end{proof}

\subsection{Short-Maturity Expansion of the Lookback Drag}
\label{app:lookback}

\begin{proof}[Proof of Proposition~\ref{prop:lookback-drag}]
Put
\[
\begin{gathered}
a=|\alpha|\phi(v),\qquad a_1=|\alpha|\xi(v)\phi'(v),\qquad \mu=c_\alpha\phi^2(v),\qquad k=r-\tfrac12 a^2,\\
\gamma=\sqrt{1-\rho^2},\qquad h=\frac{\mu}{a\gamma},\qquad \chi=\sqrt{\frac2\pi}.
\end{gathered}
\]

\noindent\emph{Step 1: localization.}
Let $R_t=\log(L_t/\ell)$ and $\widetilde R_t=\log(\widetilde L_t/\ell)=R_t+c_\alpha I_t$, and put
\[
\mathcal U=e^{\sup_{0\leq t\leq\tau}R_t}-1,\qquad
\widetilde{\mathcal U}=e^{\sup_{0\leq t\leq\tau}\widetilde R_t}-1.
\]
Since $K=\ell$, $1-D^{\mathrm{LB}}/100=\mathbb E[\mathcal U]/\mathbb E[\widetilde{\mathcal U}]$. Choose a compact interval $\mathcal K\subset U$ with $v\in\operatorname{int}\mathcal K$ and extend $\phi,\xi,\beta$ from $\mathcal K$ to $\mathbb R$ so that the extensions are bounded, $\phi$ is $C^2$ with bounded derivatives, and $\xi,\beta$ are Lipschitz continuous. The extended factor coincides with the original factor up to the exit time from $\operatorname{int}\mathcal K$, which is at most $\tau$ with probability $O(e^{-c/\tau})$. By \eqref{eq:joint_path_second_moment} and the Cauchy--Schwarz inequality, replacing the coefficients alters $\mathbb E[\mathcal U]$ and $\mathbb E[\widetilde{\mathcal U}]$ by $O(e^{-c/\tau})$ (with a smaller $c>0$). We may therefore work with the extended coefficients.

\noindent\emph{Step 2: likelihood ratio.}
Write $W^1=\rho W^2+\gamma W^\perp$ with $W^\perp\perp W^2$, and set $B=W^2$, $Z=\operatorname{sgn}(\alpha)W^\perp$, and $W=\rho_\alpha B+\gamma Z$. Then $\mathrm dR_t=(r-\tfrac12\alpha^2\phi^2(v_t))\,\mathrm dt+|\alpha|\phi(v_t)\,\mathrm dW_t$. Define
\[
\Xi=e^{\frac{c_\alpha}{|\alpha|\gamma}\int_0^\tau\phi(v_t)\,\mathrm dZ_t-\frac{c_\alpha^2}{2\alpha^2\gamma^2}\int_0^\tau\phi^2(v_t)\,\mathrm dt}.
\]
Since $\phi$ is bounded, $\mathbb E[\Xi]=1$. Under the measure with density $\Xi$, the law of $B$ (hence of $v$) is unchanged, while $Z$ gains drift $c_\alpha\phi(v_t)/(|\alpha|\gamma)$, so $(v,R)$ has the law of $(v,\widetilde R)$ under $\mathbb Q$. Therefore
\[
\frac{D^{\mathrm{LB}}}{100}=\frac{\mathbb E[\mathcal U(\Xi-1)]}{\mathbb E[\mathcal U\Xi]}.
\]

\noindent\emph{Step 3: rescaling and expansion of payoff and density.}
Put $\varepsilon=\sqrt\tau$ and rescale time to $[0,1]$. For each $\varepsilon$, the rescaled pair $(v,R)$ solves an SDE with Lipschitz coefficients driven by two independent Brownian motions on $[0,1]$. Since the expectations depend only on the law of the solution, we may use the same Brownian motions for all $\varepsilon\in(0,1]$, still denoted $B$ and $Z$, with $W=\rho_\alpha B+\gamma Z$. Let $M=\max_{0\leq u\leq1}W_u$, let $\vartheta$ be the almost surely unique maximizer of $W$ on $[0,1]$, and set $\Psi_u=\int_0^u B_s\,\mathrm dW_s$ and $\Theta=\int_0^1 B_s\,\mathrm dZ_s$. By the Burkholder--Davis--Gundy inequality,
\[
\phi(v_{\varepsilon^2 u})=\phi(v)+\varepsilon\xi(v)\phi'(v)B_u+O(\varepsilon^2),\qquad
R_{\varepsilon^2 u}=\varepsilon aW_u+\varepsilon^2(ku+a_1\Psi_u)+O(\varepsilon^3),
\]
where the suprema over $u\in[0,1]$ of the remainders have the stated orders in $L^p$ for every $p<\infty$. Because $\phi$ is bounded, $\varepsilon^{-1}\sup_{0\leq u\leq1}|R_{\varepsilon^2 u}|$ and $\varepsilon^{-1}|\log\Xi|$ have exponential moments of every order, uniformly in $\varepsilon\in(0,1]$. By uniqueness of $\vartheta$,
\[
\frac1\varepsilon\Bigl(\max_{0\leq u\leq1}\bigl\{aW_u+\varepsilon(ku+a_1\Psi_u)\bigr\}-aM\Bigr)\longrightarrow k\vartheta+a_1\Psi_\vartheta\qquad\text{almost surely},
\]
and the left-hand side is bounded in modulus by $\sup_u|ku+a_1\Psi_u|$. Uniform integrability gives, in $L^2$,
\[
\begin{aligned}
\mathcal U&=\varepsilon aM+\varepsilon^2\bigl(k\vartheta+a_1\Psi_\vartheta+\tfrac12 a^2 M^2\bigr)+o(\varepsilon^2),\\
\Xi&=1+\varepsilon hZ_1+\varepsilon^2\Bigl(\frac{ha_1}{a}\Theta+\tfrac12 h^2(Z_1^2-1)\Bigr)+O(\varepsilon^3).
\end{aligned}
\]

\noindent\emph{Step 4: moments.}
Put $Y=\gamma B-\rho_\alpha Z$, a Brownian motion independent of $W$, so $B=\rho_\alpha W+\gamma Y$ and $Z=\gamma W-\rho_\alpha Y$. Since $(M,M-W_1)$ has density $2(x+y)n(x+y)$ on $(0,\infty)^2$,
\[
\mathbb E[M]=\chi,\quad\mathbb E[M^2]=1,\quad\mathbb E[MW_1]=\tfrac12,\quad\mathbb E[M^2W_1]=\tfrac43\chi,\quad\mathbb E[M(W_1^2-1)]=\tfrac13\chi.
\]
Let $\Phi(\delta)=\mathbb E[\max_{0\leq u\leq1}(W_u+\delta u)]$. For every $\delta$, the maximizer of $W_u+\delta u$ is almost surely unique and the difference quotients of the maximum in $\delta$ are bounded in modulus by $1$. Dominated convergence and the Cameron--Martin formula give
\[
\Phi(\delta)=\mathbb E\bigl[Me^{\delta W_1-\delta^2/2}\bigr],\qquad
\Phi'(\delta)=\mathbb E\bigl[\vartheta e^{\delta W_1-\delta^2/2}\bigr],
\]
and comparing first and second derivatives at $\delta=0$ yields $\mathbb E[\vartheta]=\mathbb E[MW_1]=\tfrac12$ and $\mathbb E[\vartheta W_1]=\mathbb E[M(W_1^2-1)]=\tfrac13\chi$. Writing $\int_0^\vartheta$ for the continuous process $\int_0^u$ evaluated at $u=\vartheta$, the time-changed Brownian motion $u\mapsto\int_0^u(1+\delta s)\,\mathrm dW_s$ has maximum expectation $\chi(1+\delta+\delta^2/3)^{1/2}$; differentiating at $\delta=0$ in the same way gives $\mathbb E[\int_0^\vartheta s\,\mathrm dW_s]=\tfrac12\chi$. Conditionally on $W$, $Y$ is a Brownian motion and $\int_0^u Y_s\,\mathrm dW_s=Y_u W_u-\int_0^u W_s\,\mathrm dY_s$. These processes are continuous in $u$, their suprema on $[0,1]$ are square-integrable, and $\vartheta$ is $W$-measurable, so conditional expectations given $W$ may be evaluated at $u=\vartheta$:
\[
\mathbb E\Bigl[\int_0^\vartheta Y_s\,\mathrm dW_s\Bigm|W\Bigr]=0,\qquad
\mathbb E\Bigl[Y_1\int_0^\vartheta Y_s\,\mathrm dW_s\Bigm|W\Bigr]=\vartheta W_\vartheta-\int_0^\vartheta W_s\,\mathrm ds=\int_0^\vartheta s\,\mathrm dW_s.
\]
Since $\Psi_u=\tfrac12\rho_\alpha(W_u^2-u)+\gamma\int_0^u Y_s\,\mathrm dW_s$ and $W_\vartheta=M$, we obtain
\[
\mathbb E[\Psi_\vartheta]=\tfrac12\rho_\alpha\mathbb E[M^2-\vartheta]=\tfrac14\rho_\alpha,\qquad
\mathbb E[\Psi_\vartheta Z_1]=\rho_\alpha\gamma\Bigl(\tfrac12\mathbb E[(M^2-\vartheta)W_1]-\mathbb E\Bigl[\int_0^\vartheta s\,\mathrm dW_s\Bigr]\Bigr)=0.
\]
Similarly, $\mathbb E[\Theta\mid W]=\tfrac12\rho_\alpha\gamma(W_1^2-1)$ gives $\mathbb E[M\Theta]=\tfrac16\rho_\alpha\gamma\chi$, and independence of $W$ and $Y$ gives
\[
\mathbb E[MZ_1]=\tfrac12\gamma,\quad\mathbb E[\vartheta Z_1]=\tfrac13\gamma\chi,\quad\mathbb E[M^2 Z_1]=\tfrac43\gamma\chi,\quad\mathbb E[M(Z_1^2-1)]=\tfrac13\gamma^2\chi.
\]

\noindent\emph{Step 5: ratio expansion.}
By Steps~3--4 and $ah\gamma=\mu$,
\[
\begin{aligned}
\mathbb E[\mathcal U(\Xi-1)]&=\tfrac12\mu\varepsilon^2+\frac{\mu\chi}{a}\Bigl(\frac k3+\frac{2a^2}{3}+\frac{\rho_\alpha a_1}{6}+\frac{\mu}{6}\Bigr)\varepsilon^3+o(\varepsilon^3),\\
\mathbb E[\mathcal U\Xi]&=a\chi\varepsilon+\Bigl(\frac k2+\frac{a^2}{2}+\frac{\rho_\alpha a_1}{4}+\frac{\mu}{2}\Bigr)\varepsilon^2+o(\varepsilon^2).
\end{aligned}
\]
Dividing, substituting $\chi^2=2/\pi$ and $k=r-\tfrac12 a^2$, and using $c_\alpha/|\alpha|=|\alpha-1|/2$ and $\mu\rho_\alpha a_1/a^2=\tfrac12(\alpha-1)\rho\xi(v)\phi'(v)$ proves \eqref{eq:lookback-drag}. Subtracting $\alpha=3$ from $\alpha=-1$ (where $|\alpha-1|$ and $c_\alpha^2/\alpha^2$ agree) yields \eqref{eq:lookback-order}.
\end{proof}

\begin{remark}
\label{rem:lookback-plugin}
Suppose that the hypotheses of Propositions~\ref{prop:same_strike_iv} and~\ref{prop:lookback-drag} hold, let $K=\ell$, and keep the notation of the preceding proof. Here the plug-in values $C_{\mathrm{app}}^{\mathrm{LB},L}$ and $C_{\mathrm{app}}^{\mathrm{LB},ND}$ in \eqref{eq:exotic_plugin_values} and the resulting drag $D_{\mathrm{app}}^{\mathrm{LB}}=100(1-C_{\mathrm{app}}^{\mathrm{LB},L}/C_{\mathrm{app}}^{\mathrm{LB},ND})$ denote the exact, unrounded theoretical quantities (as distinct from the four-decimal-rounded reported values in the numerical tables).

Since $\mathbb E[\mathcal U]=\mathbb E[\mathcal U\Xi]-\mathbb E[\mathcal U(\Xi-1)]$, Step~5 gives
\[
C^{\mathrm{LB},L}=\ell e^{-r\tau}\Bigl\{a\chi\sqrt\tau+\Bigl(\frac r2+\frac{a^2}{4}+\frac{\rho_\alpha a_1}{4}\Bigr)\tau+o(\tau)\Bigr\},
\]
and $C^{\mathrm{LB},ND}$ obeys the same expansion with $r/2$ replaced by $(r+\mu)/2$. For a constant-coefficient process with volatility $s>0$ and carry $b\in\mathbb R$, the spot-ATM fixed-strike lookback formula \citep{conze1991path} is
\[
\frac{\mathcal B^{\mathrm{LB}}(\ell,\ell,r,b,s,\tau)}{\ell e^{-r\tau}}
=e^{b\tau}N(d_1)-N(d_2)+\frac{s^2}{2b}\bigl(e^{b\tau}N(d_1)-N(-d_2)\bigr),
\qquad d_{1,2}=\frac{b\pm\tfrac12 s^2}{s}\sqrt\tau,
\]
extended smoothly across $b=0$. This function is $C^\infty$ in $(b,s)\in\mathbb R\times(0,\infty)$ for each $\tau>0$, and direct differentiation of the closed form gives, uniformly on compact subsets of $(b,s)\in\mathbb R\times(0,\infty)$,
\begin{equation}
\label{eq:lookback_cv_sensitivities}
\frac{\partial_s\mathcal B^{\mathrm{LB}}(\ell,\ell,r,b,s,\tau)}{\ell e^{-r\tau}}=\chi\sqrt\tau+O(\tau),\qquad
\frac{\partial_b\mathcal B^{\mathrm{LB}}(\ell,\ell,r,b,s,\tau)}{\ell e^{-r\tau}}=\tfrac12\tau+O(\tau^{3/2}).
\end{equation}
In \eqref{eq:exotic_plugin_values}, the volatility inputs satisfy $\widehat\sigma^L=a+O(\tau)$ and $\widehat\sigma_{[3]}^{ND}=a+O(\tau)$, while the carries are $r$ and $b_{\mathrm{eff}}=r+\mu+O(\tau)$. By the mean value theorem and \eqref{eq:lookback_cv_sensitivities}, replacing $(\widehat\sigma^X,b_X)$ by $(a,r)$ (for $L$) or $(a,r+\mu)$ (for $\widetilde L$) alters $\mathcal B^{\mathrm{LB}}/(\ell e^{-r\tau})$ only by $O(\tau^{3/2})$. Since constant volatility has $a_1=0$, the relative price error of the plug-in for both processes is
\begin{equation}
\label{eq:plugin-price}
-\frac{\rho_\alpha a_1}{4a\chi}\sqrt\tau+o(\sqrt\tau)
=-\operatorname{sgn}(\alpha)\sqrt{\frac\pi{32}}\,\frac{\rho\,\xi(v)\phi'(v)}{\phi(v)}\sqrt\tau+o(\sqrt\tau).
\end{equation}
For the drag ratio, \eqref{eq:same_contract_iv_difference}--\eqref{eq:same_contract_iv_leading} show that the two volatility inputs in \eqref{eq:exotic_plugin_values} differ by $\widehat\sigma_{[3]}^{ND}-\widehat\sigma^L=\tfrac14|\alpha|(\alpha-1)\rho\,\xi(v)\phi(v)\phi'(v)\tau+O(\tau^2)$, while $b_{\mathrm{eff}}-(r+\mu)=O(\tau)$. Applying the mean value theorem with \eqref{eq:lookback_cv_sensitivities}, the carry perturbation contributes $O(\tau^2)$ to the price (hence $O(\tau^{3/2})$ to the ratio), whereas the volatility difference contributes $(\chi\sqrt\tau)(\widehat\sigma_{[3]}^{ND}-\widehat\sigma^L)/(a\chi\sqrt\tau)+O(\tau^{3/2})=\tfrac14(\alpha-1)\rho\,\xi(v)\phi'(v)\tau+O(\tau^{3/2})$ to $1-C_{\mathrm{app}}^{\mathrm{LB},L}/C_{\mathrm{app}}^{\mathrm{LB},ND}$. Adding the constant-$\phi$ terms of \eqref{eq:lookback-drag} gives
\begin{equation}
\label{eq:plugin-drag}
D_{\mathrm{app}}^{\mathrm{LB}}
=100\sqrt{\frac\pi{32}}\,|\alpha-1|\,\phi(v)\sqrt\tau
+100\Bigl[\frac{\alpha-1}{4}\,\rho\,\xi(v)\phi'(v)+\Lambda_\alpha^{\mathrm{LB}}(v)\Bigr]\tau+o(\tau).
\end{equation}
If the hypotheses hold at $\alpha=-1$ and at $\alpha=3$, subtraction gives
\begin{equation}
\label{eq:plugin-order}
D_{\mathrm{app}}^{\mathrm{LB}}(\tau;-1)-D_{\mathrm{app}}^{\mathrm{LB}}(\tau;3)
=-100\Bigl[\Bigl(1-\frac\pi8\Bigr)\phi^2(v)+\frac{3\pi-8}{36}\,r+\rho\,\xi(v)\phi'(v)\Bigr]\tau+o(\tau).
\end{equation}
\end{remark}

\section{Supporting Integrability and Multiplier Verification}
\label{app:admissibility_proofs}

This appendix establishes the strict Black bounds, the stopped Girsanov martingale property, the exact multipliers and explosion times for the Stein--Stein, Heston, and $3/2$ models, and the exponential-moment and $L^2$ path-moment conditions for Table~\ref{tab:numerical_parameters}. All parameter criteria below are sufficient (not necessary) conditions.

\begin{lemma}
\label{lem:strict_black_bounds}
Let $X$ solve \eqref{eq:general_carry_sde} from $(\ell,v)$ with $\ell>0$, $\alpha\ne0$, $|\rho|<1$, and $\phi$ continuous at $v$ with $\phi(v)\ne0$. If $F_X(\tau):=\mathbb E_{\ell,v}[X_\tau]=\ell H(\tau,v)<\infty$, then for every $K>0$ and $\tau>0$,
\[
e^{-r\tau}(F_X(\tau)-K)^+<e^{-r\tau}\mathbb E_{\ell,v}[(X_\tau-K)^+]<e^{-r\tau}F_X(\tau).
\]
\end{lemma}

\begin{proof}
Write $W^1=\rho W^2+\sqrt{1-\rho^2}\,W^\perp$ with $W^\perp\perp W^2$. Because the strong factor solution is determined by $W^2$ and $\phi(v)\ne0$ with continuity, $I_\tau>0$ almost surely. Conditionally on $W^2$, $\log(X_\tau/\ell)$ is Gaussian with variance $\alpha^2(1-\rho^2)I_\tau>0$, so $\mathbb Q_{\ell,v}(X_\tau<K)>0$ and $\mathbb Q_{\ell,v}(X_\tau>K)>0$. Thus $F_X(\tau)-\mathbb E[(X_\tau-K)^+]=\mathbb E[\min(X_\tau,K)]>0$, while $\mathbb E[(X_\tau-K)^+]=F_X(\tau)-K+\mathbb E[(K-X_\tau)^+]>F_X(\tau)-K$ if $F_X(\tau)\geq K$ and $\mathbb E[(X_\tau-K)^+]>0$ if $F_X(\tau)<K$.
\end{proof}

\begin{lemma}
\label{lem:density-martingale}
For $p\in\mathbb R$, define the Dol\'eans-Dade exponential $M^{(p)}:=\mathcal E\bigl(p\int\phi(v_t)\,\mathrm dW_t^1\bigr)$, and set $k_p=a-p\rho\xi$ in the Stein--Stein model and $k_p=\kappa-p\rho\xi$ in the Heston and $3/2$ models. Then $M^{(p)}$ is a true martingale on every finite horizon in the Stein--Stein model, in the Heston model with $2\kappa\theta\geq\xi^2$, and in the $3/2$ model whenever $k_p+\tfrac12\xi^2\geq0$.
\end{lemma}

\begin{proof}
Let $(\mathcal K_n)$ be increasing compact intervals exhausting $\mathcal I$ with $v\in\operatorname{int}\mathcal K_1$, let $\eta_n$ be the exit time of $v_t$ from $\operatorname{int}\mathcal K_n$, and fix $T<\infty$. On $\mathcal K_n$, $\phi$ is bounded, so $M^{(p)}_{\cdot\wedge\eta_n}$ is a martingale on $[0,T]$ by Novikov's condition. Under $\mathbb Q^n$ with density $M^{(p)}_{T\wedge\eta_n}$, the factor has drift $\beta(v)+p\rho\phi(v)\xi(v)$ up to $T\wedge\eta_n$, namely $a\theta-k_p v$ (Stein--Stein), $\kappa\theta-k_p v$ (Heston), and $v(\omega-k_p v)$ ($3/2$). The solution $\widehat v$ of this tilted SDE does not exit $\mathcal I$ in finite time: it is linear in Stein--Stein, a CIR process with $2\kappa\theta\geq\xi^2$ in Heston, and $1/\widehat v$ is a CIR process with drift $(k_p+\xi^2)-\omega y$ satisfying $2(k_p+\xi^2)\geq\xi^2$ in $3/2$. By uniqueness in law up to exit and non-explosion of $v_t$, $\mathbb E_v[M_T^{(p)}\mathds{1}_{\{\eta_n>T\}}]=\mathbb Q(\widehat\eta_n>T)\to1$, so $\mathbb E_v[M_T^{(p)}]=1$ by monotone convergence.
\end{proof}

\subsection{Stein--Stein and Heston Multipliers}
\label{app:ss_heston_multipliers}

Both the Stein--Stein and Heston multiplier equations reduce to scalar Riccati ODEs of the form
\begin{equation}
\label{eq:unified_riccati}
f'=\lambda f^2-\mu_1 f+c_\alpha,\qquad f(0)=0,
\end{equation}
with $(\lambda,\mu_1)=(2\xi^2,2k_\alpha)$ in Stein--Stein and $(\lambda,\mu_1)=(\tfrac12\xi^2,k_\alpha)$ in Heston. Setting $\Delta:=\mu_1^2-4\lambda c_\alpha$, the ODE has a smooth global solution on $[0,\infty)$ whenever $\mu_1>0$ and $\Delta\geq0$; if $\Delta<0$, setting $\delta_R:=\sqrt{-\Delta}>0$, it blows up at the finite time
\begin{equation}
\label{eq:unified_explosion}
T^*(\alpha)=\frac{2}{\delta_R}\Bigl(\frac\pi2+\arctan\frac{\mu_1}{\delta_R}\Bigr)\in(0,\infty),
\end{equation}
with $f(\tau)=\lambda^{-1}\bigl[\tfrac12\mu_1+\tfrac12\delta_R\tan(\tfrac12\delta_R\tau-\arctan(\mu_1/\delta_R))\bigr]$ smooth on $[0,T^*(\alpha))$.

\begin{lemma}
\label{lem:riccati-fk}
In either the Stein--Stein or Heston model, fix $c_\alpha>0$, $T\in(0,T^*(\alpha))$, and let $H_\alpha(\tau,v)$ be the exponential-quadratic (Stein--Stein) or exponential-affine (Heston) candidate solving \eqref{eq:multiplier_pde} on $[0,T]$ from \eqref{eq:unified_riccati}. Then $H(T,v)=H_\alpha(T,v)$ for all $v\in\mathcal I$.
\end{lemma}

\begin{proof}
Under $\mathbb Q^{(\alpha)}$ with density $M^{(\alpha)}$ (a true martingale by Lemma~\ref{lem:density-martingale}), $H(T,v)=e^{rT}\mathbb E_v^{(\alpha)}[e^{c_\alpha I_T}]$ and $Y_t:=e^{rt+c_\alpha I_t}H_\alpha(T-t,v_t)$ is a positive local martingale. By continuous dependence of ODE solutions, choose $p>1$ and $\varepsilon>0$ so that $\widetilde f'=\lambda\widetilde f^2-\mu_1\widetilde f+pc_\alpha$ with $\widetilde f(0)=\varepsilon$ remains smooth on $[0,T]$. Then $w:=pf$ satisfies $w(0)=0<\varepsilon$ and $w'=(\lambda/p)w^2-\mu_1 w+pc_\alpha\leq\lambda w^2-\mu_1 w+pc_\alpha$, so ODE comparison gives $\min_{[0,T]}(\widetilde f-pf)>0$. For the auxiliary system, keep $k_\alpha$ fixed, replace $c_\alpha$ by $pc_\alpha$, and set the constant rate to zero. With $\widetilde f$ as above, solve the remaining linear ODEs for $(\widetilde g,\widetilde h)$ (Stein--Stein) or $\widetilde h$ (Heston) with zero initial data and denote the resulting smooth candidate by $\widetilde H$. It\^o's formula makes $Z_t:=e^{pc_\alpha I_t}\widetilde H(T-t,v_t)$ a positive local martingale under $\mathbb Q^{(\alpha)}$, hence a supermartingale, so $\mathbb E_v^{(\alpha)}[Z_\zeta]\leq\widetilde H(T,v)<\infty$ for every stopping time $\zeta\leq T$. The factor $e^{pr\zeta}$ in $Y_\zeta^p$ is bounded by $e^{p|r|T}$ for $\zeta\leq T$; completing the square in $v_t$ (Stein--Stein) or using $v_t>0$ (Heston) then gives $C_T<\infty$ such that $Y_\zeta^p\leq C_T Z_\zeta$ for all $\zeta\leq T$. Hence $\{Y_\zeta:\zeta\leq T\}$ is uniformly integrable, yielding $H_\alpha(T,v)=\mathbb E_v^{(\alpha)}[Y_T]=H(T,v)$.
\end{proof}

\begin{proposition}
\label{prop:stein_multiplier_verified}
In the Stein--Stein model \eqref{eq:stein_stein_model_specification}, let $c_\alpha\geq0$ and $k_\alpha=a-\alpha\rho\xi$. Consider
\begin{equation}
\label{eq:stein_multiplier_riccati}
f'=2\xi^2 f^2-2k_\alpha f+c_\alpha,\quad
g'=(2\xi^2 f-k_\alpha)g+2a\theta f,\quad
h'=r+a\theta g+\xi^2 f+\tfrac12\xi^2 g^2,
\end{equation}
with $f(0)=g(0)=h(0)=0$, and $H_\alpha(\tau,v)=e^{f(\tau)v^2+g(\tau)v+h(\tau)}$.
\begin{enumerate}[label=(\roman*)]
\item If $k_\alpha>0$ and $k_\alpha^2-2\xi^2 c_\alpha\geq0$, then $T^*(\alpha)=\infty$ and $H=H_\alpha$ on every finite horizon.
\item If $k_\alpha^2-2\xi^2 c_\alpha<0$, then with $\delta:=\sqrt{2\xi^2 c_\alpha-k_\alpha^2}>0$ and $T^*(\alpha)=\delta^{-1}(\tfrac\pi2+\arctan(k_\alpha/\delta))\in(0,\infty)$, we have $H(\tau,v)=H_\alpha(\tau,v)$ for $0\leq\tau<T^*(\alpha)$ and $H(\tau,v)=\infty$ for $\tau\geq T^*(\alpha)$.
\end{enumerate}
In both cases, $G=\log H\in C^\infty([0,T^*(\alpha))\times\mathbb R)$ satisfies Assumption~\ref{ass:regularity}(ii) for every $\tau_0\in(0,T^*(\alpha))$.
\end{proposition}

\begin{proof}
Substitution of $H_\alpha$ into \eqref{eq:multiplier_pde} gives \eqref{eq:stein_multiplier_riccati}; $c_\alpha=0$ gives $H_\alpha=e^{r\tau}$. For $c_\alpha>0$, \eqref{eq:unified_riccati}--\eqref{eq:unified_explosion} with $(\lambda,\mu_1)=(2\xi^2,2k_\alpha)$ ($\delta_R=2\delta$) and Lemma~\ref{lem:riccati-fk} prove $H=H_\alpha$ on $[0,T^*(\alpha))$. For $\tau\geq T^*(\alpha)$ in~(ii), write $v_t=m_t+U_t$ under $\mathbb Q^{(\alpha)}$, where $m$ is deterministic and $U$ is a zero-mean OU process ($\mathrm dU_t=-k_\alpha U_t\,\mathrm dt+\xi\,\mathrm d\widetilde W_t^2$, $U_0=0$). Symmetry of $U$ gives, for $\tau<T^*(\alpha)$,
\[
\mathbb E_v^{(\alpha)}\bigl[e^{c_\alpha I_\tau}\bigr]
=\mathbb E^{(\alpha)}\Bigl[e^{c_\alpha\int_0^\tau(m_t^2+U_t^2)\,\mathrm dt}\cosh\Bigl(2c_\alpha\int_0^\tau m_t U_t\,\mathrm dt\Bigr)\Bigr]
\geq\mathbb E^{(\alpha)}\bigl[e^{c_\alpha\int_0^\tau U_t^2\,\mathrm dt}\bigr]
=e^{\xi^2\int_0^\tau f(s)\,\mathrm ds}.
\]
Because $f$ has a simple pole at $T^*(\alpha)$, the right-hand side diverges as $\tau\uparrow T^*(\alpha)$, and monotonicity in $\tau$ forces $H(\tau,v)=\infty$ for $\tau\geq T^*(\alpha)$.
\end{proof}

\begin{proposition}
\label{prop:heston_multiplier_verified}
In the Heston model \eqref{eq:heston_model_specification} with $2\kappa\theta\geq\xi^2$, let $c_\alpha\geq0$, $k_\alpha=\kappa-\alpha\rho\xi$, and $\Delta_{\mathrm H}(\alpha)=k_\alpha^2-2\xi^2 c_\alpha$. Consider
\begin{equation}
\label{eq:heston_multiplier_riccati}
f'=\tfrac12\xi^2 f^2-k_\alpha f+c_\alpha,\qquad h'=r+\kappa\theta f,\qquad f(0)=h(0)=0,
\end{equation}
and $H_\alpha(\tau,v)=e^{f(\tau)v+h(\tau)}$.
\begin{enumerate}[label=(\roman*)]
\item If $k_\alpha>0$ and $\Delta_{\mathrm H}(\alpha)\geq0$, then $T^*(\alpha)=\infty$ and $H=H_\alpha$ on every finite horizon, with
\[
f(\tau)=\frac{2c_\alpha(1-e^{-\gamma\tau})}{(\gamma+k_\alpha)+(\gamma-k_\alpha)e^{-\gamma\tau}},\quad
h(\tau)=r\tau+\frac{\kappa\theta}{\xi^2}\left[(k_\alpha-\gamma)\tau-2\log\frac{(\gamma+k_\alpha)+(\gamma-k_\alpha)e^{-\gamma\tau}}{2\gamma}\right]
\]
when $\gamma:=\sqrt{\Delta_{\mathrm H}(\alpha)}>0$, and
\[
f(\tau)=\frac{2c_\alpha\tau}{2+k_\alpha\tau},\qquad
h(\tau)=r\tau+\frac{\kappa\theta}{\xi^2}\Bigl[k_\alpha\tau-2\log\Bigl(1+\frac{k_\alpha\tau}{2}\Bigr)\Bigr]
\]
when $\Delta_{\mathrm H}(\alpha)=0$.
\item If $\Delta_{\mathrm H}(\alpha)<0$, then with $\delta:=\sqrt{-\Delta_{\mathrm H}(\alpha)}>0$ and $T^*(\alpha)=2\delta^{-1}(\tfrac\pi2+\arctan(k_\alpha/\delta))\in(0,\infty)$, we have $H(\tau,v)=H_\alpha(\tau,v)$ for $0\leq\tau<T^*(\alpha)$ and $H(\tau,v)=\infty$ for $\tau\geq T^*(\alpha)$.
\end{enumerate}
In both cases, $G=\log H\in C^\infty([0,T^*(\alpha))\times(0,\infty))$ satisfies Assumption~\ref{ass:regularity}(ii) for every $\tau_0\in(0,T^*(\alpha))$.
\end{proposition}

\begin{proof}
Substitution into \eqref{eq:multiplier_pde} gives \eqref{eq:heston_multiplier_riccati}; direct differentiation checks the closed forms for $\gamma>0$ and $\Delta_{\mathrm H}(\alpha)=0$. For $c_\alpha>0$, \eqref{eq:unified_riccati}--\eqref{eq:unified_explosion} with $(\lambda,\mu_1)=(\tfrac12\xi^2,k_\alpha)$ and Lemma~\ref{lem:riccati-fk} give $H=H_\alpha$ on $[0,T^*(\alpha))$. In~(ii), $f\geq0$ and $h(\tau)\geq r\tau$ yield $\mathbb E_v^{(\alpha)}[e^{c_\alpha I_\tau}]\geq e^{f(\tau)v}\to\infty$ as $\tau\uparrow T^*(\alpha)$, so $H(\tau,v)=\infty$ for $\tau\geq T^*(\alpha)$ by monotonicity.
\end{proof}

\subsection{The \texorpdfstring{$3/2$}{3/2} Multiplier and Path-Moment Verification}
\label{app:threehalf_multiplier}

Let $M(a,b,z):=\sum_{n=0}^\infty\frac{(a)_n}{(b)_n n!}z^n$ denote Kummer's confluent hypergeometric function.

\begin{proposition}
\label{prop:threehalf_multiplier_verified}
In the $3/2$ model \eqref{eq:threehalf_model_specification} with $\omega,\kappa,\xi>0$, let $c_\alpha\geq0$, $k_\alpha=\kappa-\alpha\rho\xi$, and $\Delta_{3/2}(\alpha)=(k_\alpha+\tfrac12\xi^2)^2-2\xi^2 c_\alpha$. If $k_\alpha+\tfrac12\xi^2>0$ and $\Delta_{3/2}(\alpha)>0$, set
\[
p_-:=\frac{(k_\alpha+\tfrac12\xi^2)-\sqrt{\Delta_{3/2}(\alpha)}}{\xi^2}\geq0,\qquad
b_h:=1+\frac{2\sqrt{\Delta_{3/2}(\alpha)}}{\xi^2}>1,\qquad
Z(\tau,v):=\frac{2\omega}{\xi^2 v(e^{\omega\tau}-1)}.
\]
Then, for every $\tau>0$ and $v>0$, the multiplier $H$ with $b(v)=r+c_\alpha v$ is finite and equals
\begin{equation}
\label{eq:threehalf_multiplier_verified_form}
H(\tau,v)=H_\alpha(\tau,v):=e^{r\tau}\frac{\Gamma(b_h+p_-)}{\Gamma(b_h)}\,Z(\tau,v)^{-p_-}e^{-Z(\tau,v)}M(b_h+p_-,b_h,Z(\tau,v)),
\end{equation}
with $H_\alpha(0,v)=1$. Moreover, $G=\log H\in C^\infty([0,\infty)\times(0,\infty))$, so Assumption~\ref{ass:regularity}(ii) holds on every finite horizon $[0,\tau_0]$ and compact $\mathcal K\subset(0,\infty)$.
\end{proposition}

\begin{proof}
For $c_\alpha=0$, $p_-=0$ and $H_\alpha=e^{r\tau}$; assume $c_\alpha>0$. Since $k_\alpha+\tfrac12\xi^2>0$, Lemma~\ref{lem:density-martingale} shows that $M^{(\alpha)}$ is a true martingale, and under $\mathbb Q^{(\alpha)}$ the reciprocal $Y_t=1/v_t$ is a strictly positive CIR process with drift $(k_\alpha+\xi^2)-\omega Y_t$ ($2(k_\alpha+\xi^2)>\xi^2$), so $v_t\in(0,\infty)$ is non-explosive.

\noindent\emph{Step 1: PDE and positivity.}
By Kummer's identity $e^{-Z}M(b_h+p_-,b_h,Z)=M(-p_-,b_h,-Z)$, write $H_\alpha=e^{r\tau}\frac{\Gamma(b_h+p_-)}{\Gamma(b_h)}Z^{a_h}M(a_h,b_h,-Z)$ with $a_h=-p_-$. In $y=1/v$, \eqref{eq:multiplier_pde} reads $H_\tau=(r+c_\alpha/y)H+((k_\alpha+\xi^2)-\omega y)H_y+\tfrac12\xi^2 y H_{yy}$, which holds identically by Kummer's ODE $(-Z)g''(-Z)+(b_h+Z)g'(-Z)-a_h g(-Z)=0$ since $b_h=2a_h+2k_\alpha/\xi^2+2$ and $\tfrac12\xi^2 a_h^2+(k_\alpha+\tfrac12\xi^2)a_h+c_\alpha=0$. Since $b_h+p_->b_h>1$ and $Z>0$, $H_\alpha>0$.

\noindent\emph{Step 2: $C^\infty$ regularity at $\tau=0$ and polynomial growth.}
Put $s:=1/Z=\xi^2 v(e^{\omega\tau}-1)/(2\omega)\in C^\infty([0,\infty)\times(0,\infty))$ and $F(s):=\frac{\Gamma(b_h-a_h)}{\Gamma(b_h)}s^{-a_h}M(a_h,b_h,-1/s)$. Iterating the contiguous relation $Z^a M(a,b,-Z)=sZ^{a+1}M(a+1,b,-Z)+b^{-1}Z^{a+1}M(a+1,b+1,-Z)$ a total of $m:=\lfloor p_-\rfloor+1$ times expresses $F(s)$ as a polynomial in $s$ with combinations of terms $s^{-a'}M(a',b',-1/s)$ having $a'=m-p_-\in(0,1]$ and $b'-a'>0$. By Kummer's Beta integral ($u=t/s$),
\[
\frac{\Gamma(b'-a')}{\Gamma(b')}s^{-a'}M(a',b',-1/s)
=\frac{1}{\Gamma(a')}\int_0^{1/s}e^{-u}u^{a'-1}(1-su)^{b'-a'-1}\,\mathrm du.
\]
Splitting at $u=1/(2s)$, the upper part ($t=su\in[\tfrac12,1]$) and moving boundary terms have $n$-th derivatives $O(s^{-a'-2n}e^{-1/(2s)})$ as $s\downarrow0$, while $1-su\in[\tfrac12,1]$ on $[0,1/(2s)]$. Dominated convergence gives $F\in C^\infty([0,\infty))$ with $F(0)=1$ and $F>0$, hence $G=r\tau+\log F(s)\in C^\infty([0,\infty)\times(0,\infty))$. Because $F(s)\sim\frac{\Gamma(b_h+p_-)}{\Gamma(b_h)}s^{p_-}$ as $s\to\infty$, there exists $C_T<\infty$ such that $0<H_\alpha(\tau,v)\leq C_T(1+v^{p_-})$ on $[0,T]\times(0,\infty)$.

\noindent\emph{Step 3: power-Lyapunov $L^q$ verification.}
Set $p_*:=(k_\alpha+\tfrac12\xi^2)/\xi^2>p_-$. Choose $q>1$ with $qc_\alpha<(k_\alpha+\tfrac12\xi^2)^2/(2\xi^2)$ and $qp_-\leq p_*$, and set $w(v):=1+v^{p_*}$. Under the $\mathbb Q^{(\alpha)}$-generator,
\[
\mathcal L_v^{(\alpha)}w(v)+qc_\alpha v w(v)
=\omega p_* v^{p_*}+qc_\alpha v+\Bigl(qc_\alpha-\frac{(k_\alpha+\tfrac12\xi^2)^2}{2\xi^2}\Bigr)v^{p_*+1}\leq C w(v)
\]
on $(0,\infty)$ for a constant $C<\infty$. Thus $Z_t:=e^{qc_\alpha I_t-Ct}(1+v_t^{p_*})$ is a positive $\mathbb Q^{(\alpha)}$-supermartingale, and the local martingale $Y_t:=e^{rt+c_\alpha I_t}H_\alpha(T-t,v_t)$ satisfies $Y_\zeta^q\leq\widetilde C_T e^{CT}Z_\zeta$ for all stopping times $\zeta\leq T$. Uniform integrability yields $H_\alpha(T,v)=\mathbb E_v^{(\alpha)}[Y_T]=H(T,v)$.
\end{proof}

The path-dependent payoffs of Section~\ref{sec:numerical_analysis} have finite second moments if
\begin{equation}
\label{eq:joint_path_second_moment}
\mathbb E\!\left[\Bigl(\sup_{0\leq t\leq T_*}L_t\Bigr)^2+\Bigl(\sup_{0\leq t\leq T_*}\widetilde L_t\Bigr)^2\right]<\infty.
\end{equation}

\begin{lemma}
\label{lem:model_moments}
\leavevmode
\begin{enumerate}[label=(\roman*)]
\item The exponential-moment bounds \eqref{eq:ou_exp_sufficient} hold for the Stein--Stein, Heston (with $2\kappa\theta\geq\xi^2$, including $q=\kappa^2/(2\xi^2)$), and $3/2$ models.
\item Across all six parameter sets of Table~\ref{tab:numerical_parameters} and $\alpha\in\{3,2,1,-1,-2\}$, the discounted prices $e^{-rt}S_t$ and $e^{-rt}L_t$ are true martingales on every finite horizon, and \eqref{eq:joint_path_second_moment} holds for every $T_*\in(0,1.24)$ (in particular, covering the three-month horizon).
\end{enumerate}
\end{lemma}

\begin{proof}
For~(i), apply localization and Fatou's lemma to $e^{qI_t-Ct}w(v_t)$ using the Lyapunov functions: $w(v)=e^{av^2/(2\xi^2)}$ for Stein--Stein (where $\mathcal L_v w/w+qv^2=(q-a^2/(2\xi^2))v^2+(a^2\theta/\xi^2)v+a/2$ is bounded above for $q<a^2/(2\xi^2)$); $w(v)=e^{\kappa v/\xi^2}$ for Heston (where $\mathcal L_v w/w+qv=\kappa^2\theta/\xi^2+(q-\kappa^2/(2\xi^2))v\leq\kappa^2\theta/\xi^2$ for $q\leq\kappa^2/(2\xi^2)$); and $w(v)=1+v^{p_*}$ with $p_*=(\kappa+\tfrac12\xi^2)/\xi^2$ for $3/2$ (as in Step~3 of Proposition~\ref{prop:threehalf_multiplier_verified} under $\mathbb Q$).

For~(ii), apply Lemma~\ref{lem:density-martingale} directly with $p\in\{1,\alpha,2\alpha\}$. Both Heston sets satisfy the Feller condition ($2\kappa\theta-\xi^2>0$), and for the two $3/2$ sets the minimum of $k_p+\tfrac12\xi^2$ over the required exponents is $39.6$ and $50$, respectively. Hence $M^{(1)}$, $M^{(\alpha)}$, and $M^{(2\alpha)}$ are true martingales on every finite horizon. Writing $(e^{-rT}\widetilde L_T/\ell)^2=Z_T^{2\alpha}=M_T^{(2\alpha)}e^{c_{2\alpha}I_T}$, direct substitution from Table~\ref{tab:numerical_parameters}, together with Table~\ref{tab:D7}, verifies that $\widetilde k_\alpha>0$, $\Delta(\alpha)>0$, and $\widetilde k_{2\alpha}>0$ across all six sets and $\alpha\in\{3,2,1,-1,-2\}$, with $\Delta(2\alpha)>0$ in all cases except $\alpha=-2$ for SS-II, H-I, and H-II, where the $L^2$ explosion time $T^*(2\alpha)$ equals $1.24$, $4.31$, and $2.03$~years, respectively. Applying Propositions~\ref{prop:stein_multiplier_verified}(i)--(ii), \ref{prop:heston_multiplier_verified}(i)--(ii), and~\ref{prop:threehalf_multiplier_verified} at leverage $2\alpha$ yields $\mathbb E[\widetilde L_T^2]<\infty$ for all $T\in(0,1.24)$. Because $c_\alpha\geq0$ implies $0\leq L_t\leq\widetilde L_t$ and $z\mapsto z^\alpha$ is convex on $(0,\infty)$, $Z^\alpha$ is a nonnegative square-integrable submartingale and $e^{-rt}L_t/\ell$ is a square-integrable martingale on $[0,T_*]$; Doob's $L^2$ inequality yields \eqref{eq:joint_path_second_moment}.
\end{proof}

\section{Higher-Order Weight-\texorpdfstring{$4$}{4} and Weight-\texorpdfstring{$5$}{5} Model Coefficients}
\label{app:model_weight45}

Evaluating the triangular recurrence \eqref{eq:triangular_recurrence} for the Stein--Stein, Heston, and $3/2$ models gives the eighteen remaining weight-$4$ and weight-$5$ maturity coefficients ($\sigma_{xx\tau},\sigma_{xxx\tau},\sigma_{\tau\tau},\sigma_{x\tau\tau}$ and benchmark differences $\Delta_{\tau\tau},\Delta_{x\tau\tau}$) for $v>0$, with $m:=|\alpha|$. Each expression has been verified symbolically against \eqref{eq:triangular_recurrence} and numerically across all six parameter sets of Table~\ref{tab:numerical_parameters} and $\alpha\in\{-2,-1,1,2,3\}$.

\setlength{\jot}{5pt}
\paragraph*{Stein--Stein model.}
\begin{align*}
\sigma_{xx\tau}
={}&\frac{\xi^2}{1440mv^5}\Bigl[
  120a\theta v(14\rho_\alpha^2-5)-120av^2(7\rho_\alpha^2-2)
  +60m\rho_\alpha\xi v^2(7\rho_\alpha^2-2)\\
  &\hspace{18mm}+(1883\rho_\alpha^4-1336\rho_\alpha^2+128)\xi^2\Bigr],\\
\sigma_{xxx\tau}
={}&\frac{\rho_\alpha\xi^3}{960m^2v^7}\Bigl[
  120a\theta v(43-73\rho_\alpha^2)+48av^2(98\rho_\alpha^2-53)
  +24m\rho_\alpha\xi v^2(53-98\rho_\alpha^2)\\
  &\hspace{18mm}-(12761\rho_\alpha^4-13324\rho_\alpha^2+2912)\xi^2\Bigr],\\
\sigma_{\tau\tau}
={}&\frac{m}{960v^3}\Bigl[
  80a^2v^2(\theta-v)(\theta-5v)+80am\rho_\alpha\xi v^3(3\theta-5v)\\
  &\hspace{14mm}+40a\xi^2v\bigl((\rho_\alpha^2-4)\theta+(2-3\rho_\alpha^2)v\bigr)
  +80m^2\xi^2v^4(2\rho_\alpha^2-1)\\
  &\hspace{14mm}+20m\rho_\alpha\xi^3v^2(3\rho_\alpha^2-2)
  +(59\rho_\alpha^4-188\rho_\alpha^2+84)\xi^4\Bigr],\\
\sigma_{x\tau\tau}
={}&\frac{\rho_\alpha\xi}{1920v^5}\Bigl[
  80a^2v^2(3\theta^2+2\theta v-3v^2)+80am\rho_\alpha\xi v^3(3v-\theta)\\
  &\hspace{14mm}+8a\xi^2v\bigl(15(3\rho_\alpha^2+4)\theta+(59\rho_\alpha^2-94)v\bigr)
  +80m^2\xi^2v^4(1-2\rho_\alpha^2)\\
  &\hspace{14mm}+4m\rho_\alpha\xi^3v^2(94-59\rho_\alpha^2)
  -(225\rho_\alpha^4-1436\rho_\alpha^2+908)\xi^4\Bigr],\\
\Delta_{\tau\tau}
={}&\frac{c_\alpha\xi}{12mv}\Bigl[
  4am\rho_\alpha v(3\theta-5v)+4c_\alpha\xi v^2(4-3\rho_\alpha^2)\\
  &\hspace{16mm}+2m^2\xi v^2(9\rho_\alpha^2+4)+m\rho_\alpha\xi^2(6-5\rho_\alpha^2)\Bigr],\\
\Delta_{x\tau\tau}
={}&\frac{c_\alpha\xi^2}{120m^2v^3}\Bigl[
  20amv\bigl(2(2\rho_\alpha^2-1)\theta+(3\rho_\alpha^2-4)v\bigr)
  +20c_\alpha\rho_\alpha\xi v^2(21\rho_\alpha^2-20)\\
  &\hspace{18mm}+10m^2\rho_\alpha\xi v^2(8-11\rho_\alpha^2)
  +m\xi^2(329\rho_\alpha^4-326\rho_\alpha^2+32)\Bigr].
\end{align*}

\clearpage
\paragraph*{Heston model.}
\begin{align*}
\sigma_{xx\tau}
={}&\frac{\xi^2}{23040mv^{5/2}}\Bigl[
  240\kappa\theta(23\rho_\alpha^2-8)-240\kappa v(7\rho_\alpha^2-2)\\
  &\hspace{20mm}+120m\rho_\alpha\xi v(7\rho_\alpha^2-2)
  +(1883\rho_\alpha^4-2716\rho_\alpha^2+608)\xi^2\Bigr],\\
\sigma_{xxx\tau}
={}&-\frac{\rho_\alpha\xi^3}{30720m^2v^{7/2}}\Bigl[
  192\kappa\theta(151\rho_\alpha^2-88)-96\kappa v(98\rho_\alpha^2-53)\\
  &\hspace{22mm}+48m\rho_\alpha\xi v(98\rho_\alpha^2-53)
  +(12761\rho_\alpha^4-20572\rho_\alpha^2+7136)\xi^2\Bigr],\\
\sigma_{\tau\tau}
={}&\frac{m}{15360v^{3/2}}\Bigl[
  320\kappa^2(5v^2-2\theta v-3\theta^2)+320\kappa m\rho_\alpha\xi v(\theta-5v)\\
  &\hspace{16mm}+80\kappa\xi^2\bigl((8-5\rho_\alpha^2)\theta+(4-3\rho_\alpha^2)v\bigr)
  +320m^2\xi^2v^2(2\rho_\alpha^2-1)\\
  &\hspace{16mm}+40m\rho_\alpha\xi^3v(3\rho_\alpha^2-4)
  +(59\rho_\alpha^4-88\rho_\alpha^2-16)\xi^4\Bigr],\\
\sigma_{x\tau\tau}
={}&\frac{\rho_\alpha\xi}{61440v^{5/2}}\Bigl[
  320\kappa^2(21\theta^2-10\theta v-3v^2)+320\kappa m\rho_\alpha\xi v(5\theta+3v)\\
  &\hspace{16mm}+16\kappa\xi^2\bigl((329\rho_\alpha^2-392)\theta+(59\rho_\alpha^2-44)v\bigr)
  +320m^2\xi^2v^2(1-2\rho_\alpha^2)\\
  &\hspace{16mm}+8m\rho_\alpha\xi^3v(44-59\rho_\alpha^2)
  -(225\rho_\alpha^4-120\rho_\alpha^2-240)\xi^4\Bigr],\\
\Delta_{\tau\tau}
={}&\frac{c_\alpha\xi}{96m\sqrt{v}}\Bigl[
  8\kappa m\rho_\alpha(\theta-5v)+8c_\alpha\xi v(4-3\rho_\alpha^2)\\
  &\hspace{18mm}+4m^2\xi v(9\rho_\alpha^2+4)+m\rho_\alpha\xi^2(4-5\rho_\alpha^2)\Bigr],\\
\Delta_{x\tau\tau}
={}&\frac{c_\alpha\xi^2}{1920m^2v^{3/2}}\Bigl[
  40\kappa m\bigl((13\rho_\alpha^2-8)\theta+(3\rho_\alpha^2-4)v\bigr)
  +40c_\alpha\rho_\alpha\xi v(21\rho_\alpha^2-20)\\
  &\hspace{20mm}+20m^2\rho_\alpha\xi v(8-11\rho_\alpha^2)
  +m\xi^2(329\rho_\alpha^4-456\rho_\alpha^2+112)\Bigr].
\end{align*}

\paragraph*{The $3/2$ model.}
\begin{align*}
\sigma_{xx\tau}
={}&\frac{\sqrt{v}\,\xi^2}{23040m}\Bigl[
  240\omega(2-\rho_\alpha^2)+120(2\kappa-m\rho_\alpha\xi)v(\rho_\alpha^2-8)\\
  &\hspace{18mm}+(467\rho_\alpha^4-932\rho_\alpha^2-256)\xi^2v\Bigr],\\
\sigma_{xxx\tau}
={}&\frac{\rho_\alpha v^{3/2}\xi^3}{10240m^2}\Bigl[
  48(2\kappa-m\rho_\alpha\xi)(4\rho_\alpha^2-7)
  -(83\rho_\alpha^4-320\rho_\alpha^2+352)\xi^2\Bigr],\\
\sigma_{\tau\tau}
={}&\frac{m\sqrt{v}}{15360}\Bigl[
  1600\omega^2-2880\omega(2\kappa-m\rho_\alpha\xi)v
  +4160\kappa(\kappa-m\rho_\alpha\xi)v^2\\
  &\hspace{15mm}+320m^2\xi^2v^2(4\rho_\alpha^2-1)
  -240\omega\xi^2v(7\rho_\alpha^2+4)\\
  &\hspace{15mm}+40(2\kappa-m\rho_\alpha\xi)\xi^2v^2(45\rho_\alpha^2-8)
  +(491\rho_\alpha^4+184\rho_\alpha^2-208)\xi^4v^2\Bigr],\\
\sigma_{x\tau\tau}
={}&\frac{\rho_\alpha\sqrt{v}\,\xi}{61440}\Bigl[
  1600\omega^2-6720\omega(2\kappa-m\rho_\alpha\xi)v
  +14400\kappa(\kappa-m\rho_\alpha\xi)v^2\\
  &\hspace{17mm}+640m^2\xi^2v^2(7\rho_\alpha^2-2)
  -240\omega\xi^2v(9\rho_\alpha^2+16)\\
  &\hspace{17mm}+8(2\kappa-m\rho_\alpha\xi)\xi^2v^2(491\rho_\alpha^2+92)
  -(225\rho_\alpha^4-2368\rho_\alpha^2+944)\xi^4v^2\Bigr],\\
\Delta_{\tau\tau}
={}&\frac{c_\alpha v^{3/2}\xi}{96m}\Bigl[
  8m\rho_\alpha(9\omega-13\kappa v)+8c_\alpha\xi v(4-3\rho_\alpha^2)\\
  &\hspace{18mm}+4m^2\xi v(21\rho_\alpha^2+4)+m\rho_\alpha\xi^2v(3\rho_\alpha^2-4)\Bigr],\\
\Delta_{x\tau\tau}
={}&\frac{c_\alpha v^{3/2}\xi^2}{1920m^2}\Bigl[
  120m\omega(4-\rho_\alpha^2)+120\kappa mv(\rho_\alpha^2-8)
  -120c_\alpha\rho_\alpha^3\xi v\\
  &\hspace{19mm}+60m^2\rho_\alpha\xi v(16-\rho_\alpha^2)
  +m\xi^2v(221\rho_\alpha^4-132\rho_\alpha^2+16)\Bigr].
\end{align*}

\clearpage
\section{Detailed Numerical and Admissibility Tables}
\label{app:numerical_tables}
\setcounter{table}{0}
\renewcommand{\thetable}{D.\arabic{table}}
\renewcommand{\theHtable}{D.\arabic{table}}

This appendix collects the full contract-by-contract numerical tables referenced in Section~\ref{sec:numerical_analysis} and the admissibility verification table referenced in Appendix~\ref{app:admissibility_proofs}. All contracts use $\ell=K=100$, $r=0.02$, and lower barrier $B=90$ across the six parameter sets of Table~\ref{tab:numerical_parameters}, leverage ratios $\alpha\in\{3,2,1,-1,-2\}$, and maturities $\tau\in\{1/24,1/12,3/12\}$ ($0.5$, $1$, and $3$~months). Reported $\mathrm{App.}$ drags in Tables~\ref{tab:D3}--\ref{tab:D5} use approximate prices rounded to four decimal places.

\begin{table}[htbp]
\centering
\caption{Maximum absolute relative European pricing error of $P_5^X+G^{[3]}$ against exact Fourier values across $\alpha\in\{3,2,1,-1,-2\}$, in percent, and the scaling ratio relative to the previous maturity ($1\mathrm{m}/0.5\mathrm{m}$ vs.\ $2^3=8$; $3\mathrm{m}/1\mathrm{m}$ vs.\ $3^3=27$).}
\label{tab:D1}
\small
\setlength{\tabcolsep}{6pt}
\begin{tabular}{lcrrrr}
\toprule
& & \multicolumn{2}{c}{Actual LETF ($L$)}
& \multicolumn{2}{c}{No-drag benchmark ($\widetilde L$)} \\
\cmidrule(lr){3-4}\cmidrule(lr){5-6}
Set & Month & Max err.\ (\%) & Ratio & Max err.\ (\%) & Ratio \\
\midrule
SS-I   & 0.5 & 0.0010 & ---   & 0.0007 & ---   \\
SS-I   & 1   & 0.0080 &  7.72 & 0.0057 &  7.75 \\
SS-I   & 3   & 0.1890 & 23.69 & 0.1573 & 27.55 \\
\midrule
SS-II  & 0.5 & 0.0004 & ---   & 0.0044 & ---   \\
SS-II  & 1   & 0.0037 &  8.32 & 0.0330 &  7.58 \\
SS-II  & 3   & 0.1253 & 33.59 & 0.7275 & 22.03 \\
\midrule
H-I    & 0.5 & 0.0014 & ---   & 0.0029 & ---   \\
H-I    & 1   & 0.0108 &  7.63 & 0.0225 &  7.83 \\
H-I    & 3   & 0.2436 & 22.64 & 0.5541 & 24.58 \\
\midrule
H-II   & 0.5 & 0.0015 & ---   & 0.0047 & ---   \\
H-II   & 1   & 0.0118 &  7.88 & 0.0389 &  8.23 \\
H-II   & 3   & 0.2957 & 25.14 & 1.0945 & 28.16 \\
\midrule
3/2-I  & 0.5 & 0.0018 & ---   & 0.0020 & ---   \\
3/2-I  & 1   & 0.0146 &  8.09 & 0.0160 &  8.08 \\
3/2-I  & 3   & 0.3812 & 26.09 & 0.4442 & 27.72 \\
\midrule
3/2-II & 0.5 & 0.0120 & ---   & 0.0126 & ---   \\
3/2-II & 1   & 0.0956 &  8.00 & 0.1065 &  8.44 \\
3/2-II & 3   & 1.9585 & 20.49 & 2.6553 & 24.93 \\
\bottomrule
\end{tabular}
\end{table}

\begin{table}[htbp]
\centering
\caption{Maximum absolute relative price discrepancy $E_{\max}^{P,j}(\tau)$ against Monte Carlo across $\alpha\in\{3,2,1,-1,-2\}$ at maturities $0.5,1,3$ months using $P_5^X+G^{[3]}$, in percent.}
\label{tab:D2}
\small
\setlength{\tabcolsep}{5pt}
\begin{tabular}{lcrrrrrr}
\toprule
& & \multicolumn{2}{c}{European call}
& \multicolumn{2}{c}{Down-and-out}
& \multicolumn{2}{c}{Fixed-strike lookback} \\
\cmidrule(lr){3-4}\cmidrule(lr){5-6}\cmidrule(lr){7-8}
Set & Month & Actual & No-drag & Actual & No-drag & Actual & No-drag \\
\midrule
SS-I   & 0.5 & 0.2739 & 0.2643 & 1.1427 &  1.2613 &  4.9154 &  4.6767 \\
SS-I   & 1   & 0.2767 & 0.2385 & 2.6037 &  3.1187 &  7.3618 &  6.8751 \\
SS-I   & 3   & 0.3894 & 0.3157 & 3.9574 &  6.1383 & 12.9515 & 11.5668 \\
\midrule
SS-II  & 0.5 & 0.2717 & 0.2582 & 2.3257 &  2.8258 &  7.1180 &  6.6274 \\
SS-II  & 1   & 0.3358 & 0.2688 & 3.6278 &  5.1705 & 10.9472 &  9.9461 \\
SS-II  & 3   & 0.4530 & 0.7305 & 5.3878 & 10.1835 & 19.8040 & 17.1969 \\
\midrule
H-I    & 0.5 & 0.2810 & 0.2720 & 1.1160 &  1.2298 &  4.9661 &  4.7338 \\
H-I    & 1   & 0.2735 & 0.2329 & 2.5870 &  3.0909 &  7.5111 &  7.0427 \\
H-I    & 3   & 0.2357 & 0.5519 & 4.1070 &  6.3143 & 13.4444 & 12.1430 \\
\midrule
H-II   & 0.5 & 0.2886 & 0.2753 & 1.5143 &  1.8628 &  4.9597 &  4.6203 \\
H-II   & 1   & 0.3078 & 0.2514 & 2.4854 &  3.5469 &  7.6967 &  7.0046 \\
H-II   & 3   & 0.2434 & 1.0456 & 3.7077 &  7.1857 & 14.9929 & 13.4209 \\
\midrule
3/2-I  & 0.5 & 0.2975 & 0.2880 & 0.8248 &  0.9182 &  3.9565 &  3.5694 \\
3/2-I  & 1   & 0.2763 & 0.2329 & 1.9622 &  2.3673 &  5.8621 &  5.0658 \\
3/2-I  & 3   & 0.4398 & 0.4858 & 2.7225 &  4.2112 & 10.2334 &  7.6146 \\
\midrule
3/2-II & 0.5 & 0.3177 & 0.3101 & 1.9863 &  2.3379 &  6.7990 &  5.9585 \\
3/2-II & 1   & 0.4316 & 0.2788 & 3.0541 &  4.1053 &  9.8601 &  8.1015 \\
3/2-II & 3   & 2.2417 & 2.4090 & 3.4803 &  4.1127 & 16.2694 & 10.4819 \\
\bottomrule
\end{tabular}
\end{table}

\begin{table}[htbp]
\centering
\caption{Percentage drag for spot-ATM European calls across all six parameter sets at maturities $0.5,1,3$ months ($P_5^X+G^{[3]}$). Standard errors of Monte Carlo percentages, in percentage points, are in parentheses.}
\label{tab:D3}
\footnotesize
\setlength{\tabcolsep}{2.5pt}
\begin{tabular}{lcrrrrrrrr}
\toprule
& & \multicolumn{2}{c}{$\alpha=3$} & \multicolumn{2}{c}{$\alpha=2$} & \multicolumn{2}{c}{$\alpha=-1$} & \multicolumn{2}{c}{$\alpha=-2$} \\
\cmidrule(lr){3-4}\cmidrule(lr){5-6}\cmidrule(lr){7-8}\cmidrule(lr){9-10}
Set & Mo. & MC & App. & MC & App. & MC & App. & MC & App. \\
\midrule
SS-I   & 0.5 & 4.9286 (0.005) & 4.9381 & 2.4673 (0.003) & 2.4711 & 5.3258 (0.005) & 5.3303 & 8.0259 (0.008) & 8.0318 \\
SS-I   & 1   & 6.9290 (0.007) & 6.9362 & 3.4740 (0.004) & 3.4743 & 7.6690 (0.008) & 7.6896 & 11.5897 (0.011) & 11.6225 \\
SS-I   & 3   & 11.9478 (0.012) & 12.0570 & 6.0144 (0.006) & 6.0263 & 13.9005 (0.013) & 13.9172 & 21.1634 (0.018) & 21.2444 \\
\midrule
SS-II  & 0.5 & 6.7915 (0.007) & 6.8041 & 3.4082 (0.004) & 3.4140 & 7.5648 (0.008) & 7.5718 & 11.3926 (0.011) & 11.4050 \\
SS-II  & 1   & 9.4835 (0.010) & 9.5065 & 4.7722 (0.005) & 4.7770 & 10.9575 (0.011) & 10.9956 & 16.5610 (0.015) & 16.6170 \\
SS-II  & 3   & 16.1276 (0.016) & 16.7250 & 8.1918 (0.009) & 8.3189 & 20.1153 (0.018) & 20.2600 & 30.7333 (0.024) & 30.9514 \\
\midrule
H-I    & 0.5 & 4.8792 (0.005) & 4.8878 & 2.4424 (0.003) & 2.4483 & 5.2778 (0.005) & 5.2824 & 7.9543 (0.008) & 7.9602 \\
H-I    & 1   & 6.7974 (0.007) & 6.8069 & 3.4077 (0.004) & 3.4090 & 7.5423 (0.007) & 7.5670 & 11.4006 (0.011) & 11.4373 \\
H-I    & 3   & 11.4169 (0.012) & 11.6959 & 5.7438 (0.006) & 5.8253 & 13.3853 (0.013) & 13.4434 & 20.3969 (0.018) & 20.5373 \\
\midrule
H-II   & 0.5 & 6.8067 (0.007) & 6.8184 & 3.4136 (0.004) & 3.4193 & 7.2794 (0.007) & 7.2834 & 10.9531 (0.011) & 10.9622 \\
H-II   & 1   & 9.4033 (0.009) & 9.4222 & 4.7281 (0.005) & 4.7342 & 10.3043 (0.010) & 10.3351 & 15.5441 (0.014) & 15.5927 \\
H-II   & 3   & 15.2638 (0.015) & 15.9365 & 7.7326 (0.008) & 7.9575 & 17.8088 (0.016) & 17.8817 & 27.0775 (0.022) & 27.2458 \\
\midrule
3/2-I  & 0.5 & 4.9378 (0.005) & 4.9467 & 2.4714 (0.003) & 2.4739 & 5.2410 (0.005) & 5.2406 & 7.8979 (0.008) & 7.9043 \\
3/2-I  & 1   & 6.8956 (0.007) & 6.8956 & 3.4561 (0.004) & 3.4552 & 7.4879 (0.007) & 7.5168 & 11.3217 (0.011) & 11.3592 \\
3/2-I  & 3   & 11.4293 (0.012) & 11.3784 & 5.7493 (0.006) & 5.6987 & 13.1350 (0.012) & 13.4532 & 20.1166 (0.018) & 20.5928 \\
\midrule
3/2-II & 0.5 & 6.0080 (0.006) & 6.0142 & 3.0124 (0.003) & 3.0150 & 6.7698 (0.007) & 6.7878 & 10.2121 (0.010) & 10.2361 \\
3/2-II & 1   & 8.2605 (0.009) & 8.2493 & 4.1503 (0.004) & 4.1376 & 9.7379 (0.009) & 9.8853 & 14.7966 (0.014) & 14.9907 \\
3/2-II & 3   & 12.9512 (0.013) & 12.4295 & 6.5439 (0.007) & 6.1020 & 16.1522 (0.014) & 18.0726 & 24.9736 (0.023) & 28.3811 \\
\bottomrule
\end{tabular}
\end{table}

\begin{table}[htbp]
\centering
\caption{Percentage drag for down-and-out calls across all six parameter sets at maturities $0.5,1,3$ months ($P_5^X+G^{[3]}$). Standard errors of Monte Carlo percentages, in percentage points, are in parentheses.}
\label{tab:D4}
\footnotesize
\setlength{\tabcolsep}{2.5pt}
\begin{tabular}{lcrrrrrrrr}
\toprule
& & \multicolumn{2}{c}{$\alpha=3$} & \multicolumn{2}{c}{$\alpha=2$} & \multicolumn{2}{c}{$\alpha=-1$} & \multicolumn{2}{c}{$\alpha=-2$} \\
\cmidrule(lr){3-4}\cmidrule(lr){5-6}\cmidrule(lr){7-8}\cmidrule(lr){9-10}
Set & Mo. & MC & App. & MC & App. & MC & App. & MC & App. \\
\midrule
SS-I   & 0.5 & 4.9673 (0.006) & 5.0783 & 2.4686 (0.003) & 2.4807 & 5.3258 (0.005) & 5.3303 & 8.0423 (0.008) & 8.0339 \\
SS-I   & 1   & 6.9962 (0.011) & 7.4603 & 3.4731 (0.005) & 3.5693 & 7.6691 (0.008) & 7.6941 & 11.7990 (0.013) & 11.6571 \\
SS-I   & 3   & 11.7531 (0.028) & 13.8922 & 5.9008 (0.013) & 6.6931 & 14.0406 (0.014) & 13.8810 & 23.0371 (0.033) & 21.4286 \\
\midrule
SS-II  & 0.5 & 6.8509 (0.010) & 7.3037 & 3.4135 (0.004) & 3.4992 & 7.5650 (0.008) & 7.5724 & 11.5954 (0.012) & 11.4368 \\
SS-II  & 1   & 9.4244 (0.018) & 10.7534 & 4.7297 (0.008) & 5.1356 & 10.9758 (0.011) & 10.9856 & 17.5247 (0.022) & 16.7308 \\
SS-II  & 3   & 14.9769 (0.039) & 19.6172 & 7.6693 (0.019) & 9.6835 & 20.9129 (0.024) & 20.0486 & 34.8627 (0.051) & 30.9662 \\
\midrule
H-I    & 0.5 & 4.9161 (0.006) & 5.0221 & 2.4435 (0.003) & 2.4540 & 5.2778 (0.005) & 5.2824 & 7.9692 (0.008) & 7.9619 \\
H-I    & 1   & 6.8521 (0.011) & 7.3064 & 3.4046 (0.004) & 3.4957 & 7.5425 (0.007) & 7.5637 & 11.5891 (0.013) & 11.4629 \\
H-I    & 3   & 11.2035 (0.026) & 13.3941 & 5.6287 (0.012) & 6.4262 & 13.4873 (0.014) & 13.4060 & 22.0892 (0.031) & 20.6507 \\
\midrule
H-II   & 0.5 & 6.9393 (0.010) & 7.2572 & 3.4329 (0.004) & 3.4925 & 7.2796 (0.007) & 7.2837 & 11.1300 (0.012) & 11.0189 \\
H-II   & 1   & 9.5804 (0.017) & 10.5071 & 4.7606 (0.007) & 5.0314 & 10.3172 (0.010) & 10.3325 & 16.3526 (0.020) & 15.8057 \\
H-II   & 3   & 15.0614 (0.037) & 18.4942 & 7.6258 (0.018) & 9.0631 & 18.3783 (0.021) & 17.8431 & 30.3896 (0.045) & 27.7325 \\
\midrule
3/2-I  & 0.5 & 4.9855 (0.006) & 5.0718 & 2.4730 (0.003) & 2.4855 & 5.2410 (0.005) & 5.2406 & 7.9119 (0.008) & 7.9077 \\
3/2-I  & 1   & 7.0009 (0.011) & 7.3695 & 3.4600 (0.004) & 3.5340 & 7.4882 (0.007) & 7.5170 & 11.4976 (0.012) & 11.4014 \\
3/2-I  & 3   & 11.5416 (0.025) & 13.0612 & 5.7267 (0.011) & 6.2845 & 13.2235 (0.013) & 13.4168 & 21.6288 (0.030) & 20.6845 \\
\midrule
3/2-II & 0.5 & 6.0281 (0.008) & 6.3510 & 3.0039 (0.003) & 3.0570 & 6.7699 (0.007) & 6.7835 & 10.3005 (0.010) & 10.2378 \\
3/2-II & 1   & 8.2421 (0.014) & 9.1689 & 4.1098 (0.006) & 4.3625 & 9.7422 (0.009) & 9.8772 & 15.3345 (0.018) & 14.9649 \\
3/2-II & 3   & 12.7623 (0.029) & 14.1142 & 6.3874 (0.013) & 6.9459 & 16.3769 (0.017) & 17.8199 & 27.3356 (0.040) & 27.4076 \\
\bottomrule
\end{tabular}
\end{table}

\begin{table}[htbp]
\centering
\caption{Percentage drag for fixed-strike lookback calls across all six parameter sets at maturities $0.5,1,3$ months ($P_5^X+G^{[3]}$). Standard errors of Monte Carlo percentages, in percentage points, are in parentheses.}
\label{tab:D5}
\footnotesize
\setlength{\tabcolsep}{2.5pt}
\begin{tabular}{lcrrrrrrrr}
\toprule
& & \multicolumn{2}{c}{$\alpha=3$} & \multicolumn{2}{c}{$\alpha=2$} & \multicolumn{2}{c}{$\alpha=-1$} & \multicolumn{2}{c}{$\alpha=-2$} \\
\cmidrule(lr){3-4}\cmidrule(lr){5-6}\cmidrule(lr){7-8}\cmidrule(lr){9-10}
Set & Mo. & MC & App. & MC & App. & MC & App. & MC & App. \\
\midrule
SS-I   & 0.5 & 2.7131 (0.002) & 2.4096 & 1.3439 (0.001) & 1.1897 & 2.5982 (0.001) & 2.8900 & 3.9649 (0.002) & 4.4020 \\
SS-I   & 1   & 3.9458 (0.003) & 3.3670 & 1.9495 (0.001) & 1.6538 & 3.7342 (0.002) & 4.2918 & 5.7534 (0.003) & 6.5943 \\
SS-I   & 3   & 7.3256 (0.005) & 5.9834 & 3.6051 (0.003) & 2.8558 & 6.8192 (0.004) & 8.2933 & 10.8204 (0.005) & 13.0860 \\
\midrule
SS-II  & 0.5 & 3.8615 (0.003) & 3.2925 & 1.9091 (0.001) & 1.6194 & 3.6609 (0.002) & 4.2021 & 5.6305 (0.003) & 6.4420 \\
SS-II  & 1   & 5.6498 (0.004) & 4.5751 & 2.7879 (0.002) & 2.2283 & 5.2927 (0.003) & 6.3349 & 8.2662 (0.004) & 9.8279 \\
SS-II  & 3   & 10.5502 (0.008) & 8.5605 & 5.2043 (0.004) & 3.9137 & 9.8695 (0.005) & 12.7221 & 16.2162 (0.009) & 20.4827 \\
\midrule
H-I    & 0.5 & 2.6861 (0.002) & 2.3846 & 1.3306 (0.001) & 1.1782 & 2.5734 (0.001) & 2.8640 & 3.9266 (0.002) & 4.3627 \\
H-I    & 1   & 3.8707 (0.003) & 3.2994 & 1.9131 (0.001) & 1.6199 & 3.6669 (0.002) & 4.2262 & 5.6482 (0.003) & 6.4888 \\
H-I    & 3   & 6.9651 (0.005) & 5.8149 & 3.4311 (0.003) & 2.7632 & 6.5269 (0.003) & 8.0114 & 10.3451 (0.005) & 12.6425 \\
\midrule
H-II   & 0.5 & 3.7758 (0.002) & 3.3701 & 1.8647 (0.001) & 1.6594 & 3.5859 (0.002) & 3.9722 & 5.5007 (0.003) & 6.0805 \\
H-II   & 1   & 5.4109 (0.004) & 4.6501 & 2.6656 (0.002) & 2.2728 & 5.0805 (0.003) & 5.8228 & 7.8887 (0.004) & 9.0011 \\
H-II   & 3   & 9.4918 (0.007) & 8.2374 & 4.6699 (0.003) & 3.8605 & 8.8710 (0.004) & 10.8247 & 14.2858 (0.007) & 17.2853 \\
\midrule
3/2-I  & 0.5 & 2.6668 (0.002) & 2.4383 & 1.3205 (0.001) & 1.2057 & 2.5636 (0.001) & 2.8228 & 3.9097 (0.002) & 4.2988 \\
3/2-I  & 1   & 3.8134 (0.003) & 3.3821 & 1.8834 (0.001) & 1.6617 & 3.6400 (0.002) & 4.1646 & 5.6034 (0.003) & 6.3950 \\
3/2-I  & 3   & 6.6395 (0.005) & 5.5928 & 3.2673 (0.002) & 2.6744 & 6.3639 (0.004) & 8.0341 & 10.1208 (0.007) & 12.6754 \\
\midrule
3/2-II & 0.5 & 3.3360 (0.002) & 2.8881 & 1.6512 (0.001) & 1.4208 & 3.2075 (0.002) & 3.7717 & 4.9274 (0.003) & 5.7772 \\
3/2-II & 1   & 4.7119 (0.003) & 3.9112 & 2.3280 (0.002) & 1.9008 & 4.5537 (0.003) & 5.7311 & 7.1212 (0.005) & 8.8979 \\
3/2-II & 3   & 7.7253 (0.006) & 6.3970 & 3.8089 (0.003) & 2.7617 & 7.6251 (0.005) & 11.7388 & 12.4741 (0.014) & 19.2664 \\
\bottomrule
\end{tabular}
\end{table}

\begin{table}[htbp]
\centering
\caption{Paired Monte Carlo percentage-drag differences (coarse minus fine, in percentage points) for SS-I, H-I, and 3/2-I at $\alpha=3$ using coupled Brownian increments ($N=4\times10^6$ paths per grid pair) with Brownian-bridge monitoring. Paired standard errors, computed by the delta method in percentage points, are in parentheses.}
\label{tab:D6}
\small
\setlength{\tabcolsep}{5pt}
\begin{tabular}{llcrrr}
\toprule
Set & Payoff & Grid pair ($\Delta t$) & $0.5$~month & $1$~month & $3$~months \\
\midrule
SS-I  & Down-and-out & $1/1008-1/2016$ & $+0.0029$ $(0.0010)$ & $+0.0039$ $(0.0024)$ & $+0.0047$ $(0.0062)$ \\
SS-I  & Down-and-out & $1/2016-1/4032$ & $+0.0021$ $(0.0011)$ & $-0.0008$ $(0.0026)$ & $+0.0005$ $(0.0061)$ \\
SS-I  & Lookback     & $1/1008-1/2016$ & $+0.0004$ $(0.0003)$ & $+0.0008$ $(0.0004)$ & $+0.0001$ $(0.0004)$ \\
SS-I  & Lookback     & $1/2016-1/4032$ & $+0.0001$ $(0.0003)$ & $-0.0001$ $(0.0003)$ & $+0.0001$ $(0.0003)$ \\
\midrule
H-I   & Down-and-out & $1/1008-1/2016$ & $+0.0033$ $(0.0009)$ & $+0.0076$ $(0.0023)$ & $+0.0157$ $(0.0058)$ \\
H-I   & Down-and-out & $1/2016-1/4032$ & $+0.0002$ $(0.0011)$ & $+0.0012$ $(0.0025)$ & $-0.0015$ $(0.0058)$ \\
H-I   & Lookback     & $1/1008-1/2016$ & $+0.0004$ $(0.0003)$ & $+0.0005$ $(0.0004)$ & $-0.0003$ $(0.0004)$ \\
H-I   & Lookback     & $1/2016-1/4032$ & $+0.0002$ $(0.0003)$ & $-0.0002$ $(0.0003)$ & $-0.0002$ $(0.0003)$ \\
\midrule
3/2-I & Down-and-out & $1/1008-1/2016$ & $+0.0042$ $(0.0009)$ & $+0.0042$ $(0.0022)$ & $+0.0114$ $(0.0054)$ \\
3/2-I & Down-and-out & $1/2016-1/4032$ & $0.0000$ $(0.0010)$  & $+0.0004$ $(0.0024)$ & $-0.0011$ $(0.0054)$ \\
3/2-I & Lookback     & $1/1008-1/2016$ & $+0.0010$ $(0.0003)$ & $+0.0014$ $(0.0004)$ & $+0.0013$ $(0.0004)$ \\
3/2-I & Lookback     & $1/2016-1/4032$ & $+0.0002$ $(0.0003)$ & $+0.0003$ $(0.0003)$ & $+0.0012$ $(0.0003)$ \\
\bottomrule
\end{tabular}
\end{table}

\begin{table}[htbp]
\centering
\caption{Verification of first-moment and $L^2$ admissibility criteria across all six parameter sets of Table~\ref{tab:numerical_parameters} and $\alpha\in\{3,2,1,-1,-2\}$. Here $\widetilde k_\gamma=k_\gamma$ for Stein--Stein and Heston, $\widetilde k_\gamma=k_\gamma+\tfrac12\xi^2$ for $3/2$, $\Delta(\gamma)$ denotes the model-specific discriminant ($k_\gamma^2-2\xi^2c_\gamma$ for Stein--Stein and Heston; $(k_\gamma+\tfrac12\xi^2)^2-2\xi^2c_\gamma$ for $3/2$), and $T^*(2\alpha)$ is the $L^2$ explosion time in years (exceeding $1.24$~yr in every case, covering the three-month horizon).}
\label{tab:D7}
\small
\begin{tabular}{crrrrrr}
\toprule
Set & $\alpha$ & $c_\alpha$ & $\widetilde k_\alpha$ & $\Delta(\alpha)$ & $\Delta(2\alpha)$ & $T^*(2\alpha)$ \\
\midrule
SS-I   & $3$  & $3$ & $2.4200$ & $5.6164$ & $6.8656$ & $\infty$ \\
SS-I   & $2$  & $1$ & $2.2800$ & $5.1184$ & $6.0736$ & $\infty$ \\
SS-I   & $1$  & $0$ & $2.1400$ & $4.5796$ & $5.1184$ & $\infty$ \\
SS-I   & $-1$ & $1$ & $1.8600$ & $3.3796$ & $2.7184$ & $\infty$ \\
SS-I   & $-2$ & $3$ & $1.7200$ & $2.7184$ & $1.2736$ & $\infty$ \\
\midrule
SS-II  & $3$  & $3$ & $2.2875$ & $4.4977$ & $5.7806$ & $\infty$ \\
SS-II  & $2$  & $1$ & $2.0250$ & $3.8556$ & $5.0325$ & $\infty$ \\
SS-II  & $1$  & $0$ & $1.7625$ & $3.1064$ & $3.8556$ & $\infty$ \\
SS-II  & $-1$ & $1$ & $1.2375$ & $1.2864$ & $0.2156$ & $\infty$ \\
SS-II  & $-2$ & $3$ & $0.9750$ & $0.2156$ & $-2.2475$ & $1.24$ \\
\midrule
H-I    & $3$  & $3$ & $3.3400$ & $10.1956$ & $12.6724$ & $\infty$ \\
H-I    & $2$  & $1$ & $3.0600$ & $9.0436$  & $11.1844$ & $\infty$ \\
H-I    & $1$  & $0$ & $2.7800$ & $7.7284$  & $9.0436$  & $\infty$ \\
H-I    & $-1$ & $1$ & $2.2200$ & $4.6084$  & $2.8036$  & $\infty$ \\
H-I    & $-2$ & $3$ & $1.9400$ & $2.8036$  & $-1.2956$ & $4.31$ \\
\midrule
H-II   & $3$  & $3$ & $3.6250$ & $11.6406$ & $15.0625$ & $\infty$ \\
H-II   & $2$  & $1$ & $3.2500$ & $10.0625$ & $13.0000$ & $\infty$ \\
H-II   & $1$  & $0$ & $2.8750$ & $8.2656$  & $10.0625$ & $\infty$ \\
H-II   & $-1$ & $1$ & $2.1250$ & $4.0156$  & $1.5625$  & $\infty$ \\
H-II   & $-2$ & $3$ & $1.7500$ & $1.5625$  & $-4.0000$ & $2.03$ \\
\midrule
3/2-I  & $3$  & $3$ & $78.80$ & $5825.44$ & $7219.36$ & $\infty$ \\
3/2-I  & $2$  & $1$ & $73.20$ & $5230.24$ & $6355.36$ & $\infty$ \\
3/2-I  & $1$  & $0$ & $67.60$ & $4569.76$ & $5230.24$ & $\infty$ \\
3/2-I  & $-1$ & $1$ & $56.40$ & $3052.96$ & $2196.64$ & $\infty$ \\
3/2-I  & $-2$ & $3$ & $50.80$ & $2196.64$ & $288.16$  & $\infty$ \\
\midrule
3/2-II & $3$  & $3$ & $102.50$ & $9906.25$ & $12625.00$ & $\infty$ \\
3/2-II & $2$  & $1$ & $95.00$  & $8825.00$ & $10900.00$ & $\infty$ \\
3/2-II & $1$  & $0$ & $87.50$  & $7656.25$ & $8825.00$  & $\infty$ \\
3/2-II & $-1$ & $1$ & $72.50$  & $5056.25$ & $3625.00$  & $\infty$ \\
3/2-II & $-2$ & $3$ & $65.00$  & $3625.00$ & $500.00$   & $\infty$ \\
\bottomrule
\end{tabular}
\end{table}

\FloatBarrier

\bibliographystyle{plainnat}
\bibliography{\jobname-refs}
\end{document}